\documentclass[draft]{agujournal2019}
\usepackage[letterpaper, left=1in, right=1in, top=1in, bottom=1in]{geometry}
\usepackage{url}
\usepackage{siunitx}
\usepackage{etoolbox}
\usepackage{amsmath}
\usepackage{amssymb}
\usepackage{bm}
\usepackage[svgnames]{xcolor}

\makeatletter
\def\ps@headings{%
  \def\@oddhead{\hfil}%
  \def\@evenhead{\hfil}%
  \def\@oddfoot{\hfil\thepage\hfil}%
  \def\@evenfoot{\hfil\thepage\hfil}%
}
\makeatother

\patchcmd{\abstract}{\newpage}{\par\vspace{2em}}{}{}
\draftfalse
\journalname{}

\DeclareSIUnit\month{month}
\DeclareSIUnit\yr{yr}
\DeclareMathOperator{\Real}{Re}
\DeclareMathOperator{\Imag}{Im}

\begin{document}

\title{Monitoring and forecasting Super El Ni\~nos with operator-theoretic techniques}

\authors{Gary Froyland\affil{1}, Dimitrios Giannakis\affil{2}, Benjamin Lintner\affil{3}, and Joanna Slawinska\affil{2}}
\affiliation{1}{School of Mathematics and Statistics, University of New South Wales Sydney, Sydney NSW 2052, Australia}
\affiliation{2}{Department of Mathematics, Dartmouth College, Hanover, NH 03755, U.S.A.}
\affiliation{3}{Department of Environmental Sciences, Rutgers, The State University of New Jersey, New Brunswick, NJ 08901, U.S.A.}
\correspondingauthor{Dimitrios Giannakis}{dimitrios.giannakis@dartmouth.edu}

\begin{abstract}
  This study addresses monitoring and prediction of the three strongest El Ni\~no events, the so-called Super El Ni\~nos, of the past 40 years---the 1997--98, 2015--16, and 2026--27 El Ni\~nos---using data-driven dynamical operator methods.
  First, using the kernel analog forecasting (KAF) technique for approximating the conditional expectation of the evolution of observables under the Koopman operator, we find that the occurrence of a 2026--27 El Ni\~no, which is still developing at the time of writing of this article, was predictable at least as early as January 2026 from time histories of Ni\~no~3.4 sea surface temperature (SST) alone, albeit with a reduced amplitude compared to what was observed later in the year.
  Meanwhile, forecasts initialized in June 2026 or later predict a historic El Ni\~no event, with peak Ni\~no~3.4 indices exceeding those of the 1997--98 El Ni\~no, and a robust signal indicating return to neutral conditions in May--June 2026 followed by La Ni\~na conditions lasting through the spring of 2028.
  A comparison of predictive skill with KAF for the 1997--98, 2015--16, and 2026--27 El Ni\~nos finds 2026--27 to be the most predictable of the three events, with 2015--16 being the least predictable, potentially due to the ``stalled'' El Ni\~no of 2014--15.
  In a second part of this study, we perform spectral decomposition of Koopman operators to diagnose the background conditions due to trends and decadal variability underlying the 1997--98, 2015--16, and 2026--27 events, and to delineate the differences between them.
  We find that the 1997--98 El Ni\~no projects strongly on a pair of Koopman eigenfunctions that represent the canonical eastern Pacific (EP) El Ni\~no Southern Oscillation (ENSO) cycle, whereas the 2015--16 event is characterized by strong activity of a secondary Koopman ENSO mode exhibiting central Pacific (CP) characteristics, as well as a Pacific South American teleconnection pattern and possible linkages with the North Atlantic Oscillation.
  The activity of the Koopman eigenfunctions in summer 2026 suggests that the EP ENSO mode plays a significant role in the currently developing event, yet is not as dominant as during the 1997--98 El Ni\~no.
  The activity of the CP mode associated with the 2015--16 El Ni\~no is considerably suppressed in 2026, suggesting minimal contributions of this mode to the current event.
\end{abstract}

\section{Introduction}

2026 has proven to be a remarkable year for the El Ni\~no Southern Oscillation (ENSO) in the 21st century.
Starting from weak La Ni\~na conditions at the beginning of the year, ENSO indices over spring and summer 2026 underwent one of the most rapid reversals in the observational record, pointing to a strong El Ni\~no event in winter 2027.
The mechanisms underpinning this intensification, as well as predictions of the strength, timing, and impacts of the current El Ni\~no and other recent strong El Ni\~no/La Ni\~na events have been topics of intense analysis and discussion in the ENSO research community \cite{LHeureuxEtAl17,XueEtAl25,HansenEtAl26}.
Motivated by the development of a what appears to be a historic event---one comparable in amplitude to other so-called Super El Ni\~nos over the past four decades (1997--98, 2015--2016)---the present study addresses monitoring and prediction of super El Ni\~nos with operator-theoretic techniques for dynamical systems.

Pioneered in work of \citeA{Koopman31} and \citeA{KoopmanVonNeumann32}, operator methods study nonlinear dynamics through its induced action on spaces of observables or distributions, implemented by intrinsically linear operators known as Koopman or transfer operators, respectively.
This approach has been instrumental in the mathematical analysis of dynamical systems \cite{EisnerEtAl15}.
Starting from the late 1990s, it has also generated considerable interest in the context of numerical methods, particularly data-driven techniques for approximation of Koopman and transfer operators from time series data \cite<see, e.g., the reviews of>{BruntonEtAl22,OttoRowley21,Colbrook24}.

Applications of Koopman and transfer operator methods to the geosciences began in the mid to late 2000s, and included mapping of ocean gyres,  \cite{FroylandEtAl07, DellnitzEtAl09}, atmospheric vortices \cite{FroylandEtAl10b}, and ocean eddy pathways \cite{FroylandEtAl12,FroylandEtAl15}; estimating ocean inter-basin transport \cite{vanSebilleEtAl12, FroylandEtAl14c}; extraction and prediction of convectively coupled waves \cite{GiannakisEtAl15,SlawinskaGiannakis16,LintnerEtAl23,ValvaGerber26}; decomposition of the quasi-biennial oscillation \cite{ValvaGerber25}; extraction and prediction of ENSO \cite{BerryEtAl15,WangEtAl20,FroylandEtAl21,NavarraEtAl21,LorenzoSanchezEtAl25,LorenzoSanchezEtAl26}; analysis and prediction of large-scale sea ice dynamics \cite{WangEtAl19,HoggEtAl20,ColbrookEtAl26}; and detection of climate change trends and glacial oscillation cycles \cite{FroylandEtAl24}.
It should also be noted that the dynamic mode decomposition (DMD) technique \cite{Schmid10}---perhaps the most popular method for Koopman operator approximation---is methodologically closely related to linear inverse models (LIMs) that have been widely used in climate science since the late 1980s \cite{Penland89,PenlandSardeshmukh95}.
However, the connections between LIMs and Koopman operators were not understood until later \cite{RowleyEtAl09,TuEtAl14}.
Singular spectrum analysis \cite{GhilEtAl02,VautardGhil89}, its equivalent extended empirical orthogonal function (EEOF) analysis \cite{WeareNasstrom82}, and related eigendecomposition techniques utilizing delay embeddings and nonlinear kernels \cite{GiannakisMajda12a,BerryEtAl13} also have connections with Koopman/transfer operator methods in that they recover modes of high cyclicity that lie in approximate Koopman eigenspaces in the asymptotic limit of infinite delays \cite{DasGiannakis19,Giannakis21a}.

Here, we use data-driven Koopman operator methods appropriate for high-dimensional time series observations \cite{AlexanderGiannakis20,FroylandEtAl21} to  provide real-time statistical forecasts of the 2026--27 El Ni\~no, together with an assessment of skill based on hindcasts of the 1997--98 and 2015-16 events.
Further, we interpret the diversity between the three events through spectral decomposition of the Koopman generator.
We find that occurrence of a 2026--27 El Ni\~no is predicted with skill at least as early as January 2026, using inexpensive and numerically stable Koopman operator models of the Ni\~no~3.4 index, trained from lagged histories of Ni\~no~3.4 SST fields alone.
While these winter-initialized forecasts do not capture the rapid ENSO intensification that took place in spring and summer of 2026, forecasts initialized in June 2026 or later clearly predict a historically strong El Ni\~no event in 2026--27, with peak Ni\~no~3.4 indices exceeding those of the 1997--98 and 2015--16 events.
We also compare the prediction skill of these models for the 1997--98, 2015--16, and 2026--27 El Ni\~nos, finding that 2026--27 is predicted with the most skill among the three events, followed by 1997--98 and 2015--16 which is the most challenging to predict between the three events.

Furthermore, spectral analysis of the Koopman generator estimated from monthly-averaged Indo-Pacific SST fields spanning 1940 to the present captures the eastern Pacific (EP) vs.\ central Pacific (CP) spatiotemporal characteristics of the 1997--98 and 2015--16 El Ni\~nos, respectively, through distinct eigenfunctions with interannual oscillatory frequencies and slow decay of correlations.
Other eigenfunctions in the generator spectrum capture natural decadal variability and trends that provide background conditions for ENSO, as well as combination modes representing the modulation of the seasonal cycle by the interannual and decadal modes.
Among the interannual modes, the aforementioned CP mode was particularly active from the late 2000s to the early 2020s, but its activity has significantly diminished in recent years relative to the EP mode.
The latter has remained active since the early 2020s, suggesting that EP ENSO mechanisms are underpinning the current 2026--27 event.

\section{Methods and Data}

\subsection{Koopman and Transfer Operators of Dynamical Systems}
\label{sec:koopman}

Consider a dynamical system with state space $\Omega$ and dynamical flow $\Phi^t\colon \Omega \to \Omega$ such that $\Phi^t(\omega)$ is the state reached at time $t \in \mathbb R$ starting from an initial condition $\omega \in \Omega$.
In the context of this work, $\Omega$ represents the abstract state space of the climate system (possibly extended to include the configuration of external forcings, such as incoming solar radiation) and $\Phi^t$ is the time evolution associated with the primitive operating physics.
The Koopman operator, $U^t$, is a linear transformation induced by the flow $\Phi^t$ that acts on a suitably chosen space of observables, i.e., functions $f(\omega)$ of the state of the system, by composition: $U^t f = f^{(t)}$ where $f^{(t)}$ is the observable defined as $f^{(t)}(\omega) = f(\Phi^t(\omega))$.
For example, a Ni\~no index, generically defined as an average of SST anomalies over a domain in the Pacific, corresponds to a real-valued observable $f\colon \Omega \to \mathbb R$ such that $f(\omega)$ is the value of the index when the climate system is in state $\omega$.
The Koopman-evolved observable $f^{(t)}(\omega)$ for $t>0$ then returns the value of the index at time $t$ in the future given that the climate system has state $\omega$ at time $t=0$.
Thus, one may view a forecasting model for $f$ as an approximation of the Koopman operator acting on it, i.e., $U^t f$.

In general, mathematical well-posedness of this approach requires placing appropriate conditions on the spaces of observables that the Koopman operator is allowed to act on.
A standard choice in statistical modeling of dynamics is to consider a space of observables $\mathcal F'$ consisting of real- or complex-valued functions of the state that are essentially bounded with respect to a reference probability distribution $\mu$ on $\Omega$, playing here the role of a historical climatology.
Essential boundedness means that the modulus $\lvert f(\omega) \rvert$ of every observable $f \in \mathcal F'$ remains below some finite value for all $\omega\in\Omega$, except for a  statistically negligible set of $\omega$.
One then requires that $\mu$ has sufficient regularity so that the Koopman operator $U^t$ acts continuously on  $\mathcal F'$, opening up the possibility to build and analyze predictive models for observables using a large arsenal of linear-operator approximation techniques \cite<e.g.,>{Chatelin11}.

In this setting, it is also natural to consider the action of the dynamics on spaces of measures (e.g., probability distributions) on $\Omega$ which have ``density functions'' with respect to $\mu$.
More precisely, if $\nu$ is a measure, then the Radon--Nikodym derivative $d\nu/d\mu$ is a $\mu$-integrable function $\rho_\nu\colon \Omega \to \mathbb C$ satisfying $\int_\Omega \lvert \rho_\nu \rvert \, d\mu< \infty$.
Denoting the space of all such functions by $\mathcal F$, there exists a unique linear map $P^t\colon \mathcal F \to \mathcal F$, known as the transfer operator, that is related to the Koopman operator via the duality relationship $\int_\Omega f (P^t \rho) \, d\mu = \int_\Omega (U^t f) \rho \, d\mu$ for all functions $\rho \in \mathcal F$ and observables $f \in \mathcal F'$.
In particular, if $\rho$ is a probability density function (PDF; that is, a positive function $\rho\colon \Omega \to \mathbb R$ such that $\int_\Omega \rho \, d\mu = 1$), representing an ensemble of initial conditions in $\Omega$, then $P^t \rho$ corresponds to the PDF of the ensemble after evolution by time $t$ under the dynamics $\Phi^t$.
Thus, methods for ensemble prediction, including classical approaches based on Markov state models \cite{Ulam64}, may be naturally formulated and analyzed using transfer operators.
In modern ergodic theory, transfer and Koopman operators are oftentimes studied on carefully constructed dual pairs $(\mathcal F, \mathcal F')$ of spaces adapted to the dynamics \cite{HofbauerKeller82,GouezelLiverani06,BaladiTsujii07}.

Yet another standard approach is to consider the space of observables formed by square-integrable scalar functions with respect to the climatological distribution $\mu$.
Every element $f$ of this space, which we shall denote by $H$, has finite variance with respect to the climatology, $\int_\Omega \lvert f' \rvert^2 \, d\mu < \infty$, where $f' = f - \mathbb E_\mu[f] \equiv f - (\int_\Omega f \, d\mu)$ are the anomalies of $f$ with respect to $\mu$.
Moreover, $H$ can be equipped with an inner product, $\langle f, g \rangle = \int_\Omega \overline{f}g\, d\mu(\omega)$ where $\overline{f}$ is the complex conjugate of $f$, making it a Hilbert space.
Under the additional assumptions that the dynamics is invertible and the measure $\mu$ is dynamically invariant, the transfer and Koopman operators are well defined as unitary maps $P^t\colon H \to H$ and $U^t\colon H \to H$, respectively, satisfying the duality relations $P^t = U^{-t}$ and $\langle f, P^t g \rangle = \langle U^t f, g \rangle$ for all observables $f, g \in H$.
(Note that the continuous-time flows studied in this work are necessarily invertible.)
Since Hilbert spaces are self-dual, these relations can be seen as a special case of the duality relations mentioned in the previous paragraph, for $\mathcal F = \mathcal F' = H$.
The seminal work of \citeA{Koopman31} and \cite{KoopmanVonNeumann32} addressed precisely this case.

The Hilbert-space structure of $H$ makes this class of spaces a popular choice in numerical approximation methods, including data-driven techniques.
A LIM, for instance, can be viewed as a data-driven approximation of the Koopman operator on $H$ wherein it is assumed that the system is observed by a finite collection of functions $X_1, \ldots, X_d \colon \Omega \to \mathbb R$ (frequently, returning the gridpoint values of a scalar-valued field such as an SST field) that span a finite-dimensional subspace of $H$ that is invariant under the Koopman operator.
Under this assumption, for any time $t \in \mathbb R$ there exists a $d \times d$ matrix $\bm U = [ U_{ij}]$ such that $c^{(t)}_i = \sum_{j=1}^d U_{ij} c_j$ defines the expansion coefficients for $U^t f(\omega) = \sum_{i=1}^d c^{(t)}_i X_i(\omega)$ given that $f(\omega) = \sum_{i=1}^d c_i X_i(\omega)$.
A known limitation of this approach is that, under nonlinear dynamics, $U^t f$ will typically diverge from the linear span of the $X_i$ as the forecast time $t$ grows, leading to approximation errors that cannot be controlled.
It is also frequently of interest to perform prediction of observables whose values $f(\omega)$ are nonlinear functions of the data $X_i(\omega)$, even at time $t=0$.
While LIMs, and the closely related DMD method, have a long history of successful applications in predictive modeling, these issues motivate the use of techniques that approximate the Koopman/transfer operator in richer spaces than the linear span of a fixed set of observation functions.

\subsection{Kernel analog forecasting}
\label{sec:kaf}

Kernel analog forecasting (KAF) \cite{AlexanderGiannakis20} is a data-driven Koopman operator approximation technique that relaxes the aforementioned linearity condition imposed by LIMs (and the closely related DMD approximations).
More specifically, supposing that the hidden system state $\omega \in \Omega$ is observed through a covariate function $X\colon \Omega \to \mathbb R^d$ and the goal is to predict a response $f^{(t)}\colon \Omega \to \mathbb R$ at time $t$ in the future, KAF builds an estimator of the conditional expectation $f^{(t)}_X \colon \mathbb R^d \to \mathbb R$, where $f^{(t)}_X (x) := \mathbb E_\mu[U^t f \mid X = x]$, and uses that as an approximation of the true Koopman evolution $f^{(t)}(\omega) = U^t f(\omega)$ when $x = X(\omega)$.
By classical results in the theory of statistical learning \cite[Proposition~1]{CuckerSmale01}, when $f$ lies in the Hilbert space $\mathcal F$ of observables described in Subsection~\ref{sec:koopman}, the conditional expectation $f^{(t)}_X$ attains the minimal root mean square error (RMSE) among all approximations $\hat f^{(t)}$ of $f^{(t)}$ such that (i) $\hat f^{(t)}$ lies in $\mathcal F$; (ii) $\hat f^{(t)}$ depends on the unobserved state $\omega$ only through the corresponding observations $X(\omega)$, i.e., $\hat f^{(t)}(\omega) = g^{(t)}(X(\omega))$ for some function $g^{(t)}\colon \mathbb R^d \to \mathbb R$.
Equivalently, $\hat f^{(t)}_X(\omega) = f^{(t)}_X(X(\omega))$ is the (unique) orthogonal projection of $f^{(t)}$ onto the closed subspace of $\mathcal F$ spanned by functions of the form $g^{(t)}(X(\omega))$ for some $g^{(t)}\colon \mathbb R^d \to \mathbb R$.
Following \citeA{WangEtAl20}, below we will employ KAF to predict the Ni\~no~3.4 index (treated as an observable $f$, as mentioned in Section~\ref{sec:koopman}), with $X$ given by a lagged history of SST fields sampled in an ENSO-relevant Pacific domain.
Using terminology from the theory of statistical learning, below we will refer to $X$ as the \emph{covariates} and $f^{(t)}$ as the \emph{response}.

KAF builds a data-driven estimator, $\hat f^{(t)}_X \colon \mathbb R^d \to \mathbb R$, of $f^{(t)}_X$ using techniques closely related to kernel ridge regression \cite{ScholkopfSmola01}.
This requires access to a training dataset $\{(x_1, y_1^{(t)}), \ldots, (x_N, y_N^{(t)}) \}$ consisting of pairs of samples $x_n = X(\omega_n)$ and $y_n^{(t)} = f^{(t)}(\omega_n)$ of the observations and time-evolved response, respectively, evaluated on (unobserved) states $\omega_n$ that are sampled according to the climatology.
In what follows, the states $\omega_n$ will be taken from the historical observational record at a monthly sampling interval; that is, we have $\omega_n = \Phi^{n\,\Delta t}(\omega_0)$ for $\Delta t = \qty{1}{\month}$ and some initial state $\omega_0 \in \Omega$.
Moreover, we will consider forecast lead times at monthly increments, $t = r \, \Delta t$ for $r = 0, 1, \ldots$, so the samples $y^{(t)}_n$ may be obtained by time-shifting the time series $y_1^{(0)}, y_2^{(0)}, \ldots$; i.e., $y_n^{(t)} = y_{n+r}$.

To inject dynamical information in the covariates, we use the Takens delay embedding approach \cite{Takens81,SauerEtAl91}. This involves building $X$ from a lagged sequence of snapshots,
\begin{equation*}
  X(\omega) = (h(\omega), h(\Phi^{-\Delta t}(\omega)), \ldots, h(\Phi^{-Q\, \Delta t}(\omega))),
\end{equation*}
where $h\colon \Omega \to \mathbb R^s$ is a snapshot observation map and $Q$ the number of lags.
As noted above, in this work $h(\omega)$ contains the values of the SST field corresponding to climate state $\omega$, sampled at collection of $s$ gridpoints in an Indo-Pacific domain (to be specified in Section~\ref{sec:data} below).
The overall dimension of the delay-embedded data is thus $d = (Q+1)s$.
Note that our definition of $X$ is based on backward delays, allowing real-time evaluation of $X(\omega)$ using past histories of SST snapshots.

Using this data, we (i) build a collection of data-driven basis functions $\phi_0, \ldots, \phi_{L-1} \colon \mathbb R^d \to \mathbb R$; and (ii) for each lead time $t$, compute corresponding projection coefficients $c_0^{(t)}, \ldots, c_L^{(t)}$ of $f^{(t)}$ onto the basis (using \eqref{coeff_formula}), yielding the estimator of $f^{(t)}_X$ as the linear combination
\begin{equation}
  \label{eq:kaf}
  \hat f^{(t)}_X = \sum_{j=0}^{L-1} c_j^{(t)} \phi_j.
\end{equation}
In KAF, the data-driven basis is obtained from the eigendecomposition of an $N \times N$ kernel matrix $\bm K = [K_{mn}]_{m,n=1}^N$, $K_{mn} = k(x_m, x_n)$, associated with a (possibly non-symmetric) kernel function $k\colon \mathbb R^d \times \mathbb R^d \to \mathbb R$ on the covariate space.
When the sampling distribution of the observations $y_n$ is supported on a smooth manifold in $\mathbb R^d$, the kernel matrix $\bm K$ can be used to approximate the heat operator on the manifold \cite<e.g.,>{CoifmanLafon06}.
In that case, the basis functions $\phi_j$ approximate the eigenfunctions of the corresponding Laplace operator, acting as a generalization of Fourier modes to a Riemannian manifold.
Correspondingly, using the $\phi_j$ basis we approximately span the subspace of square-integrable functions on this manifold with an orthogonal set of functions of maximum regularity.

In more detail, we set
\begin{equation}
  \label{eq:kernel_eig}
  \phi_j(x) = \frac{1}{\lambda_j}\sum_{n=1}^N k(x, x_n) \phi_{nj}w_n,
\end{equation}
where (i) $\lambda_j > 0$ are eigenvalues of $\bm K$, indexed by $j = 0, 1, \ldots, N-1$; (ii) $\phi_{nj}$ are components of corresponding right eigenvectors, $\bm \phi_j = (\phi_{1j}, \ldots, \phi_{Nj})^\top \in \mathbb R^N$ with $\bm K \bm \phi_j = \lambda_j \bm\phi_j$; and (iii) $w_n>0$ are weights that orthonormalize the eigenvectors, $\langle \bm \phi_i, \bm \phi_j\rangle_{\bm W} := \bm\phi_i^\top \bm W \bm\phi_j = \delta_{ij}$ with $\bm W$ the $N\times N$ diagonal matrix with diagonal entries $W_{nn} = w_n$.
Furthermore, the kernel $k$ is built by Markov normalization of a strictly positive-definite kernel function $\kappa \colon \mathbb R^d \times \mathbb R^d \to \mathbb R$ using one of the normalization procedures developed in the context of the diffusion maps algorithm \cite{CoifmanLafon06} or related techniques \cite{CoifmanHirn13,BerrySauer16}.
Markovianity of $k$ in conjunction with strict positive-definiteness of $\kappa$ imply that the eigenvalues $\lambda_j$ lie in the interval $(0, 1]$. Moreover, the largest eigenvalue is a simple eigenvalue equal to 1, its corresponding eigenvectors have constant elements, and the weights $w_n$ form an eigenvector of $\bm K^T$ with eigenvalue 1, i.e., $\bm K^T \bm w = \bm w $ where $\bm w = (w_1, \ldots, w_N)$.
By convention, we order the eigenvalues $\lambda_j$ in decreasing order, so that $1 = \lambda_0 > \lambda_1 \geq \lambda_2 \geq \cdots \lambda_{N-1} > 0$.
Moreover, we normalize the weights $w_n$ such that $\sum_{n=1}^N w_n = 1$. This means that the top eigenvector of $\bm K$ may be chosen to be $\bm \phi_0 = (1, \ldots, 1)^\top$ so that $\phi_0$ is the constant function $\phi_0(x) = 1$.

As a prototypical example for $\kappa$, we mention here the Gaussian radial basis function (RBF) kernel, $\kappa(x, x') = e^{-\lVert x - x' \rVert^2 / \epsilon^2}$, where $\lVert \cdot \rVert$ is the Euclidean norm on $\mathbb R^d$ and $\epsilon >0$ a tunable bandwidth parameter.
Following \citeA{FroylandEtAl21}, in the numerical experiments below we use an anisotropic generalization of the Gaussian RBF \cite{Giannakis15,BerryHarlim16} which has been shown to be effective in capturing informative basis vectors from SST fields spanning seasonal to decadal timescales \cite{SlawinskaGiannakis17,GiannakisSlawinska18}.
The bandwidth parameter $\epsilon$ is tuned automatically using a variant of the approach proposed by \citeA{CoifmanEtAl08} and \citeA{BerryHarlim16}.

Having determined the basis functions $\phi_j$, we compute the corresponding expansion coefficients $c_j^{(t)}$ via the regression formula
\begin{equation}
  \label{coeff_formula}
  c_j^{(t)} = \langle \bm \phi_j, \bm y^{(t)} \rangle_{\bm W} = \bm\phi_j^\top \bm W \bm y^{(t)},
\end{equation}
where $\bm y^{(t)} = (y^{(t)}_1,\ldots, y^{(t)}_N)^\top \in \mathbb R^N$ is the $N$-dimensional column vector holding the training data for the response $f^{(t)}$.
The KAF estimator $\hat f^{(t)}_X$ from~\eqref{eq:kaf} then converges to the conditional expectation $f^{(t)}_X$ in a double limit of large data, $N\to \infty$, and infinitely many basis functions, $L \to \infty$ \cite{AlexanderGiannakis20}.
Note that, in general, the basis functions $\phi_j(x)$ are nonlinear functions of $x$, and correspondingly $\hat f^{(t)}_X(x)$ also depends nonlinearly on the input data.

\subsection{Spectral decomposition of Koopman and transfer operators}

In addition to predictive modeling, Koopman and transfer operators have many useful spectral properties, making them well-suited for extraction of dynamical features from time series data such as  almost-invariant sets and approximately cyclical observables with slow decay of correlations.
First, if the space of observables $\mathcal F'$ contains the function $1_\Omega \colon \Omega \to \mathbb R$ equal to 1 for every state $\omega \in \Omega$, then every Koopman operator $U^t \colon \mathcal F' \to \mathcal F'$ has $1_\Omega$ as an eigenfunction with corresponding eigenvalue equal to 1,  $U^t 1_\Omega = 1_\Omega$.
More generally, a nonzero characteristic function $1_S \in \mathcal F'$ of a set $S \subseteq \Omega$ is an eigenfunction of $U^t$ with eigenvalue 1 if and only if $S$ is a backward-invariant set, $\Phi^{-t}(S) \subseteq S$.
Meanwhile, from the dual perspective of transfer operators, every invariant PDF $\rho \in \mathcal F$ (i.e., a PDF $\rho$ satisfying $\int_{\Phi^{-t}(S)} \rho\,d\mu = \int_S \rho \, d\mu$ for every measurable set $S \subseteq \Omega$) is an eigenfunction of the transfer operator $P^t \colon \mathcal F \to \mathcal F$ has an eigenvalue 1 with $\rho$ as a corresponding eigenfunction.
Moreover, the support, $S_\rho$, of that probability distribution (loosely speaking, the set of points in $\Omega$ whose every neighborhood has positive probability mass with respect to $\rho$) is a forward-invariant set, $\Phi^t(S_\rho) \subseteq S_\rho$.
These properties of eigenfunctions of transfer and Koopman operators, respectively, have been leveraged in numerical techniques for identifying invariant measures \cite{Ulam64,Li76,DellnitzJunge99,DellnitzEtAl01} or partitioning the state space $\Omega$ into ergodic invariant sets \cite{MezicWiggins99,Mezic05}.

Beyond fixed points (i.e., eigenfunctions with corresponding unit eigenvalues), spectral decomposition techniques for transfer and Koopman operators seek to identify distinguished observables with well-defined characteristic decay rates and/or oscillatory frequencies.
For transfer/Koopman operators defined on pairs $(\mathcal F, \mathcal F')$ of dual spaces, these quantities are usually studied by means of cross-correlation functions.
For example, in the setting of Section~\ref{sec:koopman}, where the transfer operator $P^t \colon \mathcal F \to \mathcal F$ and the Koopman operator $U^t \colon \mathcal F' \to \mathcal F'$ act on spaces of integrable and essentially bounded functions, respectively, the time-$t$ cross-correlation function between density $\rho \in  \mathcal F$ and observable $f \in \mathcal F'$ is given by
\begin{equation}
  \label{eq:cross_corr}
  C_{\rho f}(t) = \int_\Omega \overline{(P^t \rho)} f \, d\mu \equiv \int_\Omega \overline{\rho} (U^t f) \, d\mu.
\end{equation}
Then, for every eigenfunction $\zeta \in \mathcal F'$ of $U^t$ corresponding to an isolated eigenvalue $\Lambda^t \in \mathbb C$ there is an eigenfunction $u \in \mathcal F$ of $P^t$ with corresponding eigenvalue $\overline{\Lambda^{t}}$ such that $C_{u \zeta}(t) = \Lambda^{t}$.
Moreover, the eigenvalue and the correlation function take the form $\Lambda^t = C_{u\zeta}(t) = e^{(\beta + i \alpha)t}$, where $\alpha, \beta \in \mathbb R$ are the oscillatory frequency and growth rate, respectively, corresponding to the pair $(u,\zeta) \in (\mathcal F, \mathcal F')$.
In this example, $P^t$ and $U^t$ are both contractive, and thus $\beta$ is non-positive with its modulus $\lvert \beta \rvert$ representing the decay rate of $(u,\zeta)$.
In general, methods to compute such spectral data, or approximations thereof, generally fall into two categories, largely depending on the spaces $\mathcal F$ and $\mathcal F'$ where Koopman and transfer operators act, respectively.

\subsubsection{Techniques based on quasi-compactness}

In the first approach, which has been more prevalent in the transfer operator literature, one identifies a space $\mathcal F$ such that the operator $P^t$ is quasi-compact, i.e., the spectrum splits into a peripheral component consisting of a finite number of eigenvalues with moduli $\lvert \Lambda^t_i \rvert$ bounded away from 0, and an essential component contained in a disk centered at the origin, of radius strictly less than 1, where the spectrum can be arbitrarily complex (consisting, e.g., of a continuum).
For example, for certain classes of dynamical systems such as expanding maps, the transfer operator is quasicompact on spaces of functions of bounded variation inside the space of integrable functions (intuitively, functions of bounded variation cannot oscillate too ``wildly'').
Then, real eigenvalues $\Lambda^t$ in the peripheral spectrum with moduli near 1 identify, through the positivity and negativity sets of the corresponding eigenfunctions, almost-invariant sets under the dynamics \cite{DellnitzEtAl00}.
Under more general hyperbolic dynamics, the transfer operator is known to be quasicompact on spaces of distributions adapted to the expanding and contracting directions in phase space $\Omega$ (more precisely, the unstable and stable foliations, respectively) \cite{HofbauerKeller82,GouezelLiverani06,BaladiTsujii07}.
Then, eigendistributions of the transfer operator with real corresponding eigenvalue close to 1 reveal almost-invariant geometric structures in the phase space through a suitable ``unwrapping'' procedure \cite{Froyland08}.
In the case of complex eigenvalues with $\lvert \Lambda^t \rvert \approx 1$, eigenfunctions/eigendistributions of quasicompact transfer operators identify almost-periodic structures \cite{DellnitzJunge99,FroylandEtAl14b}.

\subsubsection{Techniques based on unitarity}
\label{sec:unitarity}

The second approach, which is more common in the  Koopman operator literature, is to consider the unitary Koopman/transfer operators on the Hilbert space $H$ of square-integrable observables introduced in Section~\ref{sec:koopman}, under measure-preserving, invertible, ergodic dynamics; e.g., \citeA{Mezic05}, \citeA{OttoRowley21}, \citeA{Colbrook24}, and references therein.
By unitarity, for any time $t$, the spectrum of the Koopman operator $U^t : H \to H$ is a subset of the unit circle, $S^1\subset \mathbb C$, in the complex plane; i.e., every element $\Lambda^{t}$ of the spectrum has unit modulus $\lvert \Lambda^t \rvert = 1$.

Here, we focus on continuous-time dynamics, where the unitary Koopman group $\{ U^t\}_{t \in \mathbb R}$ can be completely characterized by its infinitesimal generator, $V$.
The latter is defined by
\begin{equation*}
  V f = \lim_{t\to0} \frac{U^t f - f}{t}
\end{equation*}
for all observables $f \in H$ for which the limit exits.
Intuitively, $V$ implements a directional derivative along the orbits in the space of observables $\mathcal F$ under the Koopman group.
By Stone's theorem on 1-parameter unitary groups, the generator $V$ is a skew-adjoint operator, $V^* = -V$, that reconstructs the unitary Koopman group by exponentiation, $U^t = e^{tV}$, analogously to how exponentiation of an anti-Hermitian matrix, $\bm A = [A_{ij}]$ with $A_{ji} = -\overline{A_{ij}}$, generates a unitary matrix group, $\bm U^t = e^{t \bm A}$.
In particular, the spectrum of $V$ is a subset of the imaginary line in the complex plane, which may view here as the frequency domain.
Moreover, every eigenfunction $\zeta_m \in H$ of $V$ with corresponding eigenfrequency $\alpha_m \in \mathbb R$ (i.e., $V\zeta_m = i \alpha_m \zeta_m$) is an eigenfunction of $U^t$ with corresponding eigenvalue $\Lambda^t = e^{i \alpha_m t}$.
It further be shown that all eigenvalues $i\alpha_m$ of $V$ are simple (i.e., they have multiplicity 1), and the corresponding eigenfunctions $\zeta_m$ can be chosen as orthonormal, unimodular functions.
That is, $\langle \zeta_l, \zeta_m \rangle = \delta_{lm}$ and $\lvert \zeta_m(\omega) \rvert = 1$ for all states $\omega \in \Omega$ except from a statistically insignificant set.
See, e.g., Chapter~3 of \citeA{Walters81} for further details on these standard results.

On the basis of the above, we may view each Koopman eigenfunction as defining a coordinate $\zeta_m \colon \Omega \to \mathbb C$ to a complex phase space that evolves as a simple harmonic oscillator with angular frequency $\alpha_m$, i.e., $U^t \zeta_m(\omega) = \zeta_m(\Phi^t(\omega)) = e^{i\alpha_m t} \zeta_m(\omega)$.
Importantly, this property holds even if the dynamics $\Phi^t$ on $\Omega$ exhibits oscillations at incommensurate and/or state-dependent frequencies.
See \citeA{FroylandEtAl21} for an example illustrating how Koopman operator eigenfunctions naturally rectify the ENSO lifecycle, accounting for time-asymmetry between El Ni\~no to La Ni\~na and El Ni\~no to La Ni\~na transitions.
Another key property of Koopman operator eigenfunctions of measure-preserving ergodic flows is that products, $\zeta_l \zeta_m$, of two eigenfunctions $\zeta_l$ and $\zeta_m$ with corresponding eigenfrequencies $\alpha_l$ and $\alpha_m$, respectively, are again eigenfunctions, with corresponding eigenfrequencies equal to the sum $\alpha_l + \alpha_m$.
Thus, $U^t$ either has only the zero eigenfrequency, $\alpha_0 = 0$, corresponding to the constant eigenfunction $\zeta_0 = 1_\Omega$, or it has countably infinitely many eigenfrequencies $\alpha_m$ with corresponding eigenfunctions $\zeta_m$ that can be indexed by integers $m \in \mathbb Z$ such that $\zeta_{-m} = \overline{\zeta_m}$ and $\alpha_{-m} = - \alpha_m$.
These spectral properties of Koopman operators provide theoretical justification for frequency cascades generated by the seasonal cycle and ENSO, known as combination modes \cite{StueckerEtAl13,StueckerEtAl15}, which have been shown to play an important role in mechanisms underpinning ENSO's seasonality \cite{McGregorEtAl12}.

A useful aspect of working with unitary Koopman and transfer operators as outlined above is that the well-definition of these operators depends on relatively mild assumptions on the dynamics such as existence of ergodic invariant measures---this is particularly relevant in real-world applications where one typically has limited knowledge, or control, of properties such as uniform hyperbolicity required for quasicompactness.
At the same time, the spectrum of general unitary operators may be too coarse, typically comprising the entire unit circle.
Indeed, even for simple examples such as harmonic oscillators with two incommensurate frequencies, the set of eigenfrequencies $\alpha_m$ is a dense subset of the real line.
Since the spectrum of $U^t$ contains the closure of the set of eigenvalues $e^{i\alpha_m t}$, this means that aside from exceptional values of $t \in \mathbb R$, the spectrum of $U^t$ is the entire unit circle.
When the system has so-called weak-mixing observables, i.e., observables $f \in H$ such that the cross-correlation function $C_{\rho f}(t)$ from~\eqref{eq:cross_corr} decays to 0 in a time-averaged sense for every $ \rho \in H$,
\begin{equation}
  \label{eq:weak_mixing}\lim_{T\to\infty}\frac{1}{T} \int_0^T \lvert C_{\rho f}(t) \rvert \, dt =0,
\end{equation}
the set of Koopman eigenfunctions $\zeta_m$ does not form an orthonormal basis for the full Hilbert space $H$, but only for a subspace \cite{Halmos56}.
For systems with weak-mixing dynamics, \eqref{eq:weak_mixing} holds for \emph{any} observable $f \in H$ that has zero mean with respect to $\mu$, and as a result, $V$ does not have any nonzero eigenfrequencies and nonconstant eigenfunctions.
This class includes many examples of chaotic dynamical systems exhibiting exponential decay of correlations.

In the face of these theoretical obstacles, a major focus of data-driven Koopman operator methods in the past years \cite<e.g.,>{KordaEtAl20,DasEtAl21,ColbrookTownsend24,GiannakisValva24} has been to consistently approximate their continuous spectral measures, and extract approximate eigenfunctions $\zeta_m \in H$, with high cyclicity and slow decay of correlations $C_{\zeta_m\zeta_m}(t)$.
Typically, the $\zeta_m$ are obtained by solving an eigenvalue problem for a perturbation of the Koopman operator $U^t$ that has discrete spectrum; e.g., by smoothing using a kernel integral operator.
The goal is that $\zeta_m$ and its corresponding eigenvalue $\Lambda^t = e^{(\beta_m + i \alpha_m)t}$ satisfy an approximate eigenvalue equation for the true Koopman operator, i.e.,
\begin{equation}
  \label{eq:approx_koopman}
  \lVert U^t \zeta_m - e^{(\beta_m + i \alpha) t} \zeta_m \rVert < \epsilon \lVert \zeta_m \rVert
\end{equation}
for all times $\lvert t \rvert \leq \mathcal T$, where $\lVert \cdot \rVert$ denotes the norm of $H$, $\epsilon \ll 1$, and $\mathcal T$ is large compared to the oscillatory period $2\pi / \alpha_m$.
In such cases, the time-correlation function for $\zeta_m$ satisfies
\begin{equation}
  \label{eq:corr_koopman}
  C_{\zeta_m \zeta_m}(t) = e^{(\beta_m + i\alpha_m)t} + O(\epsilon),
\end{equation}
uniformly over $\lvert t \rvert \leq \mathcal T$.
In climate applications, such approximate Koopman eigenfunctions include fundamental cycles such as ENSO, MJO, and the QBO, as well as their interactions with the seasonal cycle represented by combination modes \cite{GiannakisEtAl15,SlawinskaGiannakis16,FroylandEtAl21,LintnerEtAl23,FroylandEtAl24,ValvaGerber25,LorenzoSanchezEtAl26}.

\subsection{Data-driven spectral decomposition by diffusion regularization}
\label{sec:diffusion_reg}

In this work, we employ the data-driven Koopman eigendecomposition technique developed in \citeA{GiannakisEtAl15,GiannakisEtAl19} and employed in \citeA{FroylandEtAl21,FroylandEtAl24} to compute eigenfunctions from monthly-averaged Indo-Pacific SST fields.
In this approach, the skew-adjoint Koopman generator $V$ from Section~\ref{sec:unitarity} is perturbed by adding to it a multiple of a self-adjoint diffusion operator $\Delta$, leading to a one-parameter family of operators $V_\tau = V - \tau \Delta$, where $\tau >0$ controls the strength of diffusion.
Here, $\Delta$ is a positive-definite operator akin to a Laplacian, whose role is to regularize the spectrum of $V$, so that the perturbed generator $V_\tau$ is dissipative and has discrete spectrum.
The eigenfunctions, $\zeta_m$, of $V_\tau$ then play the role of approximate eigenfunctions of $V$, and the corresponding eigenvalues, $\gamma_m \in \mathbb C$, determine the corresponding growth rates and oscillatory frequencies through $\beta_m = \Real \gamma_m$ and $\alpha_m = \Imag \gamma_m$, respectively.
Note that $\beta_m$ is non-positive by positive-definiteness of $\Delta$ and skew-adjointness of $V$.

Let $\varphi_j \colon \Omega \to \mathbb R$ be the pullbacks of the basis functions from Section~\ref{sec:kaf} onto state space, i.e., $\varphi_j(\omega) = \phi_j(X(\omega))$.
To compute the eigenpairs $(\gamma,\zeta_m)$ numerically, we select an approximation space dimension $L \in \mathbb N$, and build $L \times L$ matrices $\bm V = [V_{ij}]_{i,j=1}^L$ and $\bm \Delta = [\Delta_{ij}]_{i,j=1}^L$, whose elements $V_{ij}$ and $\Delta_{ij}$ are approximations of the matrix elements $\langle \varphi_i, V \varphi_j \rangle$ and $\langle \varphi_i, \Delta \varphi_j \rangle$ of the generator and the diffusion operator in the $\varphi_j$ basis of $H$, respectively. Details on the computation of these matrices are included in \ref{app:generator_approx}.
Solving the matrix eigenvalue problem $\bm V_\tau \bm c_m = \gamma_m \bm c_m$ for the regularized generator matrix $\bm V_\tau = \bm V - \tau \bm \Delta $ then yields the approximate generator eigenvalues $\gamma_1, \ldots, \gamma_L \in \mathbb C$ and the expansion coefficients of $\zeta_1, \ldots, \zeta_m$ with respect to the $\phi_j$ basis of $H$ from the corresponding eigenvectors $\bm c_1, \ldots, \bm c_L \in \mathbb C^L$.
That is, we have
\begin{equation}
  \label{eq:generator_eig}
  \zeta_m = \sum_{j=1}^L c_{jm} \varphi_j,
\end{equation}
where $(c_{1m}, \ldots, c_{Lm})^\top = \bm c_m$ and the eigenvectors $\bm c_m$ are normalized to unit Euclidean norm.
With this normalization of $\bm c_m$, the $N$-dimensional vectors $\bm \zeta_m = (\zeta_m(\omega_1), \ldots, \zeta_m(\omega_N))^\top \in \mathbb C^N$ formed by evaluation of $\zeta_m$ on the training states $\omega_1, \ldots, \omega_N$ in $\Omega$ have unit norm with respect to the weighted inner product from Section~\ref{sec:kaf}, i.e., $ \langle \bm \zeta_m, \bm \zeta_m \rangle_{\bm W} = 1$.
Note, however, that aside from special cases such as $\Delta$ commuting with $V$, the eigenvectors $\zeta_m$ are not mutually orthogonal.
Since the basis functions $\varphi_j \colon \Omega \to \mathbb R$ are pullbacks of basis functions $\phi_j \colon \mathbb R^d \to \mathbb R$ on the covariate space $\mathbb R^d$ (see Section~\ref{sec:kaf}), the eigenfunctions $\zeta_m$ have the same property; i.e., knowledge of $x = X(\omega) \in \mathbb R^d$, as opposed to the full states $\omega \in \Omega$, is sufficient to evaluate $\zeta_m(\omega)$.
It should also be kept in mind that $\beta_m$ and $\alpha_m$ are growth rates and oscillatory frequencies, respectively, of $\zeta_m$ with respect to the semigroup of operators $U^t_\tau = e^{t V_\tau}$ generated by $V_\tau$ for $t \geq 0$, and not with respect to the unitary group of Koopman operators $U^t = e^{tV}$ generated by $V$.

As mentioned in Section~\ref{sec:koopman}, our goal is to identify eigenpairs $(\gamma_m,\zeta_m)$ of $V_\tau$ that behave as approximate Koopman eigenpairs, in the sense of~\eqref{eq:approx_koopman} and~\eqref{eq:corr_koopman} holding for small $\epsilon$.
To that end, we order by convention $(\gamma_1, \zeta_1), \ldots, (\gamma_L, \zeta_L)$ in decreasing order of the corresponding growth rates, $\beta_1, \ldots, \beta_L$.
For the class of techniques summarized in this section, this is equivalent to ordering in increasing order of a Dirichlet energy measuring the spatial variability of $\zeta_m$ as a function on the state space $\Omega$; see \ref{app:diffusion}.
Empirically, we find that ordering by growth rate or Dirichlet energy is an affective approach for identifying numerical eigenfunctions $\zeta_m$ with approximate Koopman eigenfunction behavior for low values of the tolerance $\epsilon$.
This behavior is also supported theoretically in certain cases; e.g., \citeA[Section~4.4]{Giannakis19}, \citeA[Corollary~3]{DasEtAl21}, and \citeA{CastroFroyland26}.

\subsection{Koopman modes}

The eigenfunctions $\zeta_j$ have associated spatial patterns given by projection of user-selected observables onto them. In the Koopman operator literature, these patterns are known as Koopman modes \cite{RowleyEtAl09}, and they play an analogous role to EOFs associated with eigenvectors of covariance operators.

Let $Y\colon \Omega \to \mathbb R^s$ be a vector-valued observable sampled on a collection of $s$ gridpoints.
For example, in the experiments described in Section~\ref{sec:koopman_results} below, $Y$ will be one the global SST, \qty{10}{\meter} zonal wind, \qty{200}{\hecto\pascal} geopotential height, and total precipitation fields, sampled on uniform longitude--latitude grids.
To compute the Koopman modes associated with $Y$ and eigenfunctions $\zeta_1, \ldots, \zeta_m$, denoted by $Z_{Y,1}, \ldots, Z_{Y,m} \in \mathbb R^s$, respectively, we begin by computing the biorthonormal vectors $\bm{c'}_1, \ldots, \bm{c'}_L \in \mathbb C^L$ associated with the coefficient vectors $\bm c_1, \ldots, \bm c_L$ from Section~\ref{sec:diffusion_reg}.
The $\bm{c'}_m$ are defined uniquely from the relations ${\bm{c'}_l}^\dag \bm c_m = \delta_{lm}$, where $(\cdot)^\dag$ denotes the complex-conjugate transpose of column vectors.
Equivalently, we have $\bm{c'}_l = \bm c_l {\bm G}^{-1}$, where $\bm G = [G_{ij}]_{i,j=1}^L$ is the Gram matrix associated with $\bm c_1, \ldots, \bm c_L$, with matrix elements $G_{ij} = \bm c_i^\dag \bm c_j$.

Next, using the $\bm{c'}_l := (c'_{1l}, \ldots, c'_{Ll})^\top$, we form the vectors $\bm{\zeta'}_1, \ldots, \bm{\zeta'}_L \in \mathbb C^N$ where $\bm{\zeta'}_l = \sum_{i=1}^L c'_{il} \bm \phi_i$.
These vectors are biorthonormal to eigenvectors $\bm \zeta_1, \ldots, \bm \zeta_L$ with respect to the weighted inner product on $\mathbb C^N$ from Section~\ref{sec:kaf}; that is, $\langle \bm{\zeta'}_l, \bm\zeta_m \rangle_{\bm W} = \delta_{lm}$.
Equivalently, $\bm{\zeta'}_1, \ldots, \bm{\zeta'}_L$ hold the values of dual eigenfunctions $\zeta'_1, \ldots, \bm{\zeta'}_L\colon \Omega \to \mathbb C$, i.e., $ \bm{\zeta'_l} = (\zeta'_l(\omega_1), \ldots, \zeta'_l(\omega_N))^\top$ where $\zeta'_l = \sum_{i=1}^L c'_{il}\varphi_i$.
Letting $\bm Z_i = (Z(\omega_1)_i, \ldots, Z(\omega_N)_i)^\top \in \mathbb R^N$ be the vector formed by the $i$-th component of $Z$, sampled at the states $\omega_1, \ldots, \omega_N \in \Omega$, the Koopman mode, $Z_{Y,m} = (z_{1m}, \ldots, z_{sm})^\top \in \mathbb R^s$, associated with eigenfunction $\zeta_m$ is defined componentwise by the regression coefficients $z_{im} = \langle \bm{\zeta'}_m, \bm Z_i \rangle_{\bm W}$.
Note that we use the dual vectors $\bm{\zeta'}_m$ in  order to account for possible non-orthogonality of the $\bm\zeta_m$.
Moreover, unlike EOFs, the Koopman modes $Z_{Y,1}, \ldots Z_{Y,L}$ are not necessarily mutually orthogonal vectors in $\mathbb R^s$.

We also note that versions of Koopman modes may also be computed by projecting onto the eigenfunctions the observable $Y$ after dynamical evolution, i.e., projecting $\zeta_m$ onto $Y \circ \Phi^t$ for chosen evolution times $t$; see the Methods section in \citeA{FroylandEtAl21}.
The resulting spatio-temporal modes are then analogous to EEOFs and can reveal physically meaningful features such as propagating patterns \cite{SlawinskaGiannakis16,LintnerEtAl23}.
We do not explore these options further here since the snapshot-based Koopman modes are sufficient to interpret the eigenfunctions under consideration in Section~\ref{sec:koopman_results}.

\subsection{Data}
\label{sec:data}

We analyze global, monthly-averaged SST, \qty{10}{\meter} zonal wind, \qty{200}{\hecto\pascal} geopotential height, and total precipitation fields from ERA5 reanalysis \cite{HersbachEtAl20}.
The data span the period January 1940 to August 2026 and are sampled on uniform longitude--latitude grids of \ang{1} resolution.
Various subsets of this data are used as covariates for KAF and computation of Ni\~no~3.4 indices, Koopman eigenfunctions, and associated Koopman modes.

In Section~\ref{sec:kaf_results}, we perform KAF using as the snapshot covariate $h\colon \Omega \to \mathbb R^s$ the SST field over the Ni\~no~3.4 region, \ang{5}N--\ang{5}S, \ang{120}--\ang{170}W \cite{BarnstonEtAl97,Trenberth97}.
The number of gridpoints in this domain is $s=561$.
Moreover, we use the Ni\~no~3.4 index, defined as the 3-month central rolling mean of spatially-averaged SST anomalies of the Ni\~no~3.4 domain, as the predictand, $f$.
SST Anomalies are computed relative to the climatology of the training time interval for each experiment performed.
No preprocessing such as detrending or EOF projection is applied to the covariates $h$.

In Section~\ref{sec:koopman_results}, we compute Koopman operator eigenfunctions with $h$ set to the SST fields over the Indo-Pacific domain \ang{20}N--\ang{60}S, \ang{28}E--\ang{70}W, previously used in \citeA{SlawinskaGiannakis17}, \citeA{GiannakisSlawinska18}, and \citeA{FroylandEtAl21,FroylandEtAl24}.
The number of ocean gridpoints in this domain is $s=\num{19180}$.
Using the extracted eigenfunctions, we compute Koopman modes using global SST, \qty{10}{\meter} zonal wind, \qty{200}{\hecto\pascal} geopotential height, and total precipitation as the response variables, $f$.
Neither of the covariates or responses in these experiments are preprocessed.

\section{Results}

\subsection{Kernel analog forecasting of the Ni\~no~3.4 index}
\label{sec:kaf_results}

We consider three KAF experiments, targeting the 1997--98, 2015--16, and 2026--27 El Ni\~nos.
These experiments are based on training data running up to the January preceding the event; that is, January 1940 to January 1997, January 1940 to January 2015, and  January 1940 to January 2026, respectively for the experiments targeting the 1997--98, 2015--16, and 2026--27 events.
As our covariate $X\colon \Omega \to \mathbb R^d$, we use delay-embedded Ni\~no~3.4 SST fields (see Section~\ref{sec:data}) with $Q=20$ monthly delays.
As noted in Section~\ref{sec:kaf}, our delay embedding is backward-looking to support real-time forecasting.
Our responses, $f^{(t_r)} = U^{t_r}f$, are time-evolved versions of the Ni\~no~3.4 observable, $f\colon \Omega \to \mathbb R$, for monthly increments of the forecast horizon $t_r = r \, \Delta t$ up to $r = 24$ months.
The 1997--98, 2015--16, and 2026--27 experiments use $L=400$, 400, and 512 eigenfunctions for KAF, respectively.
These parameter values were chosen after modest exploration, using the values used by \citeA{WangEtAl20} as a baseline.
We note that a difference between the present study and \citeA{WangEtAl20} is that the latter uses SST fields over the larger Indo-Pacific domain described in Section~\ref{sec:data} for a smaller number of lags ($Q=10$).
Our study thus provides a lower bound on Ni\~no~3.4 index predictability based on time histories of the same SST fields used to define the index.

\begin{figure}
  \includegraphics[width=\linewidth]{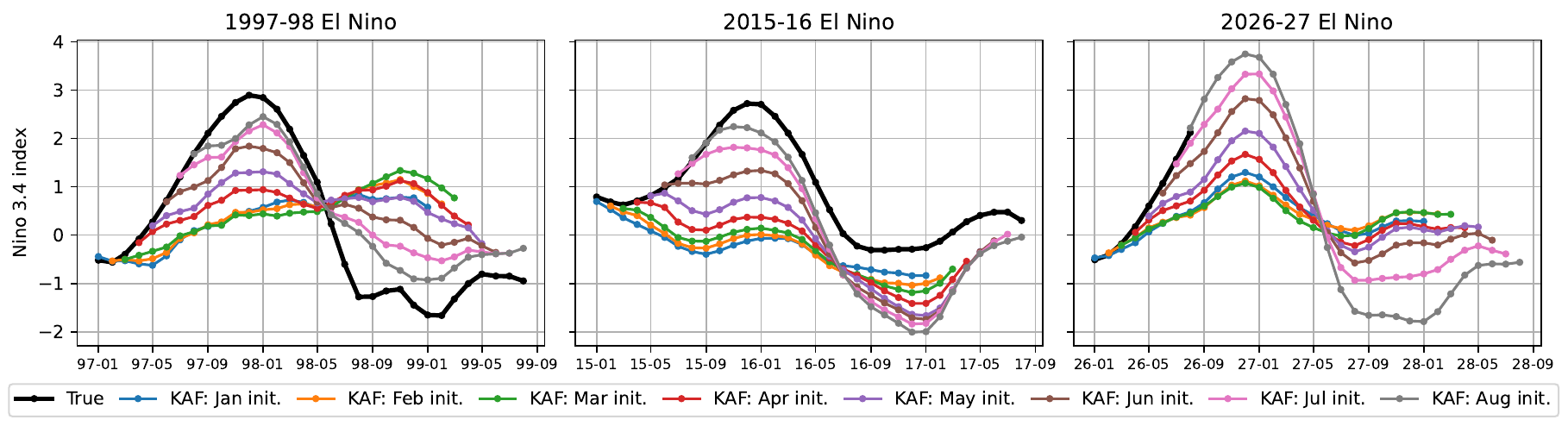}
  \caption{\label{fig:nino34_kaf}Kernel analog forecasting (KAF) of the Ni\~no~3.4 index for the 1997--98 (left column), 2015--2016 (center column), and 2026--27 (right column) El Ni\~nos.
    In each case, the training data runs from January 1940 to January of the year preceding the El Ni\~no peak.
    Colored lines show forecasts initialized from January through August of that year with 24-month forecast horizons, in increments of 1 month. Black lines show the true Ni\~no~3.4 index from the ERA5 reanalysis.}
\end{figure}

Figure~\ref{fig:nino34_kaf} displays representative Ni\~no~3.4 index forecast time series for the 1997--98, 2015--16, and 2026--27 El Ni\~nos (left, center, and right panels, respectively).
Forecasts from eight initial conditions are shown for each event (colored lines), with initialization times starting from January and continuing in monthly increments to the August preceding the event peak. Forecast time horizons span 24 months from initialization.
The true Ni\~no~3.4 time series are also shown when available.

Let us consider first the forecasts of the currently developing 2026--27 El Ni\~no.
Taking the exceedance of the index threshold \qty{0.4}{\celsius} for 6 or more months as the definition of an El Ni\~no event \cite{Trenberth97}, we see from the right panel of Figure~\ref{fig:nino34_kaf} that KAF predicts an El Ni\~no from at least as early as January 2026, with a predicted event peak occurring in December 2026 and Ni\~no~3.4-neutral conditions returning by June 2027.
Notably, prediction of the occurrence of a 2026--27 El Ni\~no does not appear to be affected by a spring predictability barrier \cite{WebsterYang92}, though for the earliest initialization times shown, the amplitude of the event is significantly under-predicted.

In March 2026, the CCSR/IRI Climate Forecasting group at Columbia University reported ENSO predictions from an ensemble of dynamical and statistical models running through January 2027 \cite{CCSR26Oct}.
The KAF results in Figure~\ref{fig:nino34_kaf} with the March 2026 initialization are broadly consistent with the combined model average from the reported CCSR/IRI forecasts (including both dynamical and statistical model) in terms of the predicted index peak.
In fact, the KAF estimate of the index peak sits above the average of the CCSR/IRI statistical model ensemble for the March 2026 initialization.
As the initialization time advances, the predicted maximal Ni\~no index from KAF exhibits a significant increase, reaching almost \qty{4}{\celsius} for the forecast initialized in August 2026 (bottom-right panel).
Meanwhile, the predicted location of the event peak remains steady in December--January.
All forecasts from KAF indicate a return to Ni\~no~3.4-neutral conditions in June 2027, while those initialized in July and August of 2026 yield a La Ni\~na event in fall 2027 to winter 2028.
The return to Ni\~no~3.4-neutral conditions appears to be a particularly robust feature of the forecasts over the examined initialization times, manifested by a ``pinch point'' in the forecast trajectories around June 2027.

Next, we consider the 1997--98 and 2015--16 El Ni\~nos, for which we have full hindcast verification data.  Inspecting the plots in Figure~\ref{fig:nino34_kaf}, it is evident that while the two events developed comparably strong Ni\~no~3.4 peaks at approximately \qty{3}{\celsius}, they also exhibit a major difference: The former started from moderate La Ni\~na in winter of the preceding year (broadly consistent with a canonical 4-year ENSO cycle), whereas the latter started from moderate El Niño conditions.
Indeed, the non-canonical ENSO state ahead of the 2015--16 El Ni\~no in winter 2016 has been attributed to a ``stalled'' El Ni\~no in 2014--15 due to strong easterly wind bursts in summer 2014 by several studies \cite<e.g.,>{LevineMcPhaden16,HuFedorov16}.
Given that, it is perhaps not too surprising that it takes until May 2015 until KAF starts predicting El Ni\~no occurrence in 2015--16 (see the center panel in Figure~\ref{fig:nino34_kaf}).
(By contrast, the forecasts initialized from January through April 2015 exhibit an overall declining Ni\~no~3.4 trajectory, which would be the expected evolution had the 2014--15 El Ni\~no not stalled.)
As the initialization time advances past May 2015, the forecast trajectories shift towards a 2015--16 El Ni\~no, in line with the observations, but they also point towards a significant 2016--17 La Ni\~na which never materialized.
This is again consistent with a hypothetical continuation of the ENSO cycle past the 2014--15 stalled El Ni\~no, as 2016--17 may have been expected to be a La Ni\~na year under a $\simeq \qty{4}{\yr}$ canonical ENSO periodicity.

Meanwhile, the forecasts of the 1997--98 El Ni\~no (see the left panel of Figure~\ref{fig:nino34_kaf}) are able to track a more qualitatively consistent pattern with the true evolution Ni\~no, for both the event itself and the La Ni\~na that followed it in 1998--99.
Compared to 2026--27, the 1997--98 forecasts appear to be more strongly affected by a spring predictability barrier, as the forecasts initialized between January and March 1997 predict a ``delayed El Ni\~no'' in summer 1998.
Deviations of these forecast trajectories from the canonical phase locking of ENSO with the seasonal cycle may be the outcome of activity of ENSO combination modes with periodicities $\frac{1}{1 \pm 0.25} \approx \text{0.8, 1.3}$ years \cite{FroylandEtAl21}.

Overall, among the three Super El Ni\~nos examined, 2026--27 appears to be markedly more predictable at early times with KAF compared to the 1997--98 and 2015--16 events, with the latter clearly being the most challenging to predict from histories of Ni\~no~3.4 SSTs alone.
When assessing differences in skill between the 1997--98 and 2026--27 events, it should be kept in mind that the 2026--27 El Niño is likely aided by almost 20 years of additional training data, which include the 1997-98 and 2015--16 events as Super El Ni\~no analogs.
That being said, the 2026--27 El Ni\~no is a clear outlier in the observational record due to its rapid intensification, which may provide a source of intrinsic predictability.
The fact that this event was well-predicted in advance by an analog approach such as KAF suggest that this intensification is an outcome of relative phasing between modes of variability previously seen in the observational record, rather than a genuinely ``new'' phenomenon.
These considerations motivate the mode decomposition study in Section~\ref{sec:koopman_results} below.

\subsection{Koopman spectral analysis of Indo-Pacific SST fields}
\label{sec:koopman_results}

To identify dynamical similarities and differences between the 1997--98, 2015--16, and 2026--27 El Ni\~nos, we perform Koopman spectral analysis of monthly averaged SST fields over the Indo-Pacific domain (see Section~\ref{sec:data}), using the method described in Section~\ref{sec:diffusion_reg} and \ref{app:generator_approx}.
Our analysis interval is January 1940 to August 2026.

Following \citeA{FroylandEtAl21,FroylandEtAl24}, we use a 4-year delay embedding window ($Q=48$) for computation of the kernel eigenfunctions, $\varphi_j$, and we use the first $L=400$ eigenfunctions $\varphi_1, \ldots, \varphi_L$ for approximation of the generator.
The use of a longer embedding embedding window compared to the $Q=20$ months used in the KAF experiments of \ref{sec:kaf_results} is to improve the efficacy of the basis vectors in spanning approximately invariant subspaces of the Hilbert space $H$ under the Koopman operator $U^t$ up to times $\lvert t \rvert$ comparable to the delay embedding window $Q\, \Delta t$, thus improving the quality of the extracted eigenfunctions.
In particular, it can be shown that the squared distance $\lVert X(\omega) - X(\omega') \lVert^2 = \sum_{r=0}^Q \lVert h(\Phi^{-r\,\Delta t}(\omega) - h(\Phi^{-r\,\Delta t}(\omega') \rVert^2$ between delay-embedded sequences filters out, by time averaging, components of the snapshot observation function $h$ that decorrelate on timescales shorter than the embedding window.
This makes the kernel integral operator used to compute the eigenbasis $\varphi_j$ approximately commute with the Koopman operator, in turn yielding basis vectors $\varphi_j$ spanning approximately Koopman-invariant subspaces on these timescales \cite{DasGiannakis19}.
Thus, by selecting $Q$ such that $Q\,\Delta t = \qty{4}{yr}$ is in the interannual timescale improves the efficiency of our approach to capture ENSO and other phenomena with $\simeq \qty{4}{\yr}$ or longer characteristic decorrelation times.
Besides ENSO, this includes the seasonal cycle (which is perpetually correlated), as well as decadal oscillations and trends.

We compute eigenpairs $(\gamma_1,\zeta_1), \ldots, (\gamma_L,\zeta_L)$ for the approximate generator $V_\tau$ using the regularization parameter $\tau = 0.005$.
As noted in Section~\ref{sec:diffusion_reg}, we order the eigenpairs $(\gamma_m, \zeta_m)$ in increasing order of their corresponding Dirichlet energies, $E_m$.

\begin{figure}
  \centering
  \includegraphics[width=.75\linewidth]{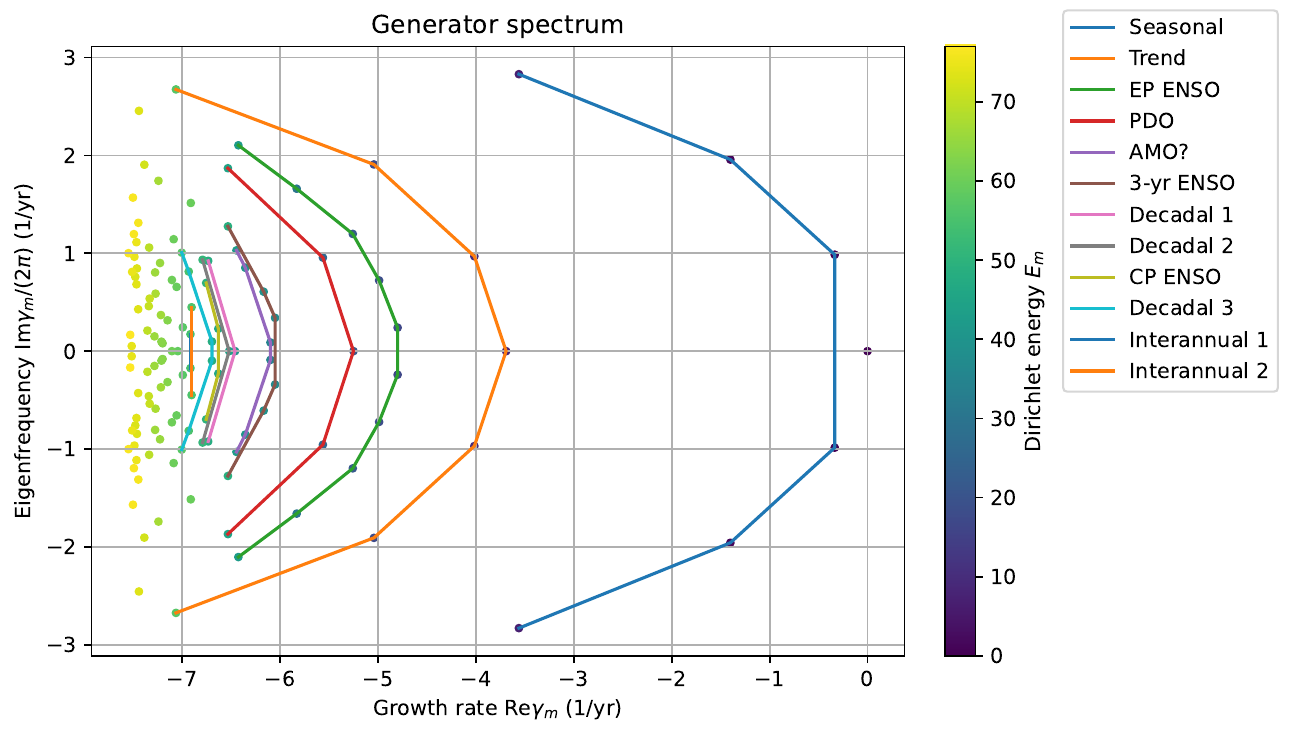}
  \caption{\label{fig:spectra}Real and imaginary parts of the generator eigenvalues $\gamma_m = \beta_m + i \alpha_m$, computed from monthly-averaged Indo-Pacific SST fields spanning January 1940 to August 2026 using a delay-embedding window of $Q=48$ months.
    The imaginary parts, $\alpha_m$, are normalized by $2\pi$ to yield eigenfrequencies in units of $\text{cycles}/\text{year}$.
    The real parts, $\beta_m$, are all negative, with $\lvert \beta_m\rvert$ measuring rate of decay under the dynamics generated by the regularized generator $\bm V_\tau$.
    Eigenvalue markers (dots) are colored by the values of the corresponding Dirichlet energies, $E_m$.
    Colored lines indicate families formed by the leading 60 eigenvalues (ordered in increasing order of $E_m$) related through combination frequencies with the annual cycle.
    Eigenvalues deeper in the spectrum also exhibit combination relationships, but we do not consider them here.
  }
\end{figure}

Figure~\ref{fig:spectra} displays scatterplots of the leading 129 generator eigenvalues $\gamma_m$ on the complex plane, including the 0 eigenvalue $\alpha_0$ with constant corresponding eigenfunctions.
The results are broadly consistent with the generator spectra in \citeA{FroylandEtAl21}, Figure~3(b), which were based on data from the ERSSTv4 reanalysis \cite{HuangEtAl14} over the period January 1970 to February 2020.
In particular, we see that the leading eigenvalues can be organized into  families  whose members, $\gamma_m = \beta_m + i \alpha_m$, are related by approximate linear frequency combinations of the form $\alpha_m \approx l_1 \alpha_{b_1} + l_2 \alpha_{b_2}$, where $l_1, l_2$ are integers and $\alpha_{b_1},\alpha_{b_2}$ are fixed ``base'' frequencies generating the given family.
Physical interpretation of these families is derived on the basis of these frequencies in conjunction with their associated eigenfunction time series and spatial patterns.
The color lines in Figure~\ref{fig:spectra} denote families of eigenvalues associated with the seasonal cycle as well as combinations between the seasonal cycle and (i) climate change trends; (ii) the Pacific Decadal Oscillation (PDO); and (iii) different flavors of ENSO, including Eastern Pacific (EP) and Central Pacific (CP) events.
The spectrum also includes a family with spatial characteristics suggestive of the Atlantic Multidecadal Oscillation (AMO) as well as other interannual to decadal timescale families which we have not directly interpreted.

\begin{figure}
  \centering
  \includegraphics[width=.75\linewidth]{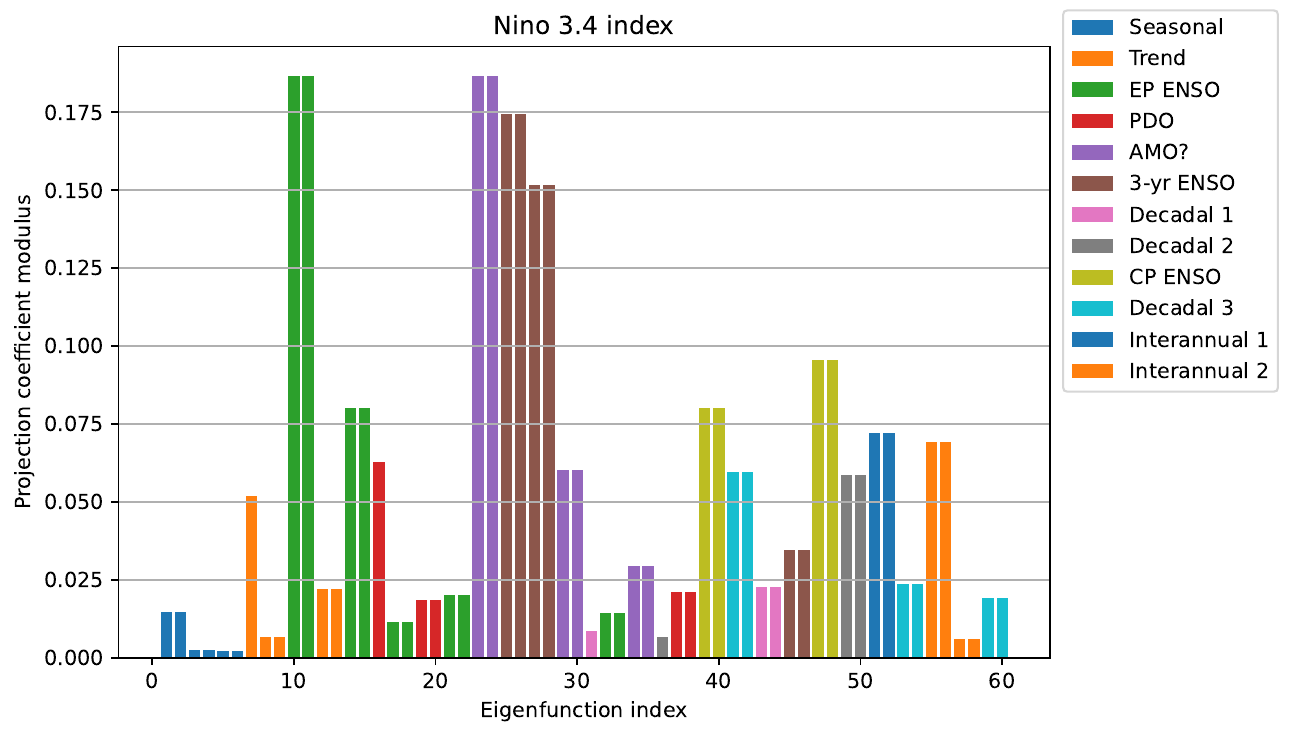}
  \caption{\label{fig:expansion_coeffs}Moduli $a_m = \lvert\langle \bm \zeta_m, \bm f \rangle_{\bm W} \rvert$ of the projection coefficients of the Ni\~no~3.4 index with respect to the Koopman eigenfunctions corresponding to the 60 leading eigenvalues from Figure~\ref{fig:spectra}.
    Bars are colored according to membership of the eigenvalues $\gamma_m$ corresponding to $\zeta_m$ in the combination mode families in Figure~\ref{fig:spectra}.}
\end{figure}

Let, as in Section~\ref{sec:kaf_results}, $f\colon \Omega \to \mathbb R$ denote the observable corresponding to the Ni\~no~3.4 index.
In Figure~\ref{fig:expansion_coeffs} we show a bar chart of the moduli, $a_m$, of the projection coefficients of $f$ onto the leading 60 generator eigenfunctions $\zeta_m$, computed using the formula $a_m = \lvert\langle \bm \zeta_m, \bm f \rangle_{\bm W} \rvert$, and color-coded according to the combination mode families in Figure~\ref{fig:spectra}. Here, $\bm \zeta_m'$ and $\bm f$ are $N$-dimensional column vectors holding the values $\zeta'_m(\omega_n)$ and $f(\omega_n)$ of the dual Koopman eigenfunctions $\zeta'_m$, respectively, on the states $\omega_n \in \Omega$ underlying the training data, and $\bm W$ is an $N\times N$ diagonal matrix ; see Sections~\ref{sec:kaf} and~\ref{sec:diffusion_reg}.
Moreover, since $f$ is real-valued, $a_m$ and $a_{m'}$ are equal whenever $\zeta_m$ and $\zeta_{m'}$ are complex-conjugate pairs of eigenfunctions.

It is clear from Figure~\ref{fig:spectra} that several eigenfunctions contribute significantly to the variability of the Ni\~no~3.4 index.
This is not too surprising, since the Ni\~no~3.4 index is defined simply by an area average of SST anomalies in the Ni\~no~3.4 box, and there are many distinct physical processes with associated SST signals in that region.
In the subsections that follow, we focus on a selection of eigenfunctions, namely the trend, PDO, and EP/CP ENSO eigenfunctions that are particularly relevant to the Super El Ni\~nos studied in this paper.
This is not an exhaustive collection of eigenfunctions that contribute significantly to the Ni\~no~3.4 index---notably, we do not study in detail here the contributions of combination modes, or 3-year ENSO and AMO-like modes.

\subsubsection{Trend and Pacific Decadal Oscillation modes}

We begin by examining the leading two nonconstant eigenfunctions with real corresponding eigenvalues, $\zeta_7$ and $\zeta_{16}$, derived from the 1940--2026 dataset.
As discussed in Section~\ref{sec:koopman}, the level sets associated with the positive and negative values of these eigenfunctions correspond to dynamically almost-invariant sets in the state space $\Omega$.
These sets provide background conditions for ENSO that vary on decadal timescales, and it is therefore natural to consider them in our analysis of Super El Ni\~nos.

\begin{figure}
  \centering
  \includegraphics[width=.8\linewidth]{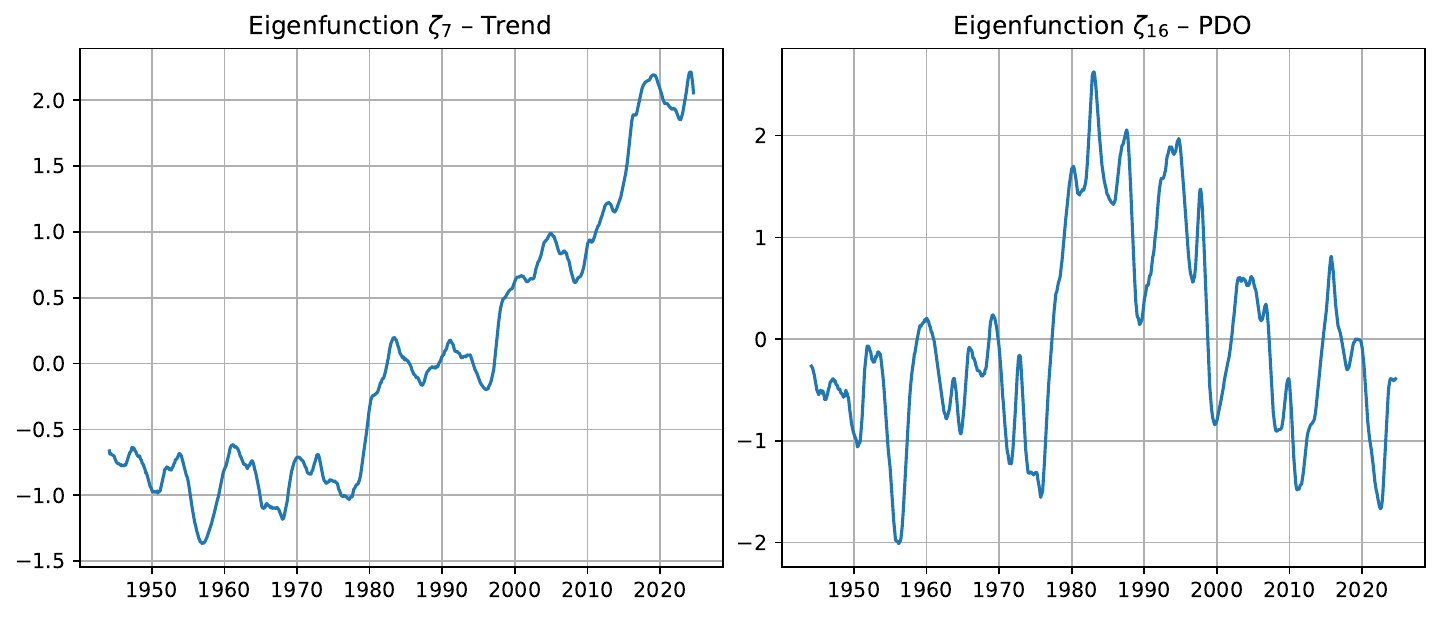}
  \caption{\label{fig:eigs_trend_pdo}Trend eigenfunction, $\zeta_7$ (left), and Pacific Decadal Oscillation (PDO) eigenfunction, $\zeta_{16}$ (right), extracted from monthly averaged Indo-Pacific SST fields spanning January 1940 to August 2026.}
\end{figure}

\begin{figure}
  \centering
  \includegraphics[width=.75\linewidth]{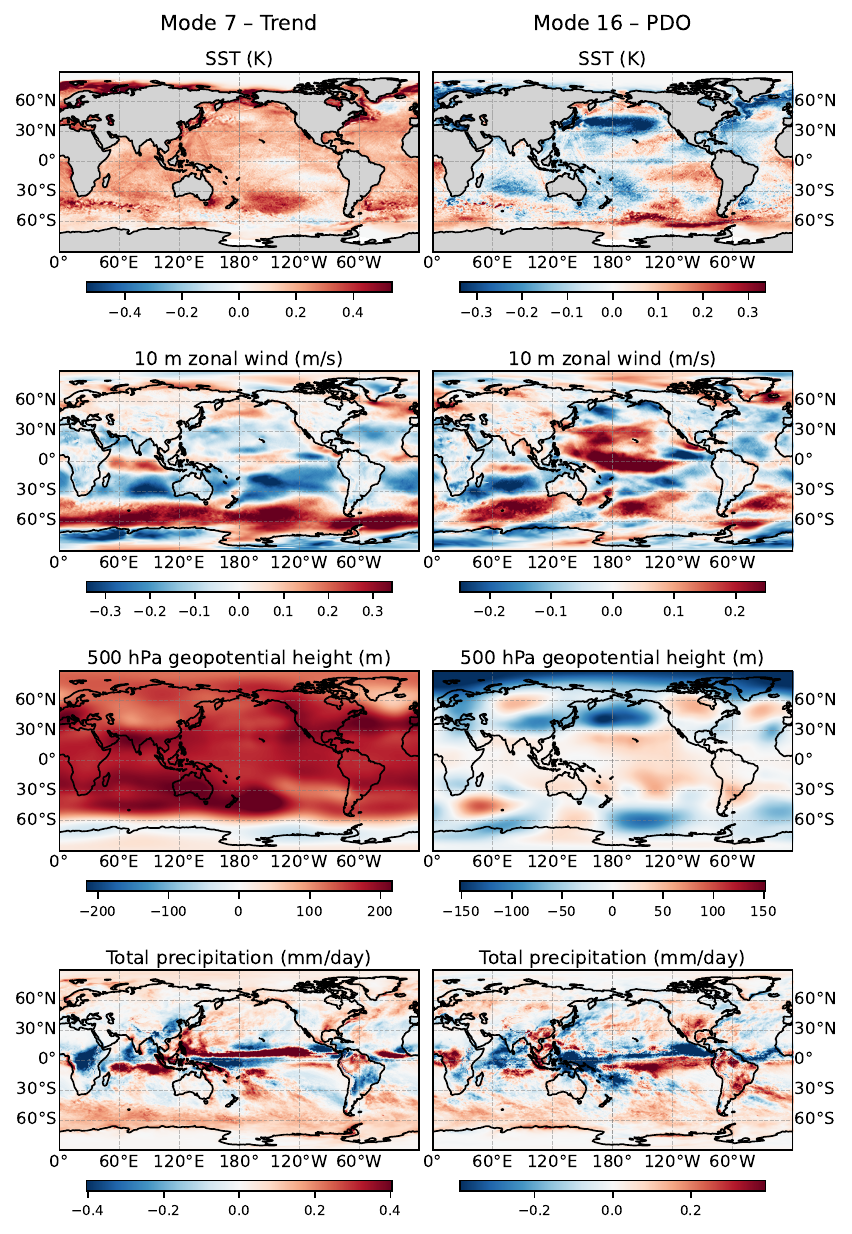}
  \caption{\label{fig:koopman_modes_trend_pdo}Top to bottom: Projections (Koopman modes) $Z_m$ of global SST, \qty{10}{\meter} zonal winds, \qty{200}{\hecto\pascal} geopotential height, and total precipitation onto the trend eigenfunction, $\zeta_7$ (left column), and PDO eigenfunction, $\zeta_{16}$ (right column), from Figure~\ref{fig:eigs_trend_pdo}. }
\end{figure}

Figures~\ref{fig:eigs_trend_pdo} and~\ref{fig:koopman_modes_trend_pdo} display eigenfunction time series for $\zeta_7,\zeta_{16}$ and the corresponding Koopman modes, $Z_7,Z_{16}$, of global SST, \qty{10}{\meter} zonal winds, \qty{200}{\hecto\pascal} geopotential height, and total precipitation, respectively.
The connections between these eigenfunctions with the anthropogenic warming trend over the past eight decades and the PDO, respectively, becomes readily apparent upon inspection of these figures.

First, the time series for $\zeta_7$ in Figure~\ref{fig:eigs_trend_pdo}(left) exhibits an overall decadal secular trend, along with finer-grained features consistent with climate-change trends over the past decades, including relatively rapid warming over both the late 1970s and mid 2010s.
The corresponding spatial patterns in Figure~\ref{fig:koopman_modes_trend_pdo} also exhibit the hallmarks of climate change.
These include (i) widespread positive SST anomalies in most oceans with notable exceptions such as the ``cold blob'' in the subpolar North Atlantic Ocean south of Greenland; (ii) intensification of surface westerly winds over the Southern Ocean associated with the Southern Annular Mode (SAM); and (iii) meridional narrowing and intensification of the ITCZ rain belt over the Tropical Pacific.
The Koopman mode $Z_7$ associated with precipitation features a prominent dry anomaly over the Sahel region.
Due to the structure of the secular trend in the $\zeta_7$ time series (see Figure~\ref{fig:eigs_trend_pdo}), a crude approximation for the gridpoint values of the corresponding precipitation pattern $Z_7$ is that they are given by a difference between the average of total precipitation over the period 1982 to the present (where $\zeta_7$ takes predominantly positive values) and 1944--1982 (where $\zeta_7$ takes predominantly negative values, noting that we ``use up'' the period 1940--1944 in the formation of our first delay-embedding window).
It is thus likely that the dry signal over the Sahel is a manifestation of the great drought that took place there between the late 1960s and 1980s \cite{GianniniEtAl03}.

Meanwhile, the time series for $\zeta_{10}$ is broadly consistent with the evolution of the PDO over the analysis interval \cite{MantuaHare02,NewmanEtAl16}.
Prominent features of the eigenfunction time series in Figure~\ref{fig:eigs_trend_pdo}(right) include a multidecadal negative phase lasting from the 1940s to the mid-1970s, followed by a regime shift to a positive phase lasting through the 1990s, and a predominantly negative phase from the early 2000s to the present, interspersed with shorter-lived positive phases.
The corresponding SST patterns in Figure~\ref{fig:koopman_modes_trend_pdo} are also highly characteristic of the PDO, featuring a wedge-like pattern of anomalies in the eastern Tropical and South Pacific along with a shoehorn-like pattern of opposite-sign anomalies in the Central North Pacific.

As previously mentioned, the trend and PDO eigenfunctions have associated combination modes with the annual cycle and its harmonics.
In this work we do not consider these combination modes further, although it should be kept in mind that they capture important modulating relationships between the seasonal cycle and these low-frequency modes \cite{FroylandEtAl24}.

\subsubsection{El Ni\~no Southern Oscillation modes}

The generator spectra in Figure~\ref{fig:spectra}(left), extracted from the 1940--2026 dataset, feature three leading complex-conjugate pairs of interannual modes: (i) $\{\zeta_{10},\zeta_{11}\}$, with corresponding eigenperiods $T_{10}, T_{11} = \qty{\pm 4.2}{\yr}$; (ii) $\{\zeta_{25}, \zeta_{26}\}$, with corresponding eigenperiods $T_{25},T_{26} = \qty{\pm 2.9}{\yr}$; and (iii) $\{\zeta_{39}, \zeta_{40}\}$, with corresponding eigenperiods $T_{39},T_{40} = \qty{\pm 4.4}{\yr}$.
Here, we focus on the $\{\zeta_{10},\zeta_{11}\}$ and $\{\zeta_{39},\zeta_{40}\}$ pairs as we found them to be the most active during the Super El Ni\~no events under study.
As we will describe in more detail below, these pairs represent EP and CP flavors of ENSO variability.
In \citeA{FroylandEtAl21} a pair of modes with an eigenperiod close to $\{\zeta_{25},\zeta_{26}\}$ was referred to as a ``3-year ENSO'' pair and it was found to contribute non-trivially towards explaining the variability of the Ni\~no~3.4 index; see Figure~\ref{fig:expansion_coeffs}.
In addition, combination modes between these ENSO modes and the annual cycle were found to play an important role in explaining finer-grain features, including the occurrence of double peaks of the Ni\~no~3.4 index during certain events such as the 1982--83 El Ni\~no.

\begin{figure}
  \includegraphics[width=\linewidth]{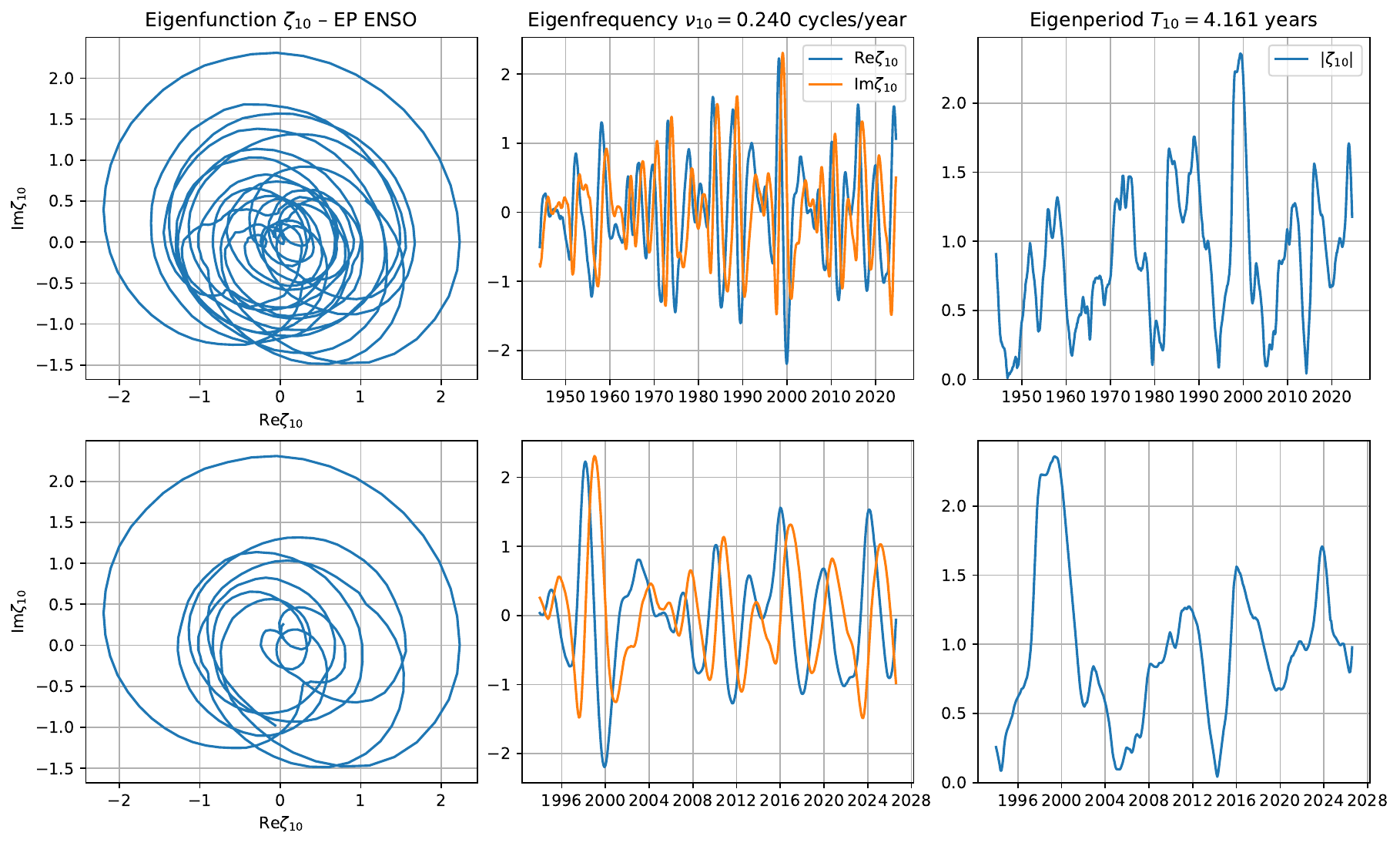}
  \includegraphics[width=\linewidth]{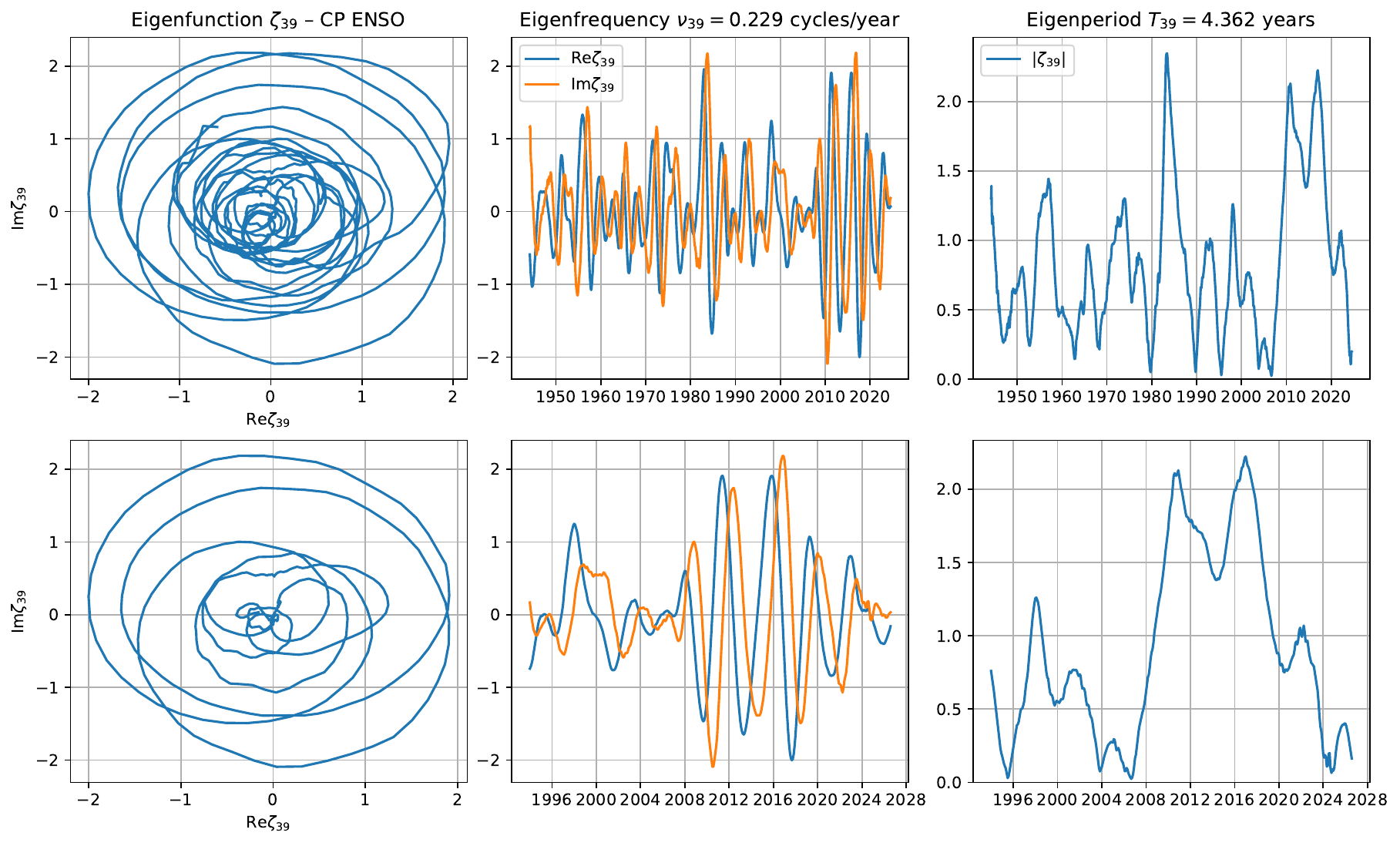}
  \caption{\label{fig:eigs_enso}Eastern Pacific (EP; top two rows) and Central Pacific (CP; bottom two rows) ENSO eigenfunctions corresponding to the generator spectrum in Figure~\ref{fig:spectra}.
    The first and third rows show eigenfunctions over the entire training interval.
    The second and fourth rows show the eigenfunctions computed over a test interval spanning January 1990 to August 2026.}
\end{figure}

Figure~\ref{fig:eigs_enso} displays eigenfunction time series for eigenfunctions $\zeta_{10}$ (top panels) and $\zeta_{39}$ (bottom panels)---these are the positive-frequency members in their respective complex-conjugate pair.
Time series are shown for the entire 1940--2026 analysis interval (first and third rows from the top) as well as the subinterval spanning January 1995 to August 2026 (second and fourth rows) to highlight the Super El Ni\~nos of interest in this paper.
From left to right, we show (i) traceplots of the evolution of the real and imaginary parts of the eigenfunctions, $\zeta_m(t_n)$, in the complex plane; (ii) time series of the real and imaginary parts of $\zeta_m(t_n)$; and (iii) time series of the eigenfunction amplitudes, $\lvert \zeta_m(t_n) \rvert$.

To interpret these results, recall that every normalized complex eigenvector $\bm\zeta_m$ is arbitrary up to multiplication by a phase, $\bm \zeta_m \mapsto e^{i\theta_m}\bm \zeta_m$, where $\theta_m \in [0, 2\pi)$.
Following \citeA{FroylandEtAl21}, we rotate $\zeta_{10}$ and $\zeta_{39}$ by the phase angles $\theta_{10}$ and $\theta_{39}$, respectively, that maximize the correlation between their real parts and the Ni\~no~3.4 index time series.
After this phase rotation, the real parts of $\zeta_{10}$ and $\zeta_{39}$ correspond to Koopman operator analogs of the Ni\~no~3.4 index.
In particular, noting that $\zeta_m(t_n) \equiv \zeta_m(\Phi^{n\,\Delta t}(\omega_0))$ is a function of the delay-embedded sequence $X(\omega_n) = (h(\omega_n), h(\omega_{n-1}, \ldots, h(\omega_{n-Q})))$ of SST snapshots $h(\omega_n), \ldots, h(\omega_{n-Q})$, sampled at times $t_n, \ldots, t_{n-Q}$, respectively, positive (resp.\ negative) values of $\Real\zeta_{10}(t_n)$ or $\Real\zeta_{39}(t_n)$ have associated positive (resp.\ negative) SST anomalies in the Ni\~no~3.4 region.

Next, when an eigenfunction $\zeta_m$ with corresponding eigenfrequency $\alpha_m$ evolves as an approximate Koopman eigenfunction under the \emph{true} dynamics (in the sense of~\eqref{eq:approx_koopman} and~\eqref{eq:corr_koopman} holding for small $\epsilon$), we have $\zeta_m(t_{n+j}) \approx \lvert \zeta_m(t_n) \rvert e^{ij \alpha_m\, \Delta t}$, and the modulus $\lvert \zeta_m(t_n) \rvert$ is a slowly-varying function.
We can then interpret the imaginary part $\Imag \zeta_m$ as leading (if $\alpha_m >0$) or lagging (if $\alpha_m < 0$) the real part by a quarter of the  period $T_m = 2 \pi / \alpha_m$; i.e., a $\pm\ang{90}$ phase shift in the oscillation.
Correspondingly, when $\zeta_m$ behaves as an approximate Koopman eigenfunction, the modulus $\lvert\zeta_m(t_n)\rvert = \sqrt{(\Real \zeta_m(t_n))^2 + (\Imag \zeta_m(t_n))^2} \approx \sqrt{(\Real \zeta_m(t_n))^2 + (\Real \zeta_m(t_n + \frac{T_m}{4}))^2 }$ is a measure of the strength of the oscillation represented by the real part of the eigenfunction over a quarter of its period.
Thus, we interpret $\lvert \zeta_m(t_n) \rvert$ not merely as a measure of instantaneous strength of the oscillation described by $\Real\zeta_m(t_n)$ at time $t_n$, but as a measure of strength \emph{and} phase coherence over a quarter period---this is approximately \qty{1}{\yr} in the case of $\zeta_{10}$ and $\zeta_{39}$.
As noted in Section~\ref{sec:koopman}, if $\zeta_m$ were an exact Koopman eigenfunction associated with a measure-preserving ergodic system, $\lvert\zeta_m(t_n)\rvert$ would be constant, indicating a perfectly coherent harmonic oscillation for $\Real\zeta_m(t)$.

With these observations in mind, the results in Figure~\ref{fig:eigs_enso} are consistent with $\zeta_{10}$ and $\zeta_{39}$ behaving as approximate Koopman eigenfunctions with interannual corresponding eigenperiods in the range expected for ENSO.
Notably, the traceplots of $\zeta_{10}$ and $\zeta_{39}$ in the complex plane (left column) exhibit a predominantly circular motion (in the counter-clockwise sense, since $\alpha_{10},\alpha_{39}>0$), with slower amplitude modulation.
Moreover, their real and imaginary parts (center column) maintain a quarter-period phase difference, with $\Real \zeta_m(t_n)$ leading $\Imag \zeta_m(t_n)$ to a good approximation.

Another key aspect of these eigenfunctions is that their moduli, $\lvert \zeta_m \rvert$, undergo decadal oscillations that correlate with particular strong El Ni\~no/La Ni\~na events within the analysis interval.
In the case of $\zeta_{10}$, the largest modulus values occur over a $\sim5$-year interval centered around the 1997--98 El Ni\~no.
This suggests a relationship between this eigenfunction and canonical EP El Ni\~nos.
Other periods of large modulus for $\zeta_{10}$ include a $\sim 7$-year interval starting in the early 1980s (that includes the 1982-83 El Ni\~no) and the $\sim 4$ most recent years of the analysis interval starting around 2022.
Meanwhile, eigenfunction $\zeta_{10}$ features decadal periods of high activity spanning the 1980s and the late 2000s through the late 2010s.
The 1982--83 and 2015--16 El Ni\~nos are both included in these periods.
In fact, $\{\zeta_{39}, \zeta_{40}\}$ was the only coherent interannual pair in our numerically extracted spectrum featuring a pronounced period of activity (in terms of both duration and strength) that includes the 2015/16 El Ni\~no.
Another noteworthy feature of $\zeta_{10}$ for our purposes is its near-complete quiescence in the most recent $\sim 3$ years of the analysis interval.

To summarize, the time series results in Figure~\ref{fig:eigs_enso} show a clear relationship between eigenfunction $\zeta_{10}$ and the 1997--98 El Ni\~no, suggesting that the pair $\{\zeta_{10}, \zeta_{11}\}$ represents the canonical, EP ENSO cycle.
On the other hand, $\zeta_{39}$ exhibits a sustained period of activity that includes the 2015--16 El Ni\~no, as well as the 2004--05 ``Modoki'' event \cite{AshokEtAl07}, suggesting an oscillation that represents non-canonical, CP El Ni\~nos.

\begin{figure}
  \includegraphics[width=\linewidth]{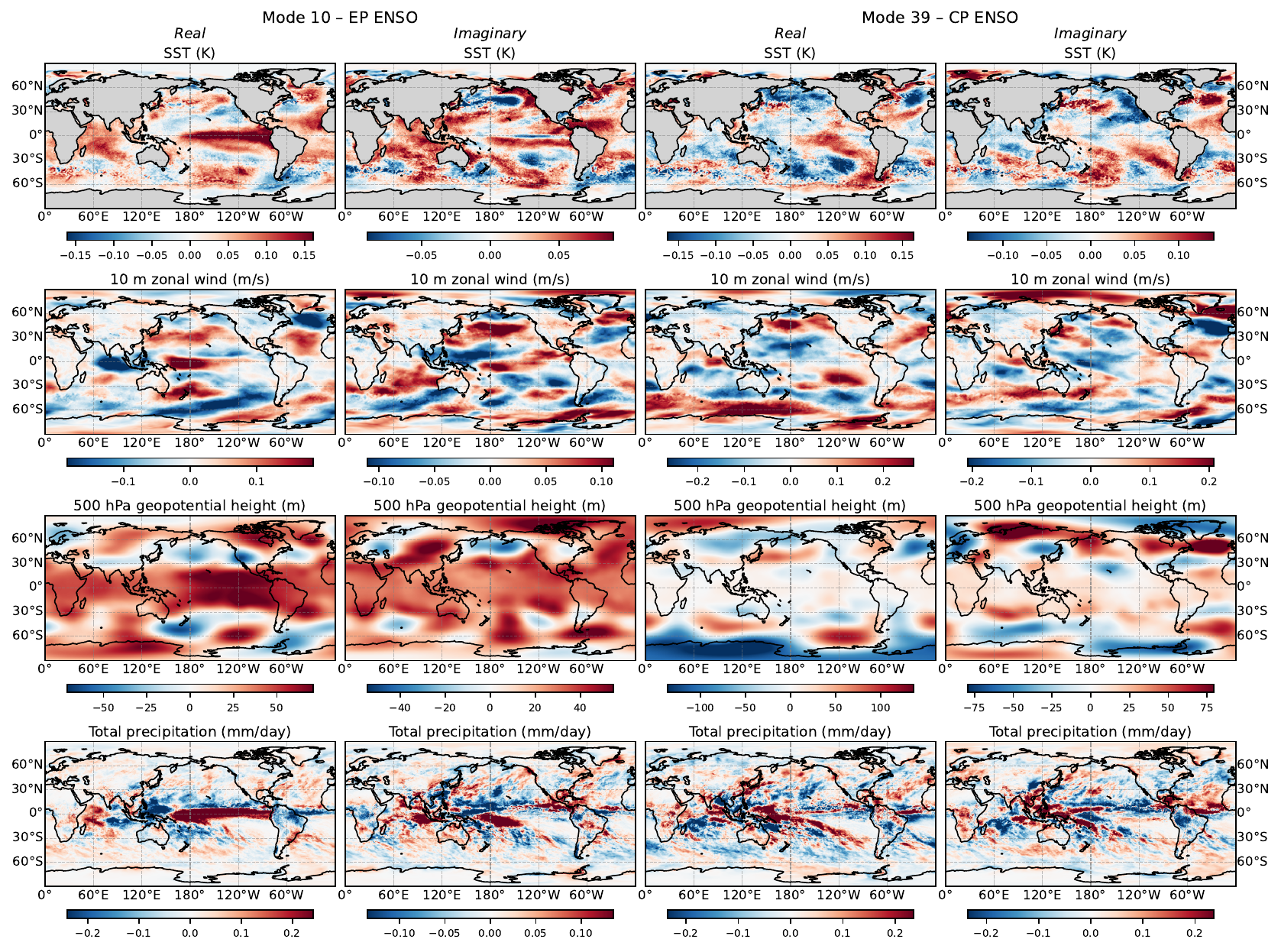}
  \caption{\label{fig:koopman_modes_enso}As in Figure~\ref{fig:koopman_modes_trend_pdo}, but for projections computed for the Eastern Pacific (EP; first two columns from the left) and Central Pacific (CP; second and third columns from the left) ENSO eigenfunctions, $\zeta_{10}$ and $\zeta_{39}$, respectively.
    The real (resp.\ imaginary) parts of the spatial patterns associated with $\zeta_{10}$ and $\zeta_{39}$ are shown in the first and third (resp.\ second and fourth) columns from the right, respectively.}
\end{figure}

Next, to corroborate these conjectures, in Figure~\ref{fig:koopman_modes_enso} we examine the real and imaginary parts of SST, \qty{10}{\metre} zonal wind, \qty{200}{\hecto\pascal} geopotential height, and total precipitation (top to bottom) Koopman modes associated with the real and imaginary parts of $\zeta_{10}$ (left two columns) and $\zeta_{39}$ (right two columns).
It is clear from these results that the Koopman modes associated with $\Real\zeta_{10}$ exhibit the hallmark features of EP El Ni\~nos, including: (i) a prominent ``warm tongue'' of positive SST anomalies in the Eastern Equatorial Pacific; (ii) strong equatorial surface westerlies and surface easterlies in the West Tropical Pacific and East Tropical Indian Oceans, consistent with suppression of the ascending branch of the Walker cell over the Maritime Continent; and (iii) strengthening of the rain bands in the Central--Eastern Tropical Pacific along with drying in the Western Tropical Pacific.
Moreover, the spatial patterns associated with $\Imag\zeta_{10}$ are representative of El Ni\~no to La Ni\~na transition periods, consistent with the fact that $\Imag\zeta_{10}$ leads $\Real\zeta_{10}$ by \ang{90} or approximately 2 years.
This includes decay and southward shift of SST anomalies in the Eastern Tropical Pacific \cite{McGregorEtAl12} and development of anomalous surface easterlies in the West Pacific warm pool.

In contrast, the spatial patterns associated with $\zeta_{39}$ have several features that are consistent with CP El Ni\~nos.
First, the real SST pattern (second panel from the right in the top row of Figure~\ref{fig:koopman_modes_enso}) exhibits a cluster of positive anomalies in the Central Tropical Pacific, with a clear separation from the South American coast that is structurally different from the Eastern Pacific warm tongue seen in the real SST patterns associated with $\zeta_{10}$.
Depending on the relative phasing between $\zeta_{39}$, $\zeta_{10}$, and other interannual modes, this pattern can contribute to a CP event.
The Eastern North Pacific SST manifestation of $\Real\zeta_{39}$ is also different from that of $\Real\zeta_{10}$, featuring negative (resp.\ positive) anomalies off the California (resp.\ Alaska) coast, rather than the sign reversal of this pattern seen in the real SST patterns due to $\zeta_{10}$.
Second, the \qty{200}{\hecto\pascal} geopotential height field associated with $\Real\zeta_{39}$ is characterized by prominent negative anomalies over the Southern Ocean and Antarctica.
This is consistent with a negative phase of the SAM, which has been shown to be linked to CP El Ni\~no events \cite{LimEtAl13}.
Meanwhile, the corresponding \qty{10}{\metre} zonal winds feature a dipolar pattern centered over the Central Tropical Pacific, exhibiting easterlies (resp.\ westerlies) in the western (resp.\ eastern) portion of the basin.
When $\zeta_{39}$ is active and in phase with $\zeta_{10}$, this pattern will tend to diminish the positive surface westerly anomalies that maintaining the canonical Eastern Pacific El Ni\~nos---an effect that has been noted in studies of the 2015--16 event by \citeA{LHeureuxEtAl17}.
Third, the \qty{10}{\metre} zonal winds and \qty{200}{\hecto\pascal} patterns associated with the imaginary part of $\zeta_{39}$ (which, as noted above, represents the El Ni\~no to La Ni\~na transition phases of the ENSO lifecycle) exhibit the characteristic patterns of the negative phase of the North Atlantic Oscillation (NAO), including easterly anomalies in the mid-latitudes and a meandering of the jet stream in the East Atlantic towards Southern Europe.
These are all features which have been previously linked to CP El Ni\~no events \cite{GrafZanchettin12}.

\appendix

\section{Generator approximation}
\label{app:generator_approx}

In this appendix, we describe the construction of the matrices $\bm V$ and $\bm \Delta$ from Section~\ref{sec:diffusion_reg} that represent the generator $V$ and diffusion operator $\Delta$, respectively, in the kernel eigenbasis $\phi_j$ basis of $H$.

\subsection{Generator matrix}
\label{app:generator_mat}

Let $\vec V \colon \Omega \to \mathbb R^d$ be the vector-valued function on state space $\Omega$ giving the time derivative of the observations $X$, i.e., $\vec V(\omega) = \lim_{t\to 0} \frac{X(\Phi^t(\omega)) - X(\omega)}{t}$, where we assume that $X$ has sufficient regularity so that $\vec V$ is continuous.
Then, for every continuously differentiable function $g\colon \mathbb R^d \to \mathbb R$, the action of the generator on $f\colon \Omega \to \mathbb R$ with $f(\omega) = g(X(\omega))$ satisfies $V f(\omega) = \vec V(\omega) \cdot \nabla g(x)$, where $x = X(\omega)$.
By smoothness of the kernel $k$, the $\phi_j$ are smooth, and thus
\begin{equation}
  \label{eq:generator_phi}
  V\varphi_j(\omega) = \vec V(\omega) \cdot \nabla \phi_j(x),
\end{equation}
where $x = X(\omega)$.
If the time derivatives $\vec V(\omega)$ are known (e.g., from physics or via direct access to the ``right-hand side'' of a numerical model), $V \varphi_j(\omega)$ can be computed using automatic differentiation of the kernel functions \cite{GiannakisValva25}, noticing from~\eqref{eq:kernel_eig} that $\varphi_j$ is given by a linear combination of analytically known kernel functions and from~\eqref{eq:generator_phi} that $V\varphi_j(\omega)$ is given by the Jacobian vector product between $\nabla\phi_j(x)$ and $\vec V(\omega)$.
In this work, we do not have direct access to $\vec V(\omega)$ so we approximate it on the states $\omega_n$ underlying the training data using a finite-difference approximation of $\vec V(\omega_n)$, $\vec V_n = \frac{x_{n+1} - x_{n-1}}{2\,\Delta t}$.
This leads to the empirical approximation $\phi_{nj}' = \vec V_n \cdot \nabla \phi_j(x_n)$ of the action $V \varphi_j(\omega_n)$ of the generator on the basis functions, evaluated on the states $\omega_n$, via the Jacobian vector product between $\nabla\phi_j(x_n)$ and $\vec V_n$.
Note that only observed data, $x_n$, are used in this approximation.
For completeness, we also note that $V \varphi_j(\omega_n)$ may also be approximated via finite differences applied directly to eigenvector components $\phi_{1j}, \ldots, \phi_{Nj}$ of $\bm \phi_j$, e.g., $\phi'_{nj} = \frac{\phi_{i-1,n} - \phi_{i+1,n}}{2 \, \Delta t}$ \cite{GiannakisEtAl15,Giannakis19,FroylandEtAl21}, without use of automatic differentiation.

Defining the vectors $\bm \phi_j' =(\phi_{1j}', \dots, \phi_{Nj}')^\top \in \mathbb R^N$, and choosing a truncation parameter $L \in \mathbb N$, we compute the $L \times L$ generator matrix $\bm V = [V_{ij}]_{i,j=1}^L$ with elements $V_{ij} = \langle \bm \phi_i,  \bm \phi_j' \rangle_{\bm W}$.
This matrix provides a finite-rank approximation of the generator $V$ on the $L$-dimensional subspace of $H$ spanned by $\varphi_1, \ldots, \varphi_L$, in the following sense:
(i) As $N\to\infty$, $V_{ij}$ converges to the matrix element $\langle \varphi_i, V \varphi_j \rangle$ of the generator with respect to the $\varphi_j$ basis of $H$.
(ii) Given an observable $f = \sum_{j=1}^L f_j \varphi_j$ with expansion coefficients $f_j \in \mathbb C$, the vector $\bm g = (g_1, \ldots, g_L)^\top \in \mathbb C^L$, where $\bm g = \bm V \bm f$ and $\bm f = (f_1, \ldots, f_L)^\top$, gives the expansion coefficients of an observable $ g= \sum_{j=1}^L g_j \varphi_j$ that approximates $V f$.
If the generator $V$ is skew-adjoint on the chosen space of observables $H$, then $\bm V$ is an approximately skew-adjoint matrix that converges to a skew-adjoint matrix as $N \to \infty$.
In applications where skew-adjointness of $V$ is known a priori one can enforce this structural property in the approximation scheme for the generator, working with the skew-symmetric matrix $\bm{\widetilde V} = \frac{\bm V - \bm V^\top}{2}$ instead of $\bm V$.
In this work, we do not perform this antisymmetrization step since the presence of decadal climate-change trends in SST fields is not consistent with measure-preserving dynamics.

\subsection{Diffusion matrix and the associated Dirichlet energy}
\label{app:diffusion}

Our construction of the $L \times L$ diffusion matrix $\bm \Delta$ is based on the interpretation of the kernel matrix $\bm K = [k(x_i,x_j)]_{i,j=1}^N$ from Section~\ref{sec:kaf} as a data-driven approximation of a heat-like kernel integral operator $K \colon H \to H$, where
\begin{equation}
  \label{eq:integral_op}
  K f = \int_\Omega k(\cdot, \omega) f(\omega)\, d\mu(\omega).
\end{equation}
For a Riemannian manifold $M$, the time-1 heat operator, $K_M$ is related to the Laplace--Beltrami operator, $\Delta_M$, by $K_M = e^{-\Delta_M}$ \cite<e.g.,>{Rosenberg97}.
Correspondingly, we may obtain the Laplacian on $M$ via the operator logarithm of the time-1 heat operator, $\Delta_M = - \log K_M$.
This motivates defining $\Delta = - \log K$ for the integral operator $K$ in~\eqref{eq:integral_op} and interpreting $\Delta$ as a generalized diffusion operator (even though the support of $\mu$ need not be a manifold and $k$ need not be a heat kernel).
Note that if $k$ is normalized to a Markov kernel (as done in Section~\ref{sec:kaf}), we have $\lambda_0 = 1$ and thus $\eta_0 = 0$.
Moreover, the corresponding eigenfunction $\varphi_0$ is constant.
This is consistent with the behavior of the Laplacian $\Delta_M$ on a compact, connected manifold $M$ which has a simple eigenvalue 0 with constant corresponding eigenfunctions.

By construction, $\Delta$ is a positive-definite operator with discrete spectrum that is diagonal in the kernel eigenbasis $\varphi_j$ of $H$; that is, $\Delta \varphi_j = \eta_j \varphi_j$, where $\eta_j = -\log\lambda_j$ for $j=0,1,\ldots,N$.
As a result, the matrix representation $\bm \Delta = [\Delta_{ij}]_{i,j=1}^L$ of $\Delta$ in our approximation space spanned by $\varphi_1, \ldots, \varphi_L$ is diagonal with diagonal entries $\Delta_{ii} = \eta_i$.

In the theory of heat operators on Riemannian manifolds, one has a natural measure of spatial variability of functions $f\colon M \to \mathbb C$ given by the Dirichlet energy functional, $\mathcal E_M(f) = \int_M \lVert \nabla f(x) \rVert^2 \, dx$.
If the corresponding Laplace operator has eigendecomposition $\Delta_M \varphi_j^{(M)} = \eta_j^{(M)} \varphi_j^{(M)}$ the Dirichlet energy of $f = \sum_j c_j \phi_j$ may be equivalently computed using the formula $\mathcal E_M(f) = \sum_j \eta_j \lvert c_j \rvert^2$.
This motivates defining a Dirichlet energy for functions $f\colon \Omega \to \mathbb C$ on $\Omega$ with expansions $f = \sum_j c_j \varphi_j$ in the kernel eigenbasis as $\mathcal E(f) = \sum_j \eta_j \lvert c_j \rvert^2$.

For the regularized generator eigenfunctions $\zeta_m$ from~\eqref{eq:generator_eig}, the Dirichlet energy evaluates to $E_m := \mathcal E(\zeta_m) = \sum_{j=1}^L \eta_j \lvert c_{jm} \rvert^2$.
One verifies that if the generator matrix $\bm V$ from Appendix~\ref{app:generator_mat} is antisymmetric, then $E_m$ is proportional to the decay rate of $\zeta_m$, namely, $E_m = - \Real\gamma_m / \tau = - \beta_m / \tau$.
This provides a relationship between dynamical behavior and spatial regularity of the eigenfunctions.

\acknowledgments
The research of GF is supported by an Australian Research Council Laureate Fellowship (FL230100088) and partially supported by an Einstein Visiting Fellowship (Einstein Foundation Berlin).
DG acknowledges support from the U.S.\ Department of Defense, Basic Research Office, under Vannevar Bush Faculty Fellowship grant N00014-21-1-2946.
DG and JS acknowledge support from the U.S.\ Department of Defense, the Environmental Security Technology Certification Program (ESTCP), under project NH24-8392.

%%%%%%%%%%%%%%%%%%%%%%%%%%%%%%%%%%%%%%%%%%%%%%%
% REFERENCES and BIBLIOGRAPHY
%
% \bibliography{<name of your .bib file>} don't specify the file extension
% don't specify bibliographystyle
%
%%%%%%%%%%%%%%%%%%%%%%%%%%%%%%%%%%%%%%%%%%%%%%%

% \bibliography{bibliography_dg}

\begin{thebibliography}{}

\bibitem [\protect \citeauthoryear {%
Alexander%
\ \BBA {} Giannakis%
}{%
Alexander%
\ \BBA {} Giannakis%
}{%
{\protect \APACyear {2020}}%
}]{%
AlexanderGiannakis20}
\APACinsertmetastar {%
AlexanderGiannakis20}%
\begin{APACrefauthors}%
Alexander, R.%
\BCBT {}\ \BBA {} Giannakis, D.%
\end{APACrefauthors}%
\unskip\
\newblock
\APACrefYearMonthDay{2020}{}{}.
\newblock
{\BBOQ}\APACrefatitle {Operator-Theoretic Framework for Forecasting Nonlinear
  Time Series with Kernel Analog Techniques} {Operator-theoretic framework for
  forecasting nonlinear time series with kernel analog techniques}.{\BBCQ}
\newblock
\APACjournalVolNumPages{Phys. D}{409}{}{}.
\newblock
\begin{APACrefDOI} \doi{10.1016/j.physd.2020.132520} \end{APACrefDOI}
\PrintBackRefs{\CurrentBib}

\bibitem [\protect \citeauthoryear {%
Ashok%
, Behera%
, Rao%
, Weng%
\BCBL {}\ \BBA {} Yamagata%
}{%
Ashok%
\ \protect \BOthers {.}}{%
{\protect \APACyear {2007}}%
}]{%
AshokEtAl07}
\APACinsertmetastar {%
AshokEtAl07}%
\begin{APACrefauthors}%
Ashok, K.%
, Behera, S\BPBI K.%
, Rao, S\BPBI A.%
, Weng, H.%
\BCBL {}\ \BBA {} Yamagata, T.%
\end{APACrefauthors}%
\unskip\
\newblock
\APACrefYearMonthDay{2007}{}{}.
\newblock
{\BBOQ}\APACrefatitle {El {Ni\~no} {M}odoki and its Possible Teleconnection}
  {El {Ni\~no} {M}odoki and its possible teleconnection}.{\BBCQ}
\newblock
\APACjournalVolNumPages{J. Geophys. Res. Oceans}{112}{}{}.
\newblock
\begin{APACrefDOI} \doi{https://doi.org/10.1029/2006JC003798} \end{APACrefDOI}
\PrintBackRefs{\CurrentBib}

\bibitem [\protect \citeauthoryear {%
Baladi%
\ \BBA {} Tsujii%
}{%
Baladi%
\ \BBA {} Tsujii%
}{%
{\protect \APACyear {2008}}%
}]{%
BaladiTsujii07}
\APACinsertmetastar {%
BaladiTsujii07}%
\begin{APACrefauthors}%
Baladi, V.%
\BCBT {}\ \BBA {} Tsujii, M.%
\end{APACrefauthors}%
\unskip\
\newblock
\APACrefYearMonthDay{2008}{}{}.
\newblock
{\BBOQ}\APACrefatitle {Anisotropic {H\"o}lder and {S}obolev Spaces for
  Hyperbolic Diffeomorphisms} {Anisotropic {H\"o}lder and {S}obolev spaces for
  hyperbolic diffeomorphisms}.{\BBCQ}
\newblock
\APACjournalVolNumPages{Ann. Inst. Fourier}{57}{1}{}.
\newblock
\begin{APACrefDOI} \doi{10.5802/aif.2253} \end{APACrefDOI}
\PrintBackRefs{\CurrentBib}

\bibitem [\protect \citeauthoryear {%
Barnston%
, Chelliah%
\BCBL {}\ \BBA {} Goldenberg%
}{%
Barnston%
\ \protect \BOthers {.}}{%
{\protect \APACyear {1997}}%
}]{%
BarnstonEtAl97}
\APACinsertmetastar {%
BarnstonEtAl97}%
\begin{APACrefauthors}%
Barnston, A\BPBI G.%
, Chelliah, M.%
\BCBL {}\ \BBA {} Goldenberg, S\BPBI B.%
\end{APACrefauthors}%
\unskip\
\newblock
\APACrefYearMonthDay{1997}{}{}.
\newblock
{\BBOQ}\APACrefatitle {Documentation of a Highly {ENSO}-Related {SST} Region in
  the Equatorial {P}acific: {R}esearch Note} {Documentation of a highly
  {ENSO}-related {SST} region in the equatorial {P}acific: {R}esearch
  note}.{\BBCQ}
\newblock
\APACjournalVolNumPages{Atmos. Ocean}{35}{3}{367--383}.
\newblock
\begin{APACrefDOI} \doi{10.1080/07055900.1997.9649597} \end{APACrefDOI}
\PrintBackRefs{\CurrentBib}

\bibitem [\protect \citeauthoryear {%
Berry%
, Cressman%
, Greguri\'c-Feren\v{c}ek%
\BCBL {}\ \BBA {} Sauer%
}{%
Berry%
\ \protect \BOthers {.}}{%
{\protect \APACyear {2013}}%
}]{%
BerryEtAl13}
\APACinsertmetastar {%
BerryEtAl13}%
\begin{APACrefauthors}%
Berry, T.%
, Cressman, R.%
, Greguri\'c-Feren\v{c}ek, Z.%
\BCBL {}\ \BBA {} Sauer, T.%
\end{APACrefauthors}%
\unskip\
\newblock
\APACrefYearMonthDay{2013}{}{}.
\newblock
{\BBOQ}\APACrefatitle {Time-scale separation from diffusion-mapped delay
  coordinates} {Time-scale separation from diffusion-mapped delay
  coordinates}.{\BBCQ}
\newblock
\APACjournalVolNumPages{SIAM J. Appl. Dyn. Sys.}{12}{}{618--649}.
\newblock
\begin{APACrefDOI} \doi{10.1137/12088183x} \end{APACrefDOI}
\PrintBackRefs{\CurrentBib}

\bibitem [\protect \citeauthoryear {%
Berry%
, Giannakis%
\BCBL {}\ \BBA {} Harlim%
}{%
Berry%
\ \protect \BOthers {.}}{%
{\protect \APACyear {2015}}%
}]{%
BerryEtAl15}
\APACinsertmetastar {%
BerryEtAl15}%
\begin{APACrefauthors}%
Berry, T.%
, Giannakis, D.%
\BCBL {}\ \BBA {} Harlim, J.%
\end{APACrefauthors}%
\unskip\
\newblock
\APACrefYearMonthDay{2015}{}{}.
\newblock
{\BBOQ}\APACrefatitle {Nonparametric Forecasting of Low-Dimensional Dynamical
  Systems} {Nonparametric forecasting of low-dimensional dynamical
  systems}.{\BBCQ}
\newblock
\APACjournalVolNumPages{Phys. Rev. E.}{91}{}{}.
\newblock
\begin{APACrefDOI} \doi{10.1103/PhysRevE.91.032915} \end{APACrefDOI}
\PrintBackRefs{\CurrentBib}

\bibitem [\protect \citeauthoryear {%
Berry%
\ \BBA {} Harlim%
}{%
Berry%
\ \BBA {} Harlim%
}{%
{\protect \APACyear {2016}}%
}]{%
BerryHarlim16}
\APACinsertmetastar {%
BerryHarlim16}%
\begin{APACrefauthors}%
Berry, T.%
\BCBT {}\ \BBA {} Harlim, J.%
\end{APACrefauthors}%
\unskip\
\newblock
\APACrefYearMonthDay{2016}{}{}.
\newblock
{\BBOQ}\APACrefatitle {Variable Bandwidth Diffusion Kernels} {Variable
  bandwidth diffusion kernels}.{\BBCQ}
\newblock
\APACjournalVolNumPages{Appl. Comput. Harmon. Anal.}{40}{1}{68--96}.
\newblock
\begin{APACrefDOI} \doi{10.1016/j.acha.2015.01.001} \end{APACrefDOI}
\PrintBackRefs{\CurrentBib}

\bibitem [\protect \citeauthoryear {%
Berry%
\ \BBA {} Sauer%
}{%
Berry%
\ \BBA {} Sauer%
}{%
{\protect \APACyear {2016}}%
}]{%
BerrySauer16}
\APACinsertmetastar {%
BerrySauer16}%
\begin{APACrefauthors}%
Berry, T.%
\BCBT {}\ \BBA {} Sauer, T.%
\end{APACrefauthors}%
\unskip\
\newblock
\APACrefYearMonthDay{2016}{}{}.
\newblock
{\BBOQ}\APACrefatitle {Local Kernels and the Geometric Structure of Data}
  {Local kernels and the geometric structure of data}.{\BBCQ}
\newblock
\APACjournalVolNumPages{Appl. Comput. Harmon. Anal.}{40}{3}{439--469}.
\newblock
\begin{APACrefDOI} \doi{10.1016/j.acha.2015.03.002} \end{APACrefDOI}
\PrintBackRefs{\CurrentBib}

\bibitem [\protect \citeauthoryear {%
Brunton%
, Budisi{\'c}%
, Kaiser%
\BCBL {}\ \BBA {} Kutz%
}{%
Brunton%
\ \protect \BOthers {.}}{%
{\protect \APACyear {2022}}%
}]{%
BruntonEtAl22}
\APACinsertmetastar {%
BruntonEtAl22}%
\begin{APACrefauthors}%
Brunton, S\BPBI L.%
, Budisi{\'c}, M.%
, Kaiser, E.%
\BCBL {}\ \BBA {} Kutz, J\BPBI N.%
\end{APACrefauthors}%
\unskip\
\newblock
\APACrefYearMonthDay{2022}{}{}.
\newblock
{\BBOQ}\APACrefatitle {Modern {K}oopman Theory for Dynamical Systems} {Modern
  {K}oopman theory for dynamical systems}.{\BBCQ}
\newblock
\APACjournalVolNumPages{SIAM Rev.}{64}{2}{229--340}.
\newblock
\begin{APACrefDOI} \doi{10.1137/21m1401243} \end{APACrefDOI}
\PrintBackRefs{\CurrentBib}

\bibitem [\protect \citeauthoryear {%
Castro%
\ \BBA {} Froyland%
}{%
Castro%
\ \BBA {} Froyland%
}{%
{\protect \APACyear {2026}}%
}]{%
CastroFroyland26}
\APACinsertmetastar {%
CastroFroyland26}%
\begin{APACrefauthors}%
Castro, M\BPBI M.%
\BCBT {}\ \BBA {} Froyland, G.%
\end{APACrefauthors}%
\unskip\
\newblock
\APACrefYearMonthDay{2026}{}{}.
\newblock
\APACrefbtitle {On the Structure of Complex Spectra and Eigenfunctions of
  Transfer and {K}oopman Operators.} {On the structure of complex spectra and
  eigenfunctions of transfer and {K}oopman operators.}
\newblock
\begin{APACrefURL} \url{https://arxiv.org/abs/2505.05770} \end{APACrefURL}
\PrintBackRefs{\CurrentBib}

\bibitem [\protect \citeauthoryear {%
{CCSR/IRI}%
}{%
{CCSR/IRI}%
}{%
{\protect \APACyear {2026}}%
}]{%
CCSR26Oct}
\APACinsertmetastar {%
CCSR26Oct}%
\begin{APACrefauthors}%
{CCSR/IRI}.%
\end{APACrefauthors}%
\unskip\
\newblock
\APACrefYearMonthDay{2026}{}{}.
\newblock
\APACrefbtitle {ENSO Forecast.} {Enso forecast.}
\newblock
\begin{APACrefURL}
  \url{https://iri.columbia.edu/our-expertise/climate/forecasts/enso/2026-March-quick-look/?enso_tab=enso-sst_table}
  \end{APACrefURL}
\newblock
\APACrefnote{Accessed: 2026-12-22}
\PrintBackRefs{\CurrentBib}

\bibitem [\protect \citeauthoryear {%
Chatelin%
}{%
Chatelin%
}{%
{\protect \APACyear {2011}}%
}]{%
Chatelin11}
\APACinsertmetastar {%
Chatelin11}%
\begin{APACrefauthors}%
Chatelin, F.%
\end{APACrefauthors}%
\unskip\
\newblock
\APACrefYear{2011}.
\newblock
\APACrefbtitle {Spectral Approximation of Linear Operators} {Spectral
  approximation of linear operators}.
\newblock
\APACaddressPublisher{Philadelphia}{Society for Industrial and Applied
  Mathematics}.
\PrintBackRefs{\CurrentBib}

\bibitem [\protect \citeauthoryear {%
Coifman%
\ \BBA {} Hirn%
}{%
Coifman%
\ \BBA {} Hirn%
}{%
{\protect \APACyear {2013}}%
}]{%
CoifmanHirn13}
\APACinsertmetastar {%
CoifmanHirn13}%
\begin{APACrefauthors}%
Coifman, R\BPBI R.%
\BCBT {}\ \BBA {} Hirn, M.%
\end{APACrefauthors}%
\unskip\
\newblock
\APACrefYearMonthDay{2013}{}{}.
\newblock
{\BBOQ}\APACrefatitle {Bi-Stochastic Kernels via Asymmetric Affinity Functions}
  {Bi-stochastic kernels via asymmetric affinity functions}.{\BBCQ}
\newblock
\APACjournalVolNumPages{Appl. Comput. Harmon. Anal.}{35}{1}{177--180}.
\newblock
\begin{APACrefDOI} \doi{10.1016/j.acha.2013.01.001} \end{APACrefDOI}
\PrintBackRefs{\CurrentBib}

\bibitem [\protect \citeauthoryear {%
Coifman%
\ \BBA {} Lafon%
}{%
Coifman%
\ \BBA {} Lafon%
}{%
{\protect \APACyear {2006}}%
}]{%
CoifmanLafon06}
\APACinsertmetastar {%
CoifmanLafon06}%
\begin{APACrefauthors}%
Coifman, R\BPBI R.%
\BCBT {}\ \BBA {} Lafon, S.%
\end{APACrefauthors}%
\unskip\
\newblock
\APACrefYearMonthDay{2006}{}{}.
\newblock
{\BBOQ}\APACrefatitle {Diffusion Maps} {Diffusion maps}.{\BBCQ}
\newblock
\APACjournalVolNumPages{Appl. Comput. Harmon. Anal.}{21}{}{5--30}.
\newblock
\begin{APACrefDOI} \doi{10.1016/j.acha.2006.04.006} \end{APACrefDOI}
\PrintBackRefs{\CurrentBib}

\bibitem [\protect \citeauthoryear {%
Coifman%
, Shkolnisky%
, Sigworth%
\BCBL {}\ \BBA {} Singer%
}{%
Coifman%
\ \protect \BOthers {.}}{%
{\protect \APACyear {2008}}%
}]{%
CoifmanEtAl08}
\APACinsertmetastar {%
CoifmanEtAl08}%
\begin{APACrefauthors}%
Coifman, R\BPBI R.%
, Shkolnisky, Y.%
, Sigworth, F\BPBI J.%
\BCBL {}\ \BBA {} Singer, A.%
\end{APACrefauthors}%
\unskip\
\newblock
\APACrefYearMonthDay{2008}{}{}.
\newblock
{\BBOQ}\APACrefatitle {Graph {L}aplacian Tomography from Unknown Random
  Projections} {Graph {L}aplacian tomography from unknown random
  projections}.{\BBCQ}
\newblock
\APACjournalVolNumPages{IEEE Trans. Image Process.}{17}{10}{1891--1899}.
\newblock
\begin{APACrefDOI} \doi{10.1109/tip.2008.2002305} \end{APACrefDOI}
\PrintBackRefs{\CurrentBib}

\bibitem [\protect \citeauthoryear {%
M.~Colbrook%
}{%
M.~Colbrook%
}{%
{\protect \APACyear {2024}}%
}]{%
Colbrook24}
\APACinsertmetastar {%
Colbrook24}%
\begin{APACrefauthors}%
Colbrook, M.%
\end{APACrefauthors}%
\unskip\
\newblock
\APACrefYearMonthDay{2024}{}{}.
\newblock
{\BBOQ}\APACrefatitle {The Multiverse of Dynamic Mode Decomposition Algorithms}
  {The multiverse of dynamic mode decomposition algorithms}.{\BBCQ}
\newblock
\BIn{} \APACrefbtitle {Handbook of Numerical Analysis} {Handbook of numerical
  analysis}\ (\BPGS\ 127--230).
\newblock
\APACaddressPublisher{}{Amsterdam}.
\newblock
\begin{APACrefDOI} \doi{10.1016/bs.hna.2024.05.004} \end{APACrefDOI}
\PrintBackRefs{\CurrentBib}

\bibitem [\protect \citeauthoryear {%
M.~Colbrook%
, Mezi{\'c}%
\BCBL {}\ \BBA {} Stepanenko%
}{%
M.~Colbrook%
\ \protect \BOthers {.}}{%
{\protect \APACyear {2026}}%
}]{%
ColbrookEtAl26}
\APACinsertmetastar {%
ColbrookEtAl26}%
\begin{APACrefauthors}%
Colbrook, M.%
, Mezi{\'c}, I.%
\BCBL {}\ \BBA {} Stepanenko, A.%
\end{APACrefauthors}%
\unskip\
\newblock
\APACrefYearMonthDay{2026}{}{}.
\newblock
{\BBOQ}\APACrefatitle {Adversarial Dynamical Systems Characterize when
  Data-Driven Learning Succeeds or Fails} {Adversarial dynamical systems
  characterize when data-driven learning succeeds or fails}.{\BBCQ}
\newblock
\APACjournalVolNumPages{Nat. Commun.}{17}{}{}.
\newblock
\begin{APACrefDOI} \doi{10.1038/s41467-026-74220-8} \end{APACrefDOI}
\PrintBackRefs{\CurrentBib}

\bibitem [\protect \citeauthoryear {%
M\BPBI J.~Colbrook%
\ \BBA {} Townsend%
}{%
M\BPBI J.~Colbrook%
\ \BBA {} Townsend%
}{%
{\protect \APACyear {2024}}%
}]{%
ColbrookTownsend24}
\APACinsertmetastar {%
ColbrookTownsend24}%
\begin{APACrefauthors}%
Colbrook, M\BPBI J.%
\BCBT {}\ \BBA {} Townsend, A.%
\end{APACrefauthors}%
\unskip\
\newblock
\APACrefYearMonthDay{2024}{}{}.
\newblock
{\BBOQ}\APACrefatitle {Rigorous Data-Driven Computation of Spectral Properties
  of {K}oopman Operators for Dynamical Systems} {Rigorous data-driven
  computation of spectral properties of {K}oopman operators for dynamical
  systems}.{\BBCQ}
\newblock
\APACjournalVolNumPages{Commun. Pure Appl. Math.}{77}{}{221--283}.
\newblock
\begin{APACrefDOI} \doi{10.1002/cpa.22125} \end{APACrefDOI}
\PrintBackRefs{\CurrentBib}

\bibitem [\protect \citeauthoryear {%
Cucker%
\ \BBA {} Smale%
}{%
Cucker%
\ \BBA {} Smale%
}{%
{\protect \APACyear {2001}}%
}]{%
CuckerSmale01}
\APACinsertmetastar {%
CuckerSmale01}%
\begin{APACrefauthors}%
Cucker, F.%
\BCBT {}\ \BBA {} Smale, S.%
\end{APACrefauthors}%
\unskip\
\newblock
\APACrefYearMonthDay{2001}{}{}.
\newblock
{\BBOQ}\APACrefatitle {On the Mathematical Foundations of Learning} {On the
  mathematical foundations of learning}.{\BBCQ}
\newblock
\APACjournalVolNumPages{Bull. Amer. Math. Soc.}{39}{1}{1--49}.
\newblock
\begin{APACrefDOI} \doi{10.1090/s0273-0979-01-00923-5} \end{APACrefDOI}
\PrintBackRefs{\CurrentBib}

\bibitem [\protect \citeauthoryear {%
Das%
\ \BBA {} Giannakis%
}{%
Das%
\ \BBA {} Giannakis%
}{%
{\protect \APACyear {2019}}%
}]{%
DasGiannakis19}
\APACinsertmetastar {%
DasGiannakis19}%
\begin{APACrefauthors}%
Das, S.%
\BCBT {}\ \BBA {} Giannakis, D.%
\end{APACrefauthors}%
\unskip\
\newblock
\APACrefYearMonthDay{2019}{}{}.
\newblock
{\BBOQ}\APACrefatitle {Delay-Coordinate Maps and the Spectra of {K}oopman
  Operators} {Delay-coordinate maps and the spectra of {K}oopman
  operators}.{\BBCQ}
\newblock
\APACjournalVolNumPages{J. Stat. Phys.}{175}{6}{1107--1145}.
\newblock
\begin{APACrefDOI} \doi{10.1007/s10955-019-02272-w} \end{APACrefDOI}
\PrintBackRefs{\CurrentBib}

\bibitem [\protect \citeauthoryear {%
Das%
, Giannakis%
\BCBL {}\ \BBA {} Slawinska%
}{%
Das%
\ \protect \BOthers {.}}{%
{\protect \APACyear {2021}}%
}]{%
DasEtAl21}
\APACinsertmetastar {%
DasEtAl21}%
\begin{APACrefauthors}%
Das, S.%
, Giannakis, D.%
\BCBL {}\ \BBA {} Slawinska, J.%
\end{APACrefauthors}%
\unskip\
\newblock
\APACrefYearMonthDay{2021}{}{}.
\newblock
{\BBOQ}\APACrefatitle {Reproducing Kernel {H}ilbert Space Compactification of
  Unitary Evolution Groups} {Reproducing kernel {H}ilbert space
  compactification of unitary evolution groups}.{\BBCQ}
\newblock
\APACjournalVolNumPages{Appl. Comput. Harmon. Anal.}{54}{}{75--136}.
\newblock
\begin{APACrefDOI} \doi{10.1016/j.acha.2021.02.004} \end{APACrefDOI}
\PrintBackRefs{\CurrentBib}

\bibitem [\protect \citeauthoryear {%
Dellnitz%
, Froyland%
, Horenkamp%
, Padberg-Gehle%
\BCBL {}\ \BBA {} Sen~Gupta%
}{%
Dellnitz%
\ \protect \BOthers {.}}{%
{\protect \APACyear {2009}}%
}]{%
DellnitzEtAl09}
\APACinsertmetastar {%
DellnitzEtAl09}%
\begin{APACrefauthors}%
Dellnitz, M.%
, Froyland, G.%
, Horenkamp, C.%
, Padberg-Gehle, K.%
\BCBL {}\ \BBA {} Sen~Gupta, A.%
\end{APACrefauthors}%
\unskip\
\newblock
\APACrefYearMonthDay{2009}{}{}.
\newblock
{\BBOQ}\APACrefatitle {Seasonal variability of the subpolar gyres in the
  {Southern Ocean}: a numerical investigation based on transfer operators}
  {Seasonal variability of the subpolar gyres in the {Southern Ocean}: a
  numerical investigation based on transfer operators}.{\BBCQ}
\newblock
\APACjournalVolNumPages{Nonlin. Process. Geophys.}{16}{6}{655--664}.
\newblock
\begin{APACrefDOI} \doi{10.5194/npg-16-655-2009} \end{APACrefDOI}
\PrintBackRefs{\CurrentBib}

\bibitem [\protect \citeauthoryear {%
Dellnitz%
, Froyland%
\BCBL {}\ \BBA {} Junge%
}{%
Dellnitz%
\ \protect \BOthers {.}}{%
{\protect \APACyear {2001}}%
}]{%
DellnitzEtAl01}
\APACinsertmetastar {%
DellnitzEtAl01}%
\begin{APACrefauthors}%
Dellnitz, M.%
, Froyland, G.%
\BCBL {}\ \BBA {} Junge, O.%
\end{APACrefauthors}%
\unskip\
\newblock
\APACrefYearMonthDay{2001}{}{}.
\newblock
{\BBOQ}\APACrefatitle {The Algorithms Behind {GAIO} -- Set Oriented Numerical
  Methods for Dynamical Systems} {The algorithms behind {GAIO} -- set oriented
  numerical methods for dynamical systems}.{\BBCQ}
\newblock
\BIn{} B.~Fiedler\ (\BED), \APACrefbtitle {Ergodic Theory, Analysis, and
  Efficient Simulation of Dynamical Systems} {Ergodic theory, analysis, and
  efficient simulation of dynamical systems}\ (\BPGS\ 145--174).
\newblock
\APACaddressPublisher{Berlin, Heidelberg}{Springer}.
\newblock
\begin{APACrefDOI} \doi{10.1007/978-3-642-56589-2_7} \end{APACrefDOI}
\PrintBackRefs{\CurrentBib}

\bibitem [\protect \citeauthoryear {%
Dellnitz%
, Froyland%
\BCBL {}\ \BBA {} Sertl%
}{%
Dellnitz%
\ \protect \BOthers {.}}{%
{\protect \APACyear {2000}}%
}]{%
DellnitzEtAl00}
\APACinsertmetastar {%
DellnitzEtAl00}%
\begin{APACrefauthors}%
Dellnitz, M.%
, Froyland, G.%
\BCBL {}\ \BBA {} Sertl, S.%
\end{APACrefauthors}%
\unskip\
\newblock
\APACrefYearMonthDay{2000}{}{}.
\newblock
{\BBOQ}\APACrefatitle {On the isolated spectrum of the {P}erron–{F}robenius
  operator} {On the isolated spectrum of the {P}erron–{F}robenius
  operator}.{\BBCQ}
\newblock
\APACjournalVolNumPages{Nonlinearity}{13}{}{1171--1188}.
\newblock
\begin{APACrefDOI} \doi{10.1088/0951-7715/13/4/310} \end{APACrefDOI}
\PrintBackRefs{\CurrentBib}

\bibitem [\protect \citeauthoryear {%
Dellnitz%
\ \BBA {} Junge%
}{%
Dellnitz%
\ \BBA {} Junge%
}{%
{\protect \APACyear {1999}}%
}]{%
DellnitzJunge99}
\APACinsertmetastar {%
DellnitzJunge99}%
\begin{APACrefauthors}%
Dellnitz, M.%
\BCBT {}\ \BBA {} Junge, O.%
\end{APACrefauthors}%
\unskip\
\newblock
\APACrefYearMonthDay{1999}{}{}.
\newblock
{\BBOQ}\APACrefatitle {On the Approximation of Complicated Dynamical Behavior}
  {On the approximation of complicated dynamical behavior}.{\BBCQ}
\newblock
\APACjournalVolNumPages{SIAM J. Numer. Anal.}{36}{}{491}.
\newblock
\begin{APACrefDOI} \doi{10.1137/s0036142996313002} \end{APACrefDOI}
\PrintBackRefs{\CurrentBib}

\bibitem [\protect \citeauthoryear {%
Eisner%
, Farkas%
, Haase%
\BCBL {}\ \BBA {} Nagel%
}{%
Eisner%
\ \protect \BOthers {.}}{%
{\protect \APACyear {2015}}%
}]{%
EisnerEtAl15}
\APACinsertmetastar {%
EisnerEtAl15}%
\begin{APACrefauthors}%
Eisner, T.%
, Farkas, B.%
, Haase, M.%
\BCBL {}\ \BBA {} Nagel, R.%
\end{APACrefauthors}%
\unskip\
\newblock
\APACrefYear{2015}.
\newblock
\APACrefbtitle {Operator Theoretic Aspects of Ergodic Theory} {Operator
  theoretic aspects of ergodic theory}\ (\BVOL~272).
\newblock
\APACaddressPublisher{Cham}{Springer}.
\PrintBackRefs{\CurrentBib}

\bibitem [\protect \citeauthoryear {%
Froyland%
}{%
Froyland%
}{%
{\protect \APACyear {2008}}%
}]{%
Froyland08}
\APACinsertmetastar {%
Froyland08}%
\begin{APACrefauthors}%
Froyland, G.%
\end{APACrefauthors}%
\unskip\
\newblock
\APACrefYearMonthDay{2008}{}{}.
\newblock
{\BBOQ}\APACrefatitle {Unwrapping eigenfunctions to discover the geometry of
  almost-invariant sets in hyperbolic maps} {Unwrapping eigenfunctions to
  discover the geometry of almost-invariant sets in hyperbolic maps}.{\BBCQ}
\newblock
\APACjournalVolNumPages{Phys. D.}{237}{}{840--853}.
\newblock
\begin{APACrefDOI} \doi{10.1016/j.physd.2007.11.004} \end{APACrefDOI}
\PrintBackRefs{\CurrentBib}

\bibitem [\protect \citeauthoryear {%
Froyland%
, Giannakis%
, Lintner%
, Pike%
\BCBL {}\ \BBA {} Slawinska%
}{%
Froyland%
\ \protect \BOthers {.}}{%
{\protect \APACyear {2021}}%
}]{%
FroylandEtAl21}
\APACinsertmetastar {%
FroylandEtAl21}%
\begin{APACrefauthors}%
Froyland, G.%
, Giannakis, D.%
, Lintner, B.%
, Pike, M.%
\BCBL {}\ \BBA {} Slawinska, J.%
\end{APACrefauthors}%
\unskip\
\newblock
\APACrefYearMonthDay{2021}{}{}.
\newblock
{\BBOQ}\APACrefatitle {Spectral Analysis of Climate Dynamics with
  Operator-Theoretic Approaches} {Spectral analysis of climate dynamics with
  operator-theoretic approaches}.{\BBCQ}
\newblock
\APACjournalVolNumPages{Nat. Commun.}{12}{}{}.
\newblock
\begin{APACrefDOI} \doi{10.1038/s41467-021-26357-x} \end{APACrefDOI}
\PrintBackRefs{\CurrentBib}

\bibitem [\protect \citeauthoryear {%
Froyland%
, Giannakis%
, Luna%
\BCBL {}\ \BBA {} Slawinska%
}{%
Froyland%
\ \protect \BOthers {.}}{%
{\protect \APACyear {2024}}%
}]{%
FroylandEtAl24}
\APACinsertmetastar {%
FroylandEtAl24}%
\begin{APACrefauthors}%
Froyland, G.%
, Giannakis, D.%
, Luna, E.%
\BCBL {}\ \BBA {} Slawinska, J.%
\end{APACrefauthors}%
\unskip\
\newblock
\APACrefYearMonthDay{2024}{}{}.
\newblock
{\BBOQ}\APACrefatitle {Revealing Trends and Persistent Cycles of Non-Autonomous
  Systems with Operator-Theoretic Techniques: {A}pplications to Past and
  Present Climate Dynamics} {Revealing trends and persistent cycles of
  non-autonomous systems with operator-theoretic techniques: {A}pplications to
  past and present climate dynamics}.{\BBCQ}
\newblock
\APACjournalVolNumPages{Nat. Commun.}{15}{}{}.
\newblock
\begin{APACrefDOI} \doi{10.1038/s41467-024-48033-6} \end{APACrefDOI}
\PrintBackRefs{\CurrentBib}

\bibitem [\protect \citeauthoryear {%
Froyland%
, Gonz\'alez-Tokman%
\BCBL {}\ \BBA {} Quas%
}{%
Froyland%
, Gonz\'alez-Tokman%
\BCBL {}\ \BBA {} Quas%
}{%
{\protect \APACyear {2014}}%
}]{%
FroylandEtAl14b}
\APACinsertmetastar {%
FroylandEtAl14b}%
\begin{APACrefauthors}%
Froyland, G.%
, Gonz\'alez-Tokman, C.%
\BCBL {}\ \BBA {} Quas, A.%
\end{APACrefauthors}%
\unskip\
\newblock
\APACrefYearMonthDay{2014}{}{}.
\newblock
{\BBOQ}\APACrefatitle {Detecting Isolated Spectrum of Transfer and {K}oopman
  Operators with {F}ourier analytic tools} {Detecting isolated spectrum of
  transfer and {K}oopman operators with {F}ourier analytic tools}.{\BBCQ}
\newblock
\APACjournalVolNumPages{J. Comput. Dyn.}{1}{2}{249--278}.
\newblock
\begin{APACrefDOI} \doi{10.3934/jcd.2014.1.249} \end{APACrefDOI}
\PrintBackRefs{\CurrentBib}

\bibitem [\protect \citeauthoryear {%
Froyland%
, Horenkamp%
, Rossi%
, Santitissadeekorn%
\BCBL {}\ \BBA {} Gupta%
}{%
Froyland%
\ \protect \BOthers {.}}{%
{\protect \APACyear {2012}}%
}]{%
FroylandEtAl12}
\APACinsertmetastar {%
FroylandEtAl12}%
\begin{APACrefauthors}%
Froyland, G.%
, Horenkamp, C.%
, Rossi, V.%
, Santitissadeekorn, N.%
\BCBL {}\ \BBA {} Gupta, A\BPBI S.%
\end{APACrefauthors}%
\unskip\
\newblock
\APACrefYearMonthDay{2012}{}{}.
\newblock
{\BBOQ}\APACrefatitle {Three-dimensional characterization and tracking of an
  {A}gulhas Ring} {Three-dimensional characterization and tracking of an
  {A}gulhas ring}.{\BBCQ}
\newblock
\APACjournalVolNumPages{Ocean Model.}{52}{}{69--75}.
\newblock
\begin{APACrefDOI} \doi{10.1016/j.ocemod.2012.05.001} \end{APACrefDOI}
\PrintBackRefs{\CurrentBib}

\bibitem [\protect \citeauthoryear {%
Froyland%
, Horenkamp%
, Rossi%
\BCBL {}\ \BBA {} van Sebille%
}{%
Froyland%
\ \protect \BOthers {.}}{%
{\protect \APACyear {2015}}%
}]{%
FroylandEtAl15}
\APACinsertmetastar {%
FroylandEtAl15}%
\begin{APACrefauthors}%
Froyland, G.%
, Horenkamp, C.%
, Rossi, V.%
\BCBL {}\ \BBA {} van Sebille, E.%
\end{APACrefauthors}%
\unskip\
\newblock
\APACrefYearMonthDay{2015}{}{}.
\newblock
{\BBOQ}\APACrefatitle {Studying an {A}gulhas ring's long-term pathway and decay
  with finite-time coherent sets} {Studying an {A}gulhas ring's long-term
  pathway and decay with finite-time coherent sets}.{\BBCQ}
\newblock
\APACjournalVolNumPages{Chaos}{25}{8}{}.
\newblock
\begin{APACrefDOI} \doi{10.1063/1.4927830} \end{APACrefDOI}
\PrintBackRefs{\CurrentBib}

\bibitem [\protect \citeauthoryear {%
Froyland%
, Lloyd%
\BCBL {}\ \BBA {} Santitissadeekorn%
}{%
Froyland%
\ \protect \BOthers {.}}{%
{\protect \APACyear {2010}}%
}]{%
FroylandEtAl10b}
\APACinsertmetastar {%
FroylandEtAl10b}%
\begin{APACrefauthors}%
Froyland, G.%
, Lloyd, S.%
\BCBL {}\ \BBA {} Santitissadeekorn, N.%
\end{APACrefauthors}%
\unskip\
\newblock
\APACrefYearMonthDay{2010}{}{}.
\newblock
{\BBOQ}\APACrefatitle {Coherent Sets for Nonautonomous Dynamical Systems}
  {Coherent sets for nonautonomous dynamical systems}.{\BBCQ}
\newblock
\APACjournalVolNumPages{Phys. D}{239}{}{1527--1541}.
\newblock
\begin{APACrefDOI} \doi{doi:10.1016/j.physd.2010.03.009} \end{APACrefDOI}
\PrintBackRefs{\CurrentBib}

\bibitem [\protect \citeauthoryear {%
Froyland%
, Padberg%
, England%
\BCBL {}\ \BBA {} Treguier%
}{%
Froyland%
\ \protect \BOthers {.}}{%
{\protect \APACyear {2007}}%
}]{%
FroylandEtAl07}
\APACinsertmetastar {%
FroylandEtAl07}%
\begin{APACrefauthors}%
Froyland, G.%
, Padberg, K.%
, England, M\BPBI H.%
\BCBL {}\ \BBA {} Treguier, A\BPBI M.%
\end{APACrefauthors}%
\unskip\
\newblock
\APACrefYearMonthDay{2007}{}{}.
\newblock
{\BBOQ}\APACrefatitle {Detection of Coherent Oceanic Structures via Transfer
  Operators} {Detection of coherent oceanic structures via transfer
  operators}.{\BBCQ}
\newblock
\APACjournalVolNumPages{Pys. Rev. Lett.}{98}{22}{224503}.
\newblock
\begin{APACrefDOI} \doi{10.1103/PhysRevLett.98.224503} \end{APACrefDOI}
\PrintBackRefs{\CurrentBib}

\bibitem [\protect \citeauthoryear {%
Froyland%
, Stuart%
\BCBL {}\ \BBA {} van Sebille%
}{%
Froyland%
, Stuart%
\BCBL {}\ \BBA {} van Sebille%
}{%
{\protect \APACyear {2014}}%
}]{%
FroylandEtAl14c}
\APACinsertmetastar {%
FroylandEtAl14c}%
\begin{APACrefauthors}%
Froyland, G.%
, Stuart, R\BPBI M.%
\BCBL {}\ \BBA {} van Sebille, E.%
\end{APACrefauthors}%
\unskip\
\newblock
\APACrefYearMonthDay{2014}{}{}.
\newblock
{\BBOQ}\APACrefatitle {How well-connected is the surface of the global ocean?}
  {How well-connected is the surface of the global ocean?}{\BBCQ}
\newblock
\APACjournalVolNumPages{Chaos}{24}{3}{}.
\newblock
\begin{APACrefDOI} \doi{10.1063/1.4892530} \end{APACrefDOI}
\PrintBackRefs{\CurrentBib}

\bibitem [\protect \citeauthoryear {%
Ghil%
\ \protect \BOthers {.}}{%
Ghil%
\ \protect \BOthers {.}}{%
{\protect \APACyear {2002}}%
}]{%
GhilEtAl02}
\APACinsertmetastar {%
GhilEtAl02}%
\begin{APACrefauthors}%
Ghil, M.%
\BCBT {}\ \BOthersPeriod {.}
\end{APACrefauthors}%
\unskip\
\newblock
\APACrefYearMonthDay{2002}{}{}.
\newblock
{\BBOQ}\APACrefatitle {Advanced Spectral Methods for Climatic Time Series}
  {Advanced spectral methods for climatic time series}.{\BBCQ}
\newblock
\APACjournalVolNumPages{Rev. Geophys.}{40}{}{}.
\newblock
\begin{APACrefDOI} \doi{10.1029/2000rg000092} \end{APACrefDOI}
\PrintBackRefs{\CurrentBib}

\bibitem [\protect \citeauthoryear {%
Giannakis%
}{%
Giannakis%
}{%
{\protect \APACyear {2015}}%
}]{%
Giannakis15}
\APACinsertmetastar {%
Giannakis15}%
\begin{APACrefauthors}%
Giannakis, D.%
\end{APACrefauthors}%
\unskip\
\newblock
\APACrefYearMonthDay{2015}{}{}.
\newblock
{\BBOQ}\APACrefatitle {Dynamics-Adapted Cone Kernels} {Dynamics-adapted cone
  kernels}.{\BBCQ}
\newblock
\APACjournalVolNumPages{SIAM J. Appl. Dyn. Sys.}{14}{2}{556--608}.
\newblock
\begin{APACrefDOI} \doi{10.1137/140954544} \end{APACrefDOI}
\PrintBackRefs{\CurrentBib}

\bibitem [\protect \citeauthoryear {%
Giannakis%
}{%
Giannakis%
}{%
{\protect \APACyear {2019}}%
}]{%
Giannakis19}
\APACinsertmetastar {%
Giannakis19}%
\begin{APACrefauthors}%
Giannakis, D.%
\end{APACrefauthors}%
\unskip\
\newblock
\APACrefYearMonthDay{2019}{}{}.
\newblock
{\BBOQ}\APACrefatitle {Data-Driven Spectral Decomposition and Forecasting of
  Ergodic Dynamical Systems} {Data-driven spectral decomposition and
  forecasting of ergodic dynamical systems}.{\BBCQ}
\newblock
\APACjournalVolNumPages{Appl. Comput. Harmon. Anal.}{47}{2}{338--396}.
\newblock
\begin{APACrefDOI} \doi{10.1016/j.acha.2017.09.001} \end{APACrefDOI}
\PrintBackRefs{\CurrentBib}

\bibitem [\protect \citeauthoryear {%
Giannakis%
}{%
Giannakis%
}{%
{\protect \APACyear {2021}}%
}]{%
Giannakis21a}
\APACinsertmetastar {%
Giannakis21a}%
\begin{APACrefauthors}%
Giannakis, D.%
\end{APACrefauthors}%
\unskip\
\newblock
\APACrefYearMonthDay{2021}{}{}.
\newblock
{\BBOQ}\APACrefatitle {Delay-Coordinate Maps, Coherence, and Approximate
  Spectra of Evolution Operators} {Delay-coordinate maps, coherence, and
  approximate spectra of evolution operators}.{\BBCQ}
\newblock
\APACjournalVolNumPages{Res. Math. Sci.}{8}{}{}.
\newblock
\begin{APACrefDOI} \doi{10.1007/s40687-020-00239-y} \end{APACrefDOI}
\PrintBackRefs{\CurrentBib}

\bibitem [\protect \citeauthoryear {%
Giannakis%
\ \BBA {} Majda%
}{%
Giannakis%
\ \BBA {} Majda%
}{%
{\protect \APACyear {2012}}%
}]{%
GiannakisMajda12a}
\APACinsertmetastar {%
GiannakisMajda12a}%
\begin{APACrefauthors}%
Giannakis, D.%
\BCBT {}\ \BBA {} Majda, A\BPBI J.%
\end{APACrefauthors}%
\unskip\
\newblock
\APACrefYearMonthDay{2012}{}{}.
\newblock
{\BBOQ}\APACrefatitle {Nonlinear {L}aplacian Spectral Analysis for Time Series
  with Intermittency and Low-Frequency Variability} {Nonlinear {L}aplacian
  spectral analysis for time series with intermittency and low-frequency
  variability}.{\BBCQ}
\newblock
\APACjournalVolNumPages{Proc. Natl. Acad. Sci. U.S.A.}{109}{7}{2222--2227}.
\newblock
\begin{APACrefDOI} \doi{10.1073/pnas.1118984109} \end{APACrefDOI}
\PrintBackRefs{\CurrentBib}

\bibitem [\protect \citeauthoryear {%
Giannakis%
, Ourmazd%
, Slawinska%
\BCBL {}\ \BBA {} Zhao%
}{%
Giannakis%
\ \protect \BOthers {.}}{%
{\protect \APACyear {2019}}%
}]{%
GiannakisEtAl19}
\APACinsertmetastar {%
GiannakisEtAl19}%
\begin{APACrefauthors}%
Giannakis, D.%
, Ourmazd, A.%
, Slawinska, J.%
\BCBL {}\ \BBA {} Zhao, Z.%
\end{APACrefauthors}%
\unskip\
\newblock
\APACrefYearMonthDay{2019}{}{}.
\newblock
{\BBOQ}\APACrefatitle {Spatiotemporal Pattern Extraction by Spectral Analysis
  of Vector-Valued Observables} {Spatiotemporal pattern extraction by spectral
  analysis of vector-valued observables}.{\BBCQ}
\newblock
\APACjournalVolNumPages{J. Nonlinear Sci.}{29}{5}{2385--2445}.
\newblock
\begin{APACrefDOI} \doi{10.1007/s00332-019-09548-1} \end{APACrefDOI}
\PrintBackRefs{\CurrentBib}

\bibitem [\protect \citeauthoryear {%
Giannakis%
\ \BBA {} Slawinska%
}{%
Giannakis%
\ \BBA {} Slawinska%
}{%
{\protect \APACyear {2018}}%
}]{%
GiannakisSlawinska18}
\APACinsertmetastar {%
GiannakisSlawinska18}%
\begin{APACrefauthors}%
Giannakis, D.%
\BCBT {}\ \BBA {} Slawinska, J.%
\end{APACrefauthors}%
\unskip\
\newblock
\APACrefYearMonthDay{2018}{}{}.
\newblock
{\BBOQ}\APACrefatitle {Indo-{P}acific Variability on Seasonal to Multidecadal
  Time Scales. {P}art {I}{I}: {M}ultiscale Atmosphere-Ocean Linkages}
  {Indo-{P}acific variability on seasonal to multidecadal time scales. {P}art
  {I}{I}: {M}ultiscale atmosphere-ocean linkages}.{\BBCQ}
\newblock
\APACjournalVolNumPages{J. Climate}{31}{2}{693--725}.
\newblock
\begin{APACrefDOI} \doi{10.1175/jcli-d-17-0031.1} \end{APACrefDOI}
\PrintBackRefs{\CurrentBib}

\bibitem [\protect \citeauthoryear {%
Giannakis%
, Slawinska%
\BCBL {}\ \BBA {} Zhao%
}{%
Giannakis%
\ \protect \BOthers {.}}{%
{\protect \APACyear {2015}}%
}]{%
GiannakisEtAl15}
\APACinsertmetastar {%
GiannakisEtAl15}%
\begin{APACrefauthors}%
Giannakis, D.%
, Slawinska, J.%
\BCBL {}\ \BBA {} Zhao, Z.%
\end{APACrefauthors}%
\unskip\
\newblock
\APACrefYearMonthDay{2015}{}{}.
\newblock
{\BBOQ}\APACrefatitle {Spatiotemporal Feature Extraction with Data-Driven
  {K}oopman Operators} {Spatiotemporal feature extraction with data-driven
  {K}oopman operators}.{\BBCQ}
\newblock
\BIn{} D.~Storcheus, A.~Rostamizadeh\BCBL {}\ \BBA {} S.~Kumar\ (\BEDS),
  \APACrefbtitle {Proceedings of the 1st International Workshop on Feature
  Extraction: Modern Questions and Challenges at NIPS 2015} {Proceedings of the
  1st international workshop on feature extraction: Modern questions and
  challenges at nips 2015}\ (\BVOL~44, \BPGS\ 103--115).
\newblock
\APACaddressPublisher{Montreal, Canada}{Pmlr}.
\newblock
\begin{APACrefURL} \url{https://proceedings.mlr.press/v44/giannakis15.html}
  \end{APACrefURL}
\PrintBackRefs{\CurrentBib}

\bibitem [\protect \citeauthoryear {%
Giannakis%
\ \BBA {} Valva%
}{%
Giannakis%
\ \BBA {} Valva%
}{%
{\protect \APACyear {2024}}%
}]{%
GiannakisValva24}
\APACinsertmetastar {%
GiannakisValva24}%
\begin{APACrefauthors}%
Giannakis, D.%
\BCBT {}\ \BBA {} Valva, C.%
\end{APACrefauthors}%
\unskip\
\newblock
\APACrefYearMonthDay{2024}{}{}.
\newblock
{\BBOQ}\APACrefatitle {Consistent Spectral Approximation of {K}oopman Operators
  Using Resolvent Compactification} {Consistent spectral approximation of
  {K}oopman operators using resolvent compactification}.{\BBCQ}
\newblock
\APACjournalVolNumPages{Nonlinearity}{37}{7}{}.
\newblock
\begin{APACrefDOI} \doi{10.1088/1361-6544/ad4ade} \end{APACrefDOI}
\PrintBackRefs{\CurrentBib}

\bibitem [\protect \citeauthoryear {%
Giannakis%
\ \BBA {} Valva%
}{%
Giannakis%
\ \BBA {} Valva%
}{%
{\protect \APACyear {2025}}%
}]{%
GiannakisValva25}
\APACinsertmetastar {%
GiannakisValva25}%
\begin{APACrefauthors}%
Giannakis, D.%
\BCBT {}\ \BBA {} Valva, C.%
\end{APACrefauthors}%
\unskip\
\newblock
\APACrefYearMonthDay{2025}{}{}.
\newblock
{\BBOQ}\APACrefatitle {Physics-informed spectral approximation of {K}oopman
  operators} {Physics-informed spectral approximation of {K}oopman
  operators}.{\BBCQ}
\newblock
\APACjournalVolNumPages{Phys. D}{482}{}{}.
\newblock
\begin{APACrefDOI} \doi{10.1016/j.physd.2025.134835} \end{APACrefDOI}
\PrintBackRefs{\CurrentBib}

\bibitem [\protect \citeauthoryear {%
Giannini%
, Saravanan%
\BCBL {}\ \BBA {} Chang%
}{%
Giannini%
\ \protect \BOthers {.}}{%
{\protect \APACyear {2003}}%
}]{%
GianniniEtAl03}
\APACinsertmetastar {%
GianniniEtAl03}%
\begin{APACrefauthors}%
Giannini, A.%
, Saravanan, R.%
\BCBL {}\ \BBA {} Chang, P.%
\end{APACrefauthors}%
\unskip\
\newblock
\APACrefYearMonthDay{2003}{}{}.
\newblock
{\BBOQ}\APACrefatitle {Oceanic Forcing of {S}ahel Rainfall on Interannual to
  Interdecadal Time Scales} {Oceanic forcing of {S}ahel rainfall on interannual
  to interdecadal time scales}.{\BBCQ}
\newblock
\APACjournalVolNumPages{Science}{302}{5647}{1027--1030}.
\newblock
\begin{APACrefDOI} \doi{10.1126/science.1089357} \end{APACrefDOI}
\PrintBackRefs{\CurrentBib}

\bibitem [\protect \citeauthoryear {%
Gou{\"e}zel%
\ \BBA {} Liverani%
}{%
Gou{\"e}zel%
\ \BBA {} Liverani%
}{%
{\protect \APACyear {2006}}%
}]{%
GouezelLiverani06}
\APACinsertmetastar {%
GouezelLiverani06}%
\begin{APACrefauthors}%
Gou{\"e}zel, S.%
\BCBT {}\ \BBA {} Liverani, C.%
\end{APACrefauthors}%
\unskip\
\newblock
\APACrefYearMonthDay{2006}{}{}.
\newblock
{\BBOQ}\APACrefatitle {Banach Spaces Adapted to {A}nosov Systems} {Banach
  spaces adapted to {A}nosov systems}.{\BBCQ}
\newblock
\APACjournalVolNumPages{Ergod. Theory Dyn. Syst.}{26}{}{189--217}.
\newblock
\begin{APACrefDOI} \doi{10.1017/s0143385705000374} \end{APACrefDOI}
\PrintBackRefs{\CurrentBib}

\bibitem [\protect \citeauthoryear {%
Graf%
\ \BBA {} Zanchettin%
}{%
Graf%
\ \BBA {} Zanchettin%
}{%
{\protect \APACyear {2012}}%
}]{%
GrafZanchettin12}
\APACinsertmetastar {%
GrafZanchettin12}%
\begin{APACrefauthors}%
Graf, H\BHBI F.%
\BCBT {}\ \BBA {} Zanchettin, D.%
\end{APACrefauthors}%
\unskip\
\newblock
\APACrefYearMonthDay{2012}{}{}.
\newblock
{\BBOQ}\APACrefatitle {Central {P}acific {E}l {N}i\~no, the ``Subtropical
  Bridge'', and {E}urasian Climate} {Central {P}acific {E}l {N}i\~no, the
  ``subtropical bridge'', and {E}urasian climate}.{\BBCQ}
\newblock
\APACjournalVolNumPages{J. Geophys. Res. Atmos.}{117}{}{}.
\newblock
\begin{APACrefDOI} \doi{10.1029/2011jd016493} \end{APACrefDOI}
\PrintBackRefs{\CurrentBib}

\bibitem [\protect \citeauthoryear {%
Halmos%
}{%
Halmos%
}{%
{\protect \APACyear {1956}}%
}]{%
Halmos56}
\APACinsertmetastar {%
Halmos56}%
\begin{APACrefauthors}%
Halmos, P\BPBI R.%
\end{APACrefauthors}%
\unskip\
\newblock
\APACrefYear{1956}.
\newblock
\APACrefbtitle {Lectures on Ergodic Theory} {Lectures on ergodic theory}.
\newblock
\APACaddressPublisher{Providence}{American Mathematical Society}.
\PrintBackRefs{\CurrentBib}

\bibitem [\protect \citeauthoryear {%
Hansen%
, Kharecha%
, Morgan%
\BCBL {}\ \BBA {} Vest%
}{%
Hansen%
\ \protect \BOthers {.}}{%
{\protect \APACyear {2026}}%
}]{%
HansenEtAl26}
\APACinsertmetastar {%
HansenEtAl26}%
\begin{APACrefauthors}%
Hansen, J.%
, Kharecha, P.%
, Morgan, D.%
\BCBL {}\ \BBA {} Vest, J.%
\end{APACrefauthors}%
\unskip\
\newblock
\APACrefYearMonthDay{2026}{}{}.
\newblock
\APACrefbtitle {Super-Duper {E}l {N}i{\~n}o and the Bigger Problem.}
  {Super-duper {E}l {N}i{\~n}o and the bigger problem.}
\newblock
\begin{APACrefURL}
  \url{https://www.columbia.edu/~jeh1/mailings/2026/The.Bigger.Problem.2026.08.21.pdf}
  \end{APACrefURL}
\PrintBackRefs{\CurrentBib}

\bibitem [\protect \citeauthoryear {%
Hersbach%
\ \protect \BOthers {.}}{%
Hersbach%
\ \protect \BOthers {.}}{%
{\protect \APACyear {2020}}%
}]{%
HersbachEtAl20}
\APACinsertmetastar {%
HersbachEtAl20}%
\begin{APACrefauthors}%
Hersbach, H.%
, Bell, B.%
, Berrisford, P.%
, Hirahara, S.%
, Hor\'{a}nyi, A.%
, Mu\~{n}oz Sabater, J.%
\BDBL {}Th\'{e}paut, J\BHBI N.%
\end{APACrefauthors}%
\unskip\
\newblock
\APACrefYearMonthDay{2020}{}{}.
\newblock
{\BBOQ}\APACrefatitle {The {ERA5} Global Reanalysis} {The {ERA5} global
  reanalysis}.{\BBCQ}
\newblock
\APACjournalVolNumPages{Q. J. R. Meteorol. Soc. A}{146}{730}{1999--2049}.
\newblock
\begin{APACrefDOI} \doi{10.1002/qj.3803} \end{APACrefDOI}
\PrintBackRefs{\CurrentBib}

\bibitem [\protect \citeauthoryear {%
Hofbauer%
\ \BBA {} Keller%
}{%
Hofbauer%
\ \BBA {} Keller%
}{%
{\protect \APACyear {1982}}%
}]{%
HofbauerKeller82}
\APACinsertmetastar {%
HofbauerKeller82}%
\begin{APACrefauthors}%
Hofbauer, F.%
\BCBT {}\ \BBA {} Keller, G.%
\end{APACrefauthors}%
\unskip\
\newblock
\APACrefYearMonthDay{1982}{}{}.
\newblock
{\BBOQ}\APACrefatitle {Ergodic properties of invariant measures for piecewise
  monotonic transformations} {Ergodic properties of invariant measures for
  piecewise monotonic transformations}.{\BBCQ}
\newblock
\APACjournalVolNumPages{Math. Z.}{180}{1}{119--140}.
\newblock
\begin{APACrefDOI} \doi{10.1007/bf01215004} \end{APACrefDOI}
\PrintBackRefs{\CurrentBib}

\bibitem [\protect \citeauthoryear {%
Hogg%
, Fonoberova%
\BCBL {}\ \BBA {} Mezi{\'c}%
}{%
Hogg%
\ \protect \BOthers {.}}{%
{\protect \APACyear {2020}}%
}]{%
HoggEtAl20}
\APACinsertmetastar {%
HoggEtAl20}%
\begin{APACrefauthors}%
Hogg, J.%
, Fonoberova, M.%
\BCBL {}\ \BBA {} Mezi{\'c}, I.%
\end{APACrefauthors}%
\unskip\
\newblock
\APACrefYearMonthDay{2020}{}{}.
\newblock
{\BBOQ}\APACrefatitle {Exponentially Decaying Modes and Long-Term Prediction of
  Sea Ice Concentraion Using {K}oopman Mode Decomposition} {Exponentially
  decaying modes and long-term prediction of sea ice concentraion using
  {K}oopman mode decomposition}.{\BBCQ}
\newblock
\APACjournalVolNumPages{Sci. Rep.}{10}{}{}.
\newblock
\begin{APACrefDOI} \doi{10.1038/s41598-020-73211-z} \end{APACrefDOI}
\PrintBackRefs{\CurrentBib}

\bibitem [\protect \citeauthoryear {%
Hu%
\ \BBA {} Fedorov%
}{%
Hu%
\ \BBA {} Fedorov%
}{%
{\protect \APACyear {2016}}%
}]{%
HuFedorov16}
\APACinsertmetastar {%
HuFedorov16}%
\begin{APACrefauthors}%
Hu, S.%
\BCBT {}\ \BBA {} Fedorov, A\BPBI V.%
\end{APACrefauthors}%
\unskip\
\newblock
\APACrefYearMonthDay{2016}{}{}.
\newblock
{\BBOQ}\APACrefatitle {Exceptionally Strong Easterly Wind Burst Stalling {El
  Ni\~no} of 2014} {Exceptionally strong easterly wind burst stalling {El
  Ni\~no} of 2014}.{\BBCQ}
\newblock
\APACjournalVolNumPages{Proc. Natl. Acad. Sci. U.S.A.}{113}{8}{2005--2010}.
\newblock
\begin{APACrefDOI} \doi{10.1073/pnas.1514182113} \end{APACrefDOI}
\PrintBackRefs{\CurrentBib}

\bibitem [\protect \citeauthoryear {%
Huang%
\ \protect \BOthers {.}}{%
Huang%
\ \protect \BOthers {.}}{%
{\protect \APACyear {2014}}%
}]{%
HuangEtAl14}
\APACinsertmetastar {%
HuangEtAl14}%
\begin{APACrefauthors}%
Huang, B.%
, Banzon, V\BPBI F.%
, Freeman, E.%
, Lawrimore, J.%
, Liu, W.%
, Peterson, T\BPBI C.%
\BDBL {}Zhang, H\BHBI M.%
\end{APACrefauthors}%
\unskip\
\newblock
\APACrefYearMonthDay{2014}{}{}.
\newblock
{\BBOQ}\APACrefatitle {Extended {R}econstructed {S}ea {S}urface {T}emperature
  version 4 ({ ERSST.v4}): {P}art {I}. {U}pgrades and Intercomparisons}
  {Extended {R}econstructed {S}ea {S}urface {T}emperature version 4 ({
  ERSST.v4}): {P}art {I}. {U}pgrades and intercomparisons}.{\BBCQ}
\newblock
\APACjournalVolNumPages{J. Climate}{28}{}{911--930}.
\newblock
\begin{APACrefDOI} \doi{10.1175/jcli-d-14-00006.1} \end{APACrefDOI}
\PrintBackRefs{\CurrentBib}

\bibitem [\protect \citeauthoryear {%
Koopman%
}{%
Koopman%
}{%
{\protect \APACyear {1931}}%
}]{%
Koopman31}
\APACinsertmetastar {%
Koopman31}%
\begin{APACrefauthors}%
Koopman, B\BPBI O.%
\end{APACrefauthors}%
\unskip\
\newblock
\APACrefYearMonthDay{1931}{}{}.
\newblock
{\BBOQ}\APACrefatitle {Hamiltonian Systems and Transformation in {H}ilbert
  Space} {Hamiltonian systems and transformation in {H}ilbert space}.{\BBCQ}
\newblock
\APACjournalVolNumPages{Proc. Natl. Acad. Sci. U.S.A.}{17}{5}{315--318}.
\newblock
\begin{APACrefDOI} \doi{10.1073/pnas.17.5.315} \end{APACrefDOI}
\PrintBackRefs{\CurrentBib}

\bibitem [\protect \citeauthoryear {%
Koopman%
\ \BBA {} von Neumann%
}{%
Koopman%
\ \BBA {} von Neumann%
}{%
{\protect \APACyear {1932}}%
}]{%
KoopmanVonNeumann32}
\APACinsertmetastar {%
KoopmanVonNeumann32}%
\begin{APACrefauthors}%
Koopman, B\BPBI O.%
\BCBT {}\ \BBA {} von Neumann, J.%
\end{APACrefauthors}%
\unskip\
\newblock
\APACrefYearMonthDay{1932}{}{}.
\newblock
{\BBOQ}\APACrefatitle {Dynamical systems of continuous spectra} {Dynamical
  systems of continuous spectra}.{\BBCQ}
\newblock
\APACjournalVolNumPages{Proc. Natl. Acad. Sci. U.S.A.}{18}{3}{255--263}.
\newblock
\begin{APACrefDOI} \doi{10.1073/pnas.18.3.255} \end{APACrefDOI}
\PrintBackRefs{\CurrentBib}

\bibitem [\protect \citeauthoryear {%
Korda%
, Putinar%
\BCBL {}\ \BBA {} Mezi\'c%
}{%
Korda%
\ \protect \BOthers {.}}{%
{\protect \APACyear {2020}}%
}]{%
KordaEtAl20}
\APACinsertmetastar {%
KordaEtAl20}%
\begin{APACrefauthors}%
Korda, M.%
, Putinar, M.%
\BCBL {}\ \BBA {} Mezi\'c, I.%
\end{APACrefauthors}%
\unskip\
\newblock
\APACrefYearMonthDay{2020}{}{}.
\newblock
{\BBOQ}\APACrefatitle {Data-Driven Spectral Analysis of the {K}oopman Operator}
  {Data-driven spectral analysis of the {K}oopman operator}.{\BBCQ}
\newblock
\APACjournalVolNumPages{Appl. Comput. Harmon. Anal.}{48}{2}{599--629}.
\newblock
\begin{APACrefDOI} \doi{10.1016/j.acha.2018.08.002} \end{APACrefDOI}
\PrintBackRefs{\CurrentBib}

\bibitem [\protect \citeauthoryear {%
Levine%
\ \BBA {} McPhaden%
}{%
Levine%
\ \BBA {} McPhaden%
}{%
{\protect \APACyear {2016}}%
}]{%
LevineMcPhaden16}
\APACinsertmetastar {%
LevineMcPhaden16}%
\begin{APACrefauthors}%
Levine, A\BPBI F\BPBI Z.%
\BCBT {}\ \BBA {} McPhaden, M\BPBI J.%
\end{APACrefauthors}%
\unskip\
\newblock
\APACrefYearMonthDay{2016}{}{}.
\newblock
{\BBOQ}\APACrefatitle {How the {J}uly 2014 Easterly Wind Burst Gave the
  2015--2016 El Ni{\~n}o a Head Start} {How the {J}uly 2014 easterly wind burst
  gave the 2015--2016 el ni{\~n}o a head start}.{\BBCQ}
\newblock
\APACjournalVolNumPages{Geophys. Res. Lett.}{43}{12}{6503--6510}.
\newblock
\begin{APACrefDOI} \doi{10.1002/2016GL069204} \end{APACrefDOI}
\PrintBackRefs{\CurrentBib}

\bibitem [\protect \citeauthoryear {%
L'Heureux%
\ \protect \BOthers {.}}{%
L'Heureux%
\ \protect \BOthers {.}}{%
{\protect \APACyear {2017}}%
}]{%
LHeureuxEtAl17}
\APACinsertmetastar {%
LHeureuxEtAl17}%
\begin{APACrefauthors}%
L'Heureux, M\BPBI L.%
, Takahashi, K.%
, Watkins, A\BPBI B.%
, Barnston, A\BPBI G.%
, Becker, E\BPBI J.%
, Di~Liberto, T\BPBI E.%
\BDBL {}Wittenberg, A\BPBI T.%
\end{APACrefauthors}%
\unskip\
\newblock
\APACrefYearMonthDay{2017}{}{}.
\newblock
{\BBOQ}\APACrefatitle {Observing and Predicting the 2015/16 {E}l {N}i{\~n}o}
  {Observing and predicting the 2015/16 {E}l {N}i{\~n}o}.{\BBCQ}
\newblock
\APACjournalVolNumPages{Bull. Amer. Meteorol. Soc.}{98}{7}{1363--1382}.
\newblock
\begin{APACrefDOI} \doi{10.1175/bams-d-16-0009.1} \end{APACrefDOI}
\PrintBackRefs{\CurrentBib}

\bibitem [\protect \citeauthoryear {%
Li%
}{%
Li%
}{%
{\protect \APACyear {1976}}%
}]{%
Li76}
\APACinsertmetastar {%
Li76}%
\begin{APACrefauthors}%
Li, T\BHBI Y.%
\end{APACrefauthors}%
\unskip\
\newblock
\APACrefYearMonthDay{1976}{}{}.
\newblock
{\BBOQ}\APACrefatitle {Finite Approximation for the {F}robenius--{P}erron
  Operator. A Solution to {U}lam's Conjecture} {Finite approximation for the
  {F}robenius--{P}erron operator. a solution to {U}lam's conjecture}.{\BBCQ}
\newblock
\APACjournalVolNumPages{J. Approx. Theory}{17}{2}{177--186}.
\newblock
\begin{APACrefDOI} \doi{10.1016/0021-9045(76)90037-x} \end{APACrefDOI}
\PrintBackRefs{\CurrentBib}

\bibitem [\protect \citeauthoryear {%
Lim%
, Hendon%
\BCBL {}\ \BBA {} Rashid%
}{%
Lim%
\ \protect \BOthers {.}}{%
{\protect \APACyear {2013}}%
}]{%
LimEtAl13}
\APACinsertmetastar {%
LimEtAl13}%
\begin{APACrefauthors}%
Lim, E\BHBI P.%
, Hendon, H\BPBI H.%
\BCBL {}\ \BBA {} Rashid, H.%
\end{APACrefauthors}%
\unskip\
\newblock
\APACrefYearMonthDay{2013}{}{}.
\newblock
{\BBOQ}\APACrefatitle {Seasonal Predictability of the Southern Annual Mode due
  to its Association with {ENSO}} {Seasonal predictability of the southern
  annual mode due to its association with {ENSO}}.{\BBCQ}
\newblock
\APACjournalVolNumPages{J. Climate}{}{}{8037--8054}.
\newblock
\begin{APACrefDOI} \doi{10.1175/jcli-d-13-00006.1} \end{APACrefDOI}
\PrintBackRefs{\CurrentBib}

\bibitem [\protect \citeauthoryear {%
Lintner%
, Giannakis%
, Pike%
\BCBL {}\ \BBA {} Slawinska%
}{%
Lintner%
\ \protect \BOthers {.}}{%
{\protect \APACyear {2023}}%
}]{%
LintnerEtAl23}
\APACinsertmetastar {%
LintnerEtAl23}%
\begin{APACrefauthors}%
Lintner, B\BPBI R.%
, Giannakis, D.%
, Pike, M.%
\BCBL {}\ \BBA {} Slawinska, J.%
\end{APACrefauthors}%
\unskip\
\newblock
\APACrefYearMonthDay{2023}{}{}.
\newblock
{\BBOQ}\APACrefatitle {Identification of the {M}adden--{J}ulian {O}scillation
  with Data-Driven {K}oopman Spectral Analysis} {Identification of the
  {M}adden--{J}ulian {O}scillation with data-driven {K}oopman spectral
  analysis}.{\BBCQ}
\newblock
\APACjournalVolNumPages{Geophys. Res. Lett.}{50}{}{}.
\newblock
\begin{APACrefDOI} \doi{10.1029/2023gl102743} \end{APACrefDOI}
\PrintBackRefs{\CurrentBib}

\bibitem [\protect \citeauthoryear {%
Lorenzo-S{\'a}nchez%
, Colbrook%
\BCBL {}\ \BBA {} Navarra%
}{%
Lorenzo-S{\'a}nchez%
\ \protect \BOthers {.}}{%
{\protect \APACyear {2026}}%
}]{%
LorenzoSanchezEtAl26}
\APACinsertmetastar {%
LorenzoSanchezEtAl26}%
\begin{APACrefauthors}%
Lorenzo-S{\'a}nchez, P.%
, Colbrook, M\BPBI J.%
\BCBL {}\ \BBA {} Navarra, A.%
\end{APACrefauthors}%
\unskip\
\newblock
\APACrefYearMonthDay{2026}{}{}.
\newblock
\APACrefbtitle {Residual Pseudospectra Reveal a Physics-Informed {K}oopman
  Backbone for Tropical Pacific Variability and {ENSO} Prediction.} {Residual
  pseudospectra reveal a physics-informed {K}oopman backbone for tropical
  pacific variability and {ENSO} prediction.}
\newblock
\begin{APACrefURL} \url{https://arxiv.org/abs/2606.09369} \end{APACrefURL}
\PrintBackRefs{\CurrentBib}

\bibitem [\protect \citeauthoryear {%
Lorenzo-S{\'a}nchez%
, Newman%
, Albers%
, Subramanian%
\BCBL {}\ \BBA {} Navarra%
}{%
Lorenzo-S{\'a}nchez%
\ \protect \BOthers {.}}{%
{\protect \APACyear {2025}}%
}]{%
LorenzoSanchezEtAl25}
\APACinsertmetastar {%
LorenzoSanchezEtAl25}%
\begin{APACrefauthors}%
Lorenzo-S{\'a}nchez, P.%
, Newman, M.%
, Albers, J.%
, Subramanian, A\BPBI C.%
\BCBL {}\ \BBA {} Navarra, A.%
\end{APACrefauthors}%
\unskip\
\newblock
\APACrefYearMonthDay{2025}{}{}.
\newblock
{\BBOQ}\APACrefatitle {Koopman Theory for Enhanced Tropical Pacific {SST}
  Forecasting} {Koopman theory for enhanced tropical pacific {SST}
  forecasting}.{\BBCQ}
\newblock
\APACjournalVolNumPages{Artif. I. earth syst.}{4}{4}{}.
\newblock
\begin{APACrefDOI} \doi{10.1175/aies-d-24-0088.1} \end{APACrefDOI}
\PrintBackRefs{\CurrentBib}

\bibitem [\protect \citeauthoryear {%
Mantua%
\ \BBA {} Hare%
}{%
Mantua%
\ \BBA {} Hare%
}{%
{\protect \APACyear {2002}}%
}]{%
MantuaHare02}
\APACinsertmetastar {%
MantuaHare02}%
\begin{APACrefauthors}%
Mantua, N\BPBI J.%
\BCBT {}\ \BBA {} Hare, S\BPBI R.%
\end{APACrefauthors}%
\unskip\
\newblock
\APACrefYearMonthDay{2002}{}{}.
\newblock
{\BBOQ}\APACrefatitle {The {P}acific {D}ecadal {O}scillation} {The {P}acific
  {D}ecadal {O}scillation}.{\BBCQ}
\newblock
\APACjournalVolNumPages{J. Oceanogr.}{58}{}{35--44}.
\newblock
\begin{APACrefDOI} \doi{10.1023/a:1015820616384} \end{APACrefDOI}
\PrintBackRefs{\CurrentBib}

\bibitem [\protect \citeauthoryear {%
McGregor%
, Timmermann%
, Schneider%
, Stuecker%
\BCBL {}\ \BBA {} England%
}{%
McGregor%
\ \protect \BOthers {.}}{%
{\protect \APACyear {2012}}%
}]{%
McGregorEtAl12}
\APACinsertmetastar {%
McGregorEtAl12}%
\begin{APACrefauthors}%
McGregor, S.%
, Timmermann, A.%
, Schneider, N.%
, Stuecker, M\BPBI F.%
\BCBL {}\ \BBA {} England, M\BPBI F.%
\end{APACrefauthors}%
\unskip\
\newblock
\APACrefYearMonthDay{2012}{}{}.
\newblock
{\BBOQ}\APACrefatitle {The Effect of the {S}outh {P}acific {C}onvergence {Z}one
  on the Termination of {E}l {N}i\~no Events and the Meridional Asymmetry of
  {ENSO}} {The effect of the {S}outh {P}acific {C}onvergence {Z}one on the
  termination of {E}l {N}i\~no events and the meridional asymmetry of
  {ENSO}}.{\BBCQ}
\newblock
\APACjournalVolNumPages{J. Climate}{25}{}{5566--5586}.
\newblock
\begin{APACrefDOI} \doi{10.1175/jcli-d-11-00332.1} \end{APACrefDOI}
\PrintBackRefs{\CurrentBib}

\bibitem [\protect \citeauthoryear {%
Mezi\'c%
}{%
Mezi\'c%
}{%
{\protect \APACyear {2005}}%
}]{%
Mezic05}
\APACinsertmetastar {%
Mezic05}%
\begin{APACrefauthors}%
Mezi\'c, I.%
\end{APACrefauthors}%
\unskip\
\newblock
\APACrefYearMonthDay{2005}{}{}.
\newblock
{\BBOQ}\APACrefatitle {Spectral Properties of Dynamical Systems, Model
  Reduction and Decompositions} {Spectral properties of dynamical systems,
  model reduction and decompositions}.{\BBCQ}
\newblock
\APACjournalVolNumPages{Nonlinear Dyn.}{41}{}{309--325}.
\newblock
\begin{APACrefDOI} \doi{10.1007/s11071-005-2824-x} \end{APACrefDOI}
\PrintBackRefs{\CurrentBib}

\bibitem [\protect \citeauthoryear {%
Mezi{\'c}%
\ \BBA {} Wiggins%
}{%
Mezi{\'c}%
\ \BBA {} Wiggins%
}{%
{\protect \APACyear {1999}}%
}]{%
MezicWiggins99}
\APACinsertmetastar {%
MezicWiggins99}%
\begin{APACrefauthors}%
Mezi{\'c}, I.%
\BCBT {}\ \BBA {} Wiggins, S.%
\end{APACrefauthors}%
\unskip\
\newblock
\APACrefYearMonthDay{1999}{}{}.
\newblock
{\BBOQ}\APACrefatitle {A Method for Visualization of Invariant Sets of
  Dynamical Systems Based on the Ergodic Partition} {A method for visualization
  of invariant sets of dynamical systems based on the ergodic
  partition}.{\BBCQ}
\newblock
\APACjournalVolNumPages{Chaos}{9}{1}{213--218}.
\newblock
\begin{APACrefDOI} \doi{10.1063/1.166399} \end{APACrefDOI}
\PrintBackRefs{\CurrentBib}

\bibitem [\protect \citeauthoryear {%
Navarra%
, Tribbia%
\BCBL {}\ \BBA {} Klus%
}{%
Navarra%
\ \protect \BOthers {.}}{%
{\protect \APACyear {2021}}%
}]{%
NavarraEtAl21}
\APACinsertmetastar {%
NavarraEtAl21}%
\begin{APACrefauthors}%
Navarra, A.%
, Tribbia, J.%
\BCBL {}\ \BBA {} Klus, S.%
\end{APACrefauthors}%
\unskip\
\newblock
\APACrefYearMonthDay{2021}{}{}.
\newblock
{\BBOQ}\APACrefatitle {Estimation of {K}oopman {Transfer} Operators for the
  Equatorial { Pacific} {SST}} {Estimation of {K}oopman {Transfer} operators
  for the equatorial { Pacific} {SST}}.{\BBCQ}
\newblock
\APACjournalVolNumPages{J. Climate}{78}{4}{1227--1244}.
\newblock
\begin{APACrefDOI} \doi{10.1175/jas-d-20-0136.1} \end{APACrefDOI}
\PrintBackRefs{\CurrentBib}

\bibitem [\protect \citeauthoryear {%
Newman%
\ \protect \BOthers {.}}{%
Newman%
\ \protect \BOthers {.}}{%
{\protect \APACyear {2016}}%
}]{%
NewmanEtAl16}
\APACinsertmetastar {%
NewmanEtAl16}%
\begin{APACrefauthors}%
Newman, M.%
, Alexander, M\BPBI A.%
, Ault, T\BPBI R.%
, Cobb, K\BPBI M.%
, Deser, C.%
, Di~Lorenzo, E.%
\BDBL {}Smith, C\BPBI A.%
\end{APACrefauthors}%
\unskip\
\newblock
\APACrefYearMonthDay{2016}{}{}.
\newblock
{\BBOQ}\APACrefatitle {The {Pacific} Decadal Oscillation, Revisited} {The
  {Pacific} decadal oscillation, revisited}.{\BBCQ}
\newblock
\APACjournalVolNumPages{J. Climate}{29}{12}{4399--4427}.
\newblock
\begin{APACrefDOI} \doi{10.1175/JCLI-D-15-0508.1} \end{APACrefDOI}
\PrintBackRefs{\CurrentBib}

\bibitem [\protect \citeauthoryear {%
Otto%
\ \BBA {} Rowley%
}{%
Otto%
\ \BBA {} Rowley%
}{%
{\protect \APACyear {2021}}%
}]{%
OttoRowley21}
\APACinsertmetastar {%
OttoRowley21}%
\begin{APACrefauthors}%
Otto, S\BPBI E.%
\BCBT {}\ \BBA {} Rowley, C\BPBI W.%
\end{APACrefauthors}%
\unskip\
\newblock
\APACrefYearMonthDay{2021}{}{}.
\newblock
{\BBOQ}\APACrefatitle {Koopman Operators for Estimation and Control of
  Dynamical Systems} {Koopman operators for estimation and control of dynamical
  systems}.{\BBCQ}
\newblock
\APACjournalVolNumPages{Annu. Rev. Control Robot. Auton. Syst.}{4}{}{59--87}.
\newblock
\begin{APACrefDOI} \doi{10.1146/annurev-control-071020-010108} \end{APACrefDOI}
\PrintBackRefs{\CurrentBib}

\bibitem [\protect \citeauthoryear {%
Penland%
}{%
Penland%
}{%
{\protect \APACyear {1989}}%
}]{%
Penland89}
\APACinsertmetastar {%
Penland89}%
\begin{APACrefauthors}%
Penland, C.%
\end{APACrefauthors}%
\unskip\
\newblock
\APACrefYearMonthDay{1989}{}{}.
\newblock
{\BBOQ}\APACrefatitle {Random Forcing and Forecasting Using Principal
  Oscillation Pattern Analysis} {Random forcing and forecasting using principal
  oscillation pattern analysis}.{\BBCQ}
\newblock
\APACjournalVolNumPages{Mon. Weather Rev.}{117}{10}{2165--2185}.
\newblock
\begin{APACrefDOI} \doi{10.1175/1520-0493(1989)117<2165:rfafup>2.0.co;2}
  \end{APACrefDOI}
\PrintBackRefs{\CurrentBib}

\bibitem [\protect \citeauthoryear {%
Penland%
\ \BBA {} Sardeshmukh%
}{%
Penland%
\ \BBA {} Sardeshmukh%
}{%
{\protect \APACyear {1995}}%
}]{%
PenlandSardeshmukh95}
\APACinsertmetastar {%
PenlandSardeshmukh95}%
\begin{APACrefauthors}%
Penland, C.%
\BCBT {}\ \BBA {} Sardeshmukh, P\BPBI D.%
\end{APACrefauthors}%
\unskip\
\newblock
\APACrefYearMonthDay{1995}{}{}.
\newblock
{\BBOQ}\APACrefatitle {The Optimal Growth of Tropical Sea Surface Temperature
  Anomalies} {The optimal growth of tropical sea surface temperature
  anomalies}.{\BBCQ}
\newblock
\APACjournalVolNumPages{J. Clim.}{8}{}{1999--2024}.
\newblock
\begin{APACrefDOI} \doi{10.1175/1520-0442(1995)008<1999:togots>2.0.co;2}
  \end{APACrefDOI}
\PrintBackRefs{\CurrentBib}

\bibitem [\protect \citeauthoryear {%
Rosenberg%
}{%
Rosenberg%
}{%
{\protect \APACyear {1997}}%
}]{%
Rosenberg97}
\APACinsertmetastar {%
Rosenberg97}%
\begin{APACrefauthors}%
Rosenberg, S.%
\end{APACrefauthors}%
\unskip\
\newblock
\APACrefYear{1997}.
\newblock
\APACrefbtitle {The {L}alpacian on a {R}iemannian Manifold} {The {L}alpacian on
  a {R}iemannian manifold}\ (\BVOL~31).
\newblock
\APACaddressPublisher{Cambridge}{Cambridge University Press}.
\PrintBackRefs{\CurrentBib}

\bibitem [\protect \citeauthoryear {%
Rowley%
, Mezi\'c%
, Bagheri%
, Schlatter%
\BCBL {}\ \BBA {} Henningson%
}{%
Rowley%
\ \protect \BOthers {.}}{%
{\protect \APACyear {2009}}%
}]{%
RowleyEtAl09}
\APACinsertmetastar {%
RowleyEtAl09}%
\begin{APACrefauthors}%
Rowley, C\BPBI W.%
, Mezi\'c, I.%
, Bagheri, S.%
, Schlatter, P.%
\BCBL {}\ \BBA {} Henningson, D\BPBI S.%
\end{APACrefauthors}%
\unskip\
\newblock
\APACrefYearMonthDay{2009}{}{}.
\newblock
{\BBOQ}\APACrefatitle {Spectral Analysis of Nonlinear Flows} {Spectral analysis
  of nonlinear flows}.{\BBCQ}
\newblock
\APACjournalVolNumPages{J. Fluid Mech.}{641}{}{115--127}.
\newblock
\begin{APACrefDOI} \doi{10.1017/s0022112009992059} \end{APACrefDOI}
\PrintBackRefs{\CurrentBib}

\bibitem [\protect \citeauthoryear {%
Sauer%
, Yorke%
\BCBL {}\ \BBA {} Casdagli%
}{%
Sauer%
\ \protect \BOthers {.}}{%
{\protect \APACyear {1991}}%
}]{%
SauerEtAl91}
\APACinsertmetastar {%
SauerEtAl91}%
\begin{APACrefauthors}%
Sauer, T.%
, Yorke, J\BPBI A.%
\BCBL {}\ \BBA {} Casdagli, M.%
\end{APACrefauthors}%
\unskip\
\newblock
\APACrefYearMonthDay{1991}{}{}.
\newblock
{\BBOQ}\APACrefatitle {Embedology} {Embedology}.{\BBCQ}
\newblock
\APACjournalVolNumPages{J. Stat. Phys.}{65}{3--4}{579--616}.
\newblock
\begin{APACrefDOI} \doi{10.1007/bf01053745} \end{APACrefDOI}
\PrintBackRefs{\CurrentBib}

\bibitem [\protect \citeauthoryear {%
Schmid%
}{%
Schmid%
}{%
{\protect \APACyear {2010}}%
}]{%
Schmid10}
\APACinsertmetastar {%
Schmid10}%
\begin{APACrefauthors}%
Schmid, P\BPBI J.%
\end{APACrefauthors}%
\unskip\
\newblock
\APACrefYearMonthDay{2010}{}{}.
\newblock
{\BBOQ}\APACrefatitle {Dynamic Mode Decomposition of Numerical and Experimental
  Data} {Dynamic mode decomposition of numerical and experimental data}.{\BBCQ}
\newblock
\APACjournalVolNumPages{J. Fluid Mech.}{656}{}{5--28}.
\newblock
\begin{APACrefDOI} \doi{10.1017/s0022112010001217} \end{APACrefDOI}
\PrintBackRefs{\CurrentBib}

\bibitem [\protect \citeauthoryear {%
Sch{\"o}lkopf%
\ \BBA {} Smola%
}{%
Sch{\"o}lkopf%
\ \BBA {} Smola%
}{%
{\protect \APACyear {2001}}%
}]{%
ScholkopfSmola01}
\APACinsertmetastar {%
ScholkopfSmola01}%
\begin{APACrefauthors}%
Sch{\"o}lkopf, B.%
\BCBT {}\ \BBA {} Smola, A\BPBI J.%
\end{APACrefauthors}%
\unskip\
\newblock
\APACrefYear{2001}.
\newblock
\APACrefbtitle {Learing with Kernels: Support Vector Machines, Regularization,
  Optimization, and Beyond} {Learing with kernels: Support vector machines,
  regularization, optimization, and beyond}.
\newblock
\APACaddressPublisher{}{The MIT Press}.
\newblock
\begin{APACrefDOI} \doi{10.7551/mitpress/4175.001.0001} \end{APACrefDOI}
\PrintBackRefs{\CurrentBib}

\bibitem [\protect \citeauthoryear {%
Slawinska%
\ \BBA {} Giannakis%
}{%
Slawinska%
\ \BBA {} Giannakis%
}{%
{\protect \APACyear {2016}}%
}]{%
SlawinskaGiannakis16}
\APACinsertmetastar {%
SlawinskaGiannakis16}%
\begin{APACrefauthors}%
Slawinska, J.%
\BCBT {}\ \BBA {} Giannakis, D.%
\end{APACrefauthors}%
\unskip\
\newblock
\APACrefYearMonthDay{2016}{}{}.
\newblock
{\BBOQ}\APACrefatitle {Spatiotemporal Pattern Extraction with Data-Driven
  {K}oopman Operators for Convectively Coupled Equatorial Waves}
  {Spatiotemporal pattern extraction with data-driven {K}oopman operators for
  convectively coupled equatorial waves}.{\BBCQ}
\newblock
\BIn{} A.~Banerjee, W.~Ding, J.~Dy, V.~Lyubchich\BCBL {}\ \BBA {} A.~Rhines\
  (\BEDS), \APACrefbtitle {Proceedings of the 6th International Workshop on
  Climate Informatics} {Proceedings of the 6th international workshop on
  climate informatics}\ (\BPGS\ 49--52).
\newblock
\APACaddressPublisher{Boulder, Colorado}{}.
\newblock
\begin{APACrefDOI} \doi{10.5065/d6k072n6} \end{APACrefDOI}
\PrintBackRefs{\CurrentBib}

\bibitem [\protect \citeauthoryear {%
Slawinska%
\ \BBA {} Giannakis%
}{%
Slawinska%
\ \BBA {} Giannakis%
}{%
{\protect \APACyear {2017}}%
}]{%
SlawinskaGiannakis17}
\APACinsertmetastar {%
SlawinskaGiannakis17}%
\begin{APACrefauthors}%
Slawinska, J.%
\BCBT {}\ \BBA {} Giannakis, D.%
\end{APACrefauthors}%
\unskip\
\newblock
\APACrefYearMonthDay{2017}{}{}.
\newblock
{\BBOQ}\APACrefatitle {Indo-{P}acific Variability on Seasonal to Multidecadal
  Time Scales. {P}art {I}: {I}ntrinsic {SST} Modes in Models and Observations}
  {Indo-{P}acific variability on seasonal to multidecadal time scales. {P}art
  {I}: {I}ntrinsic {SST} modes in models and observations}.{\BBCQ}
\newblock
\APACjournalVolNumPages{J. Climate}{30}{14}{5265--5294}.
\newblock
\begin{APACrefDOI} \doi{10.1175/jcli-d-16-0176.1} \end{APACrefDOI}
\PrintBackRefs{\CurrentBib}

\bibitem [\protect \citeauthoryear {%
Stuecker%
, Jin%
\BCBL {}\ \BBA {} Timmermann%
}{%
Stuecker%
\ \protect \BOthers {.}}{%
{\protect \APACyear {2015}}%
}]{%
StueckerEtAl15}
\APACinsertmetastar {%
StueckerEtAl15}%
\begin{APACrefauthors}%
Stuecker, M\BPBI F.%
, Jin, F\BPBI F.%
\BCBL {}\ \BBA {} Timmermann, A.%
\end{APACrefauthors}%
\unskip\
\newblock
\APACrefYearMonthDay{2015}{}{}.
\newblock
{\BBOQ}\APACrefatitle {El {Ni\~no}--{S}outhern {O}scillation Frequency Cascade}
  {El {Ni\~no}--{S}outhern {O}scillation frequency cascade}.{\BBCQ}
\newblock
\APACjournalVolNumPages{Proc. Natl. Acad. Sci. U.S.A.}{112}{44}{13490--13495}.
\newblock
\begin{APACrefDOI} \doi{10.1073/pnas.1508622112} \end{APACrefDOI}
\PrintBackRefs{\CurrentBib}

\bibitem [\protect \citeauthoryear {%
Stuecker%
, Timmermann%
, Jin%
, McGregor%
\BCBL {}\ \BBA {} Ren%
}{%
Stuecker%
\ \protect \BOthers {.}}{%
{\protect \APACyear {2013}}%
}]{%
StueckerEtAl13}
\APACinsertmetastar {%
StueckerEtAl13}%
\begin{APACrefauthors}%
Stuecker, M\BPBI F.%
, Timmermann, A.%
, Jin, F\BHBI F.%
, McGregor, S.%
\BCBL {}\ \BBA {} Ren, H\BHBI L.%
\end{APACrefauthors}%
\unskip\
\newblock
\APACrefYearMonthDay{2013}{}{}.
\newblock
{\BBOQ}\APACrefatitle {A combination mode of the annual cycle and the {E}l
  {N}i\~no/{S} outhern {O}scillation} {A combination mode of the annual cycle
  and the {E}l {N}i\~no/{S} outhern {O}scillation}.{\BBCQ}
\newblock
\APACjournalVolNumPages{Nat. Geosci.}{6}{}{540--544}.
\newblock
\begin{APACrefDOI} \doi{10.1038/ngeo1826} \end{APACrefDOI}
\PrintBackRefs{\CurrentBib}

\bibitem [\protect \citeauthoryear {%
Takens%
}{%
Takens%
}{%
{\protect \APACyear {1981}}%
}]{%
Takens81}
\APACinsertmetastar {%
Takens81}%
\begin{APACrefauthors}%
Takens, F.%
\end{APACrefauthors}%
\unskip\
\newblock
\APACrefYearMonthDay{1981}{}{}.
\newblock
{\BBOQ}\APACrefatitle {Detecting Strange Attractors in Turbulence} {Detecting
  strange attractors in turbulence}.{\BBCQ}
\newblock
\BIn{} \APACrefbtitle {Dynamical Systems and Turbulence} {Dynamical systems and
  turbulence}\ (\BVOL~898, \BPGS\ 366--381).
\newblock
\APACaddressPublisher{Berlin}{Springer}.
\newblock
\begin{APACrefDOI} \doi{10.1007/bfb0091924} \end{APACrefDOI}
\PrintBackRefs{\CurrentBib}

\bibitem [\protect \citeauthoryear {%
Trenberth%
}{%
Trenberth%
}{%
{\protect \APACyear {1997}}%
}]{%
Trenberth97}
\APACinsertmetastar {%
Trenberth97}%
\begin{APACrefauthors}%
Trenberth, K\BPBI E.%
\end{APACrefauthors}%
\unskip\
\newblock
\APACrefYearMonthDay{1997}{}{}.
\newblock
{\BBOQ}\APACrefatitle {The Definition of {E}l {N}i\~no} {The definition of {E}l
  {N}i\~no}.{\BBCQ}
\newblock
\APACjournalVolNumPages{Bull. Amer. Meteor. Soc.}{78}{12}{2771--2777}.
\newblock
\begin{APACrefDOI} \doi{10.1175/1520-0477(1997)078<2771:tdoeno>2.0.CO;2}
  \end{APACrefDOI}
\PrintBackRefs{\CurrentBib}

\bibitem [\protect \citeauthoryear {%
Tu%
, Rowley%
, Lucthenburg%
, Brunton%
\BCBL {}\ \BBA {} Kutz%
}{%
Tu%
\ \protect \BOthers {.}}{%
{\protect \APACyear {2014}}%
}]{%
TuEtAl14}
\APACinsertmetastar {%
TuEtAl14}%
\begin{APACrefauthors}%
Tu, J\BPBI H.%
, Rowley, C\BPBI W.%
, Lucthenburg, C\BPBI M.%
, Brunton, S\BPBI L.%
\BCBL {}\ \BBA {} Kutz, J\BPBI N.%
\end{APACrefauthors}%
\unskip\
\newblock
\APACrefYearMonthDay{2014}{}{}.
\newblock
{\BBOQ}\APACrefatitle {On Dynamic Mode Decomposition: {T}heory and
  Applications} {On dynamic mode decomposition: {T}heory and
  applications}.{\BBCQ}
\newblock
\APACjournalVolNumPages{J. Comput. Dyn.}{1}{2}{391--421}.
\newblock
\begin{APACrefDOI} \doi{10.3934/jcd.2014.1.391} \end{APACrefDOI}
\PrintBackRefs{\CurrentBib}

\bibitem [\protect \citeauthoryear {%
Ulam%
}{%
Ulam%
}{%
{\protect \APACyear {1964}}%
}]{%
Ulam64}
\APACinsertmetastar {%
Ulam64}%
\begin{APACrefauthors}%
Ulam, S\BPBI M.%
\end{APACrefauthors}%
\unskip\
\newblock
\APACrefYear{1964}.
\newblock
\APACrefbtitle {Problems in Modern Mathematics} {Problems in modern
  mathematics}.
\newblock
\APACaddressPublisher{Mineola}{Dover Publications}.
\PrintBackRefs{\CurrentBib}

\bibitem [\protect \citeauthoryear {%
Valva%
\ \BBA {} Gerber%
}{%
Valva%
\ \BBA {} Gerber%
}{%
{\protect \APACyear {2025}}%
}]{%
ValvaGerber25}
\APACinsertmetastar {%
ValvaGerber25}%
\begin{APACrefauthors}%
Valva, C.%
\BCBT {}\ \BBA {} Gerber, E\BPBI P.%
\end{APACrefauthors}%
\unskip\
\newblock
\APACrefYearMonthDay{2025}{}{}.
\newblock
{\BBOQ}\APACrefatitle {The {QBO}, the Annual Cycle, and their Interactions:
  {I}solating Periodic Modes with {K}oopman Analysis} {The {QBO}, the annual
  cycle, and their interactions: {I}solating periodic modes with {K}oopman
  analysis}.{\BBCQ}
\newblock
\APACjournalVolNumPages{J. Climate}{38}{14}{3437--3452}.
\newblock
\begin{APACrefDOI} \doi{10.1175/jcli-d-24-0411.1} \end{APACrefDOI}
\PrintBackRefs{\CurrentBib}

\bibitem [\protect \citeauthoryear {%
Valva%
\ \BBA {} Gerber%
}{%
Valva%
\ \BBA {} Gerber%
}{%
{\protect \APACyear {2026}}%
}]{%
ValvaGerber26}
\APACinsertmetastar {%
ValvaGerber26}%
\begin{APACrefauthors}%
Valva, C.%
\BCBT {}\ \BBA {} Gerber, E\BPBI P.%
\end{APACrefauthors}%
\unskip\
\newblock
\APACrefYearMonthDay{2026}{}{}.
\newblock
\APACrefbtitle {A More Predictable {M}adden--{J}ulian Oscillation Index Derived
  from {K}oopman Spectral Analysis.} {A more predictable {M}adden--{J}ulian
  oscillation index derived from {K}oopman spectral analysis.}
\newblock
\begin{APACrefURL} \url{https://arxiv.org/abs/2609.19435} \end{APACrefURL}
\PrintBackRefs{\CurrentBib}

\bibitem [\protect \citeauthoryear {%
van Sebille%
, England%
\BCBL {}\ \BBA {} Froyland%
}{%
van Sebille%
\ \protect \BOthers {.}}{%
{\protect \APACyear {2012}}%
}]{%
vanSebilleEtAl12}
\APACinsertmetastar {%
vanSebilleEtAl12}%
\begin{APACrefauthors}%
van Sebille, E.%
, England, M\BPBI H.%
\BCBL {}\ \BBA {} Froyland, G.%
\end{APACrefauthors}%
\unskip\
\newblock
\APACrefYearMonthDay{2012}{}{}.
\newblock
{\BBOQ}\APACrefatitle {Origin, dynamics and evolution of ocean garbage patches
  from observed surface drifters} {Origin, dynamics and evolution of ocean
  garbage patches from observed surface drifters}.{\BBCQ}
\newblock
\APACjournalVolNumPages{Environ. Res. Lett.}{7}{4}{044040}.
\newblock
\begin{APACrefDOI} \doi{10.1088/1748-9326/7/4/044040} \end{APACrefDOI}
\PrintBackRefs{\CurrentBib}

\bibitem [\protect \citeauthoryear {%
Vautard%
\ \BBA {} Ghil%
}{%
Vautard%
\ \BBA {} Ghil%
}{%
{\protect \APACyear {1989}}%
}]{%
VautardGhil89}
\APACinsertmetastar {%
VautardGhil89}%
\begin{APACrefauthors}%
Vautard, R.%
\BCBT {}\ \BBA {} Ghil, M.%
\end{APACrefauthors}%
\unskip\
\newblock
\APACrefYearMonthDay{1989}{}{}.
\newblock
{\BBOQ}\APACrefatitle {Singular Spectrum Analysis in Nonlinear Dynamics, with
  Applications to Paleoclimatic Time Series} {Singular spectrum analysis in
  nonlinear dynamics, with applications to paleoclimatic time series}.{\BBCQ}
\newblock
\APACjournalVolNumPages{Phys. D}{35}{}{395--424}.
\newblock
\begin{APACrefDOI} \doi{10.1016/0167-2789(89)90077-8} \end{APACrefDOI}
\PrintBackRefs{\CurrentBib}

\bibitem [\protect \citeauthoryear {%
Walters%
}{%
Walters%
}{%
{\protect \APACyear {1981}}%
}]{%
Walters81}
\APACinsertmetastar {%
Walters81}%
\begin{APACrefauthors}%
Walters, P.%
\end{APACrefauthors}%
\unskip\
\newblock
\APACrefYear{1981}.
\newblock
\APACrefbtitle {An Introduction to Ergodic Theory} {An introduction to ergodic
  theory}\ (\BVOL~79).
\newblock
\APACaddressPublisher{New York}{Springer-Verlag}.
\PrintBackRefs{\CurrentBib}

\bibitem [\protect \citeauthoryear {%
Wang%
, Giannakis%
\BCBL {}\ \BBA {} Slawinska%
}{%
Wang%
\ \protect \BOthers {.}}{%
{\protect \APACyear {2019}}%
}]{%
WangEtAl19}
\APACinsertmetastar {%
WangEtAl19}%
\begin{APACrefauthors}%
Wang, X.%
, Giannakis, D.%
\BCBL {}\ \BBA {} Slawinska, J.%
\end{APACrefauthors}%
\unskip\
\newblock
\APACrefYearMonthDay{2019}{}{}.
\newblock
{\BBOQ}\APACrefatitle {The {A}ntarctic circumpolar wave and its seasonality:
  {I}ntrinsic travelling modes and {E}l {N}i\~no-{S}outhern {O}scillation
  teleconnections} {The {A}ntarctic circumpolar wave and its seasonality:
  {I}ntrinsic travelling modes and {E}l {N}i\~no-{S}outhern {O}scillation
  teleconnections}.{\BBCQ}
\newblock
\APACjournalVolNumPages{Int. J. Climatol.}{39}{2}{1026--1040}.
\newblock
\begin{APACrefDOI} \doi{10.1002/joc.5860} \end{APACrefDOI}
\PrintBackRefs{\CurrentBib}

\bibitem [\protect \citeauthoryear {%
Wang%
, Slawinska%
\BCBL {}\ \BBA {} Giannakis%
}{%
Wang%
\ \protect \BOthers {.}}{%
{\protect \APACyear {2020}}%
}]{%
WangEtAl20}
\APACinsertmetastar {%
WangEtAl20}%
\begin{APACrefauthors}%
Wang, X.%
, Slawinska, J.%
\BCBL {}\ \BBA {} Giannakis, D.%
\end{APACrefauthors}%
\unskip\
\newblock
\APACrefYearMonthDay{2020}{}{}.
\newblock
{\BBOQ}\APACrefatitle {Extended-range statistical {ENSO} prediction through
  operator-theoretic techniques for nonlinear dynamics} {Extended-range
  statistical {ENSO} prediction through operator-theoretic techniques for
  nonlinear dynamics}.{\BBCQ}
\newblock
\APACjournalVolNumPages{Sci. Rep.}{10}{}{2636}.
\newblock
\begin{APACrefDOI} \doi{10.1038/s41598-020-59128-7} \end{APACrefDOI}
\PrintBackRefs{\CurrentBib}

\bibitem [\protect \citeauthoryear {%
Weare%
\ \BBA {} Nasstrom%
}{%
Weare%
\ \BBA {} Nasstrom%
}{%
{\protect \APACyear {1982}}%
}]{%
WeareNasstrom82}
\APACinsertmetastar {%
WeareNasstrom82}%
\begin{APACrefauthors}%
Weare, B\BPBI C.%
\BCBT {}\ \BBA {} Nasstrom, J\BPBI N.%
\end{APACrefauthors}%
\unskip\
\newblock
\APACrefYearMonthDay{1982}{}{}.
\newblock
{\BBOQ}\APACrefatitle {Examples of Extended Empirical Orthogonal Function
  Analyses} {Examples of extended empirical orthogonal function
  analyses}.{\BBCQ}
\newblock
\APACjournalVolNumPages{Mon. Weather Rev.}{110}{}{784--812}.
\newblock
\begin{APACrefDOI} \doi{10.1175/1520-0493(1982)110%3c0481:eoeeof%3e2.0.co;2}
  \end{APACrefDOI}
\PrintBackRefs{\CurrentBib}

\bibitem [\protect \citeauthoryear {%
Webster%
\ \BBA {} Yang%
}{%
Webster%
\ \BBA {} Yang%
}{%
{\protect \APACyear {1992}}%
}]{%
WebsterYang92}
\APACinsertmetastar {%
WebsterYang92}%
\begin{APACrefauthors}%
Webster, P\BPBI J.%
\BCBT {}\ \BBA {} Yang, S.%
\end{APACrefauthors}%
\unskip\
\newblock
\APACrefYearMonthDay{1992}{}{}.
\newblock
{\BBOQ}\APACrefatitle {Monsoon and {ENSO}: {S}electively Interactive Systems}
  {Monsoon and {ENSO}: {S}electively interactive systems}.{\BBCQ}
\newblock
\APACjournalVolNumPages{Q. J. Roy. Meteorol. Soc.}{118}{}{877--926}.
\newblock
\begin{APACrefDOI} \doi{10.1002/qj.49711850705} \end{APACrefDOI}
\PrintBackRefs{\CurrentBib}

\bibitem [\protect \citeauthoryear {%
Xue%
\ \protect \BOthers {.}}{%
Xue%
\ \protect \BOthers {.}}{%
{\protect \APACyear {2025}}%
}]{%
XueEtAl25}
\APACinsertmetastar {%
XueEtAl25}%
\begin{APACrefauthors}%
Xue, A.%
, Geng, X.%
, Jin, F\BHBI F.%
, Shin, Y.%
, M.-K., S.%
\BCBL {}\ \BBA {} Kug, J.%
\end{APACrefauthors}%
\unskip\
\newblock
\APACrefYearMonthDay{2025}{}{}.
\newblock
{\BBOQ}\APACrefatitle {Super {E}l {N}i{\~n}o Events Drive Climate Regime Shifts
  with Enhanced Risks Under Global Warming} {Super {E}l {N}i{\~n}o events drive
  climate regime shifts with enhanced risks under global warming}.{\BBCQ}
\newblock
\APACjournalVolNumPages{Nat. Commun.}{16}{}{}.
\newblock
\begin{APACrefDOI} \doi{10.1038/s41467-025-66143-7} \end{APACrefDOI}
\PrintBackRefs{\CurrentBib}

\end{thebibliography}

\end{document}